\documentclass[9pt,twocolumn,twoside]{pnas-new}
\templatetype{pnasresearcharticle}
\usepackage{siunitx}
\usepackage{bm}
\usepackage[version=4,arrows=pgf-filled]{mhchem}
\usepackage{upgreek}
\newcommand{\panlab}[1]{\textbf{\MakeUppercase{#1}}}   %
\newcommand{\eqr}[1]{(\ref{#1})}                       %

\setboolean{displaywatermark}{false}               %
\makeatletter
\begingroup
\let\XRkeep@newlabel\newlabel
\def\XRstrip@b#1#2#3#4#5#6\@nil{\XRkeep@newlabel{#1}{{#2}{#3}{#4}{}{#6}}}
\def\newlabel#1#2{\XRstrip@b{#1}#2\@nil}
\endgroup
\makeatother

\title{Characterizing the Percoll-induced interaction potential of red blood cells from micro- to macro-scale}

\author[a,1,3]{Felix Maurer}
\author[a,1]{Kirill Korneev}
\author[b,1]{Christoph Haessig}
\author[c]{Lars Kaestner}
\author[a,d]{Christian Wagner}
\author[b]{Erin Koos}
\author[e,f]{Minne Paul Lettinga}
\author[g,2]{Alexis Darras}

\affil[a]{Experimental Physics, Saarland University, 66123 Saarbr\"ucken, Germany}
\affil[b]{Department of Chemical Engineering, Soft Matter, Rheology and Technology, KU Leuven, 3001 Leuven, Belgium}
\affil[c]{Center for Biophysics, Saarland University, 66123 Saarbr\"ucken, Germany}
\affil[d]{Physics and Materials Science Research Unit, University of Luxembourg, L-4365 Esch-sur-Alzette, Luxembourg}
\affil[e]{Laboratory for Soft Matter and Biophysics, KU Leuven, 3001 Leuven, Belgium}
\affil[f]{Biomacromolecular Systems and Processes (IBI-4), Research Centre J\"ulich, 52425 J\"ulich, Germany}
\affil[g]{School of Physics, University of Bristol, Bristol BS8 1TL, United Kingdom}

\leadauthor{Maurer}

\significancestatement{Red blood cells stick together in many suspending media, which matters for blood
flow, for clinical tests, and for density separation of cells. In Percoll,
this attraction organizes a centrifuged suspension into
regular bands. We measured the attraction at the single-cell scale, both the depth of the bond
that holds a pair together and the number of neighbors each cell has in a dense network, and show that
their product, taken at the density of the aggregates, predicts at which Percoll concentration
the bands appear, without adjusting the
interaction strength. This links a microscopic bond to a macroscopic pattern; the spacing of the bands measures a
second length of the interaction, which the pair structure does not contain.}

\authorcontributions{M.P.L., E.K., and A.D. designed research; L.K. and C.W. contributed to the design and supervised its execution; K.K. performed the optical-tweezer measurements, supervised by C.W.; C.H. performed the confocal measurements and their analysis, including segmentation and the three-dimensional evaluation, supervised by E.K.; F.M. performed the simulations, supervised by A.D.; F.M., A.D., and M.P.L. developed the theory; K.K. and C.H. contributed to the figures of their measurements; F.M. wrote the first version of the manuscript.}
\authordeclaration{The authors declare no competing interest.}
\equalauthors{\textsuperscript{1}F.M., K.K., and C.H. contributed equally to this work.}
\correspondingauthor{\textsuperscript{2}To whom correspondence should be addressed. E-mail: alexis.darras@bristol.ac.uk\\
\textsuperscript{3}Present address: Institute of AI for Health, Computational Health Center, Helmholtz Munich, German Research Center for Environmental Health, Ingolst\"adter Landstra{\ss}e 1, 85764 Neuherberg, Germany.}


\begin{abstract}
Red blood cell (RBC) aggregation is highly sensitive to the composition of the suspending
medium. Percoll, widely used as a density-separation medium, acts as a strong aggregation agent
for RBCs, and this attraction underlies the band patterns that form in density gradients.
A one-dimensional model of the density-gradient instability reproduces these patterns, but the
interaction it requires has so far been assumed rather than measured.
Here, we combine optical-tweezers disaggregation experiments, which quantify the depth
$W_\mathrm{tw}$ of the pair bond, with confocal measurements of the pair distribution in
percolating RBC networks, which quantify the coordination number $n_c$. The bond is about three
orders of magnitude deeper than the thermal energy, so the aggregated phase is athermal, and the
interaction that drives banding is a cohesive binding energy, $n_cW_\mathrm{tw}$ carried over to
the density of the aggregated phase. The band spacing is set by a different
combination of the same interaction, the ratio of its fourth to its second moment, which acts as
a stiffness length. The pair structure fixes the drive but contains no information on the
stiffness length, which we obtain from the measured band spacing of \qty{2.3}{\milli\meter}, the
fastest-growing mode of the instability frozen into the pattern. Without an adjusted interaction
amplitude, the measured energy reproduces the Percoll concentration at which bands appear. This
connects the microscopic bond to the macroscopic instability.
\end{abstract}

\dates{This manuscript was compiled on \today}
\doi{}

\begin{document}

\maketitle
\thispagestyle{firststyle}
\ifthenelse{\boolean{shortarticle}}{\ifthenelse{\boolean{singlecolumn}}{\abscontentformatted}{\abscontent}}{}

\dropcap{R}ed blood cell (RBC) aggregation is a clinical marker of inflammation \cite{ami2001parameters,baskurt2011red,alexy2022physical}, chiefly through the erythrocyte sedimentation rate, which is measured routinely and is governed by aggregation, and it remains an active field of fundamental research \cite{darras2025red,neu2002depletion,moreno2025aggregation}. Two mechanisms are known to generate aggregation in physiological suspensions, i.e., bridging of neighboring membranes by proteins \cite{chien1973ultrastructural,chien1987physicochemical} and depletion by the same proteins \cite{neu2002depletion,steffen2013quantification,asakura1954interaction,lekkerkerker2011colloids}. For a long time, the two models were treated as alternatives \cite{baumler1999basic,meiselman2009red}. However, recent simulations compared with optical-tweezer measurements have shown that both are needed to reproduce the measured forces \cite{moreno2025aggregation}. Interestingly, some artificial colloidal buffers contain no bridging agent and therefore produce pure depletion aggregation \cite{korculanin2021competition}.

\begin{figure*}[t!]
\includegraphics[width=\textwidth]{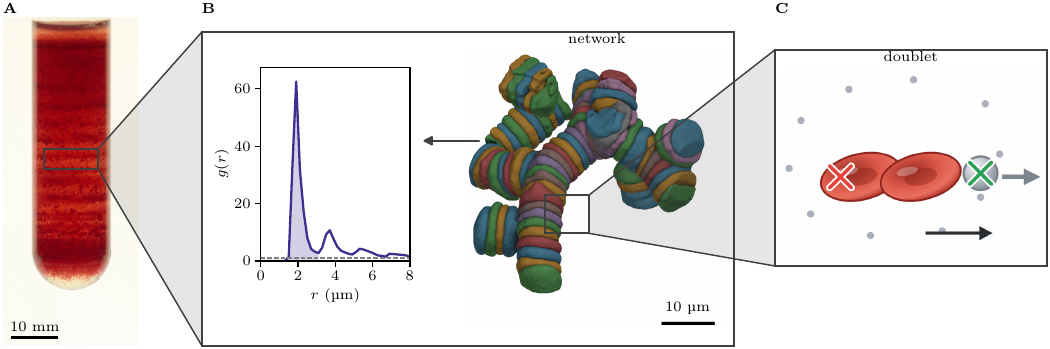}
\caption{\label{fig:intro}
The scales of the present study.
(\panlab{a})~Photograph of a sample with bands after centrifugation in a pre-formed linear Percoll
gradient (IPS about 81\%, hematocrit 4\%).
(\panlab{b})~Rendering of a percolating network of rouleaux obtained by confocal microscopy and
three-dimensional segmentation (right), and its pair distribution $g(r)$ (left), whose shaded
first shell gives the coordination number $n_c$.
(\panlab{c})~Scheme of the doublet, which optical tweezers pull apart to measure the depth
$W_\mathrm{tw}$ of a single bond.  Boxes and shaded cones mark each panel as a magnified region of
the one to its left.}
\end{figure*}

\looseness=-1 The shape of the cell determines the structures that this attraction builds.  A red blood cell is
a biconcave disc, and two discs gain the largest contact area, and hence the lowest energy, when
they meet face to face.  Aggregating cells therefore stack into rouleaux, i.e., linear chains of
discs \cite{chien1973ultrastructural,baskurt2011red}.  As the attraction or the volume fraction
increases, the rouleaux branch and connect, and the suspension passes from a fluid of finite
clusters to a sample-spanning network, an erythrogel, which supports its own weight until it
collapses under gravity \cite{darras2022gel,dasanna2022gel,john2024fracture}.  These states can be
arranged in a state map analogous to that of colloids with short-range attractions
\cite{trappe2001jamming,whitaker2019colloidal,zaccarelli2007colloidal}, in which we place our
samples and our results in the Discussion [Fig.~\ref{fig:map}\panlab{a}].  The suspensions studied here start
as dilute suspensions in which cells rarely meet, at an attraction set by the Percoll
concentration, and, where bands form, they are expected to end with cells bonded in a network
whose local density is that of a gel.

\looseness=-1 Percoll, a suspension of colloidal silica particles coated with polyvinylpyrrolidone, is widely used for the density separation of cells~\cite{pertoft1978density,pertoft2000fractionation}, and red blood cells suspended in it are known to form aggregates whose properties depend on the Percoll concentration \cite{maurer2022continuous}. This aggregation is one of the two mechanisms that produce band patterns in density gradients, a fluid instability identified recently \cite{maurer2025band}. Because the patterns depend on the density distribution and on the aggregation of the cells, they have been proposed for diagnostic use in diseases that affect red blood cells \cite{maurer2025band}. Consequently, a model of that instability requires the interaction potential and the pair distribution function of the Percoll-induced depletion interaction, and so the observations made in clinical applications of Percoll with red blood cells~\cite{lutz1992density,huisjes2020density} will necessarily depend on this interaction and on the structure of the aggregation networks it forms.

\looseness=-1 In a density gradient, each cell is carried by the centrifugal field to the height at which the
medium matches its own mass density.  The intrinsic densities of human red blood cells are spread
around their mean with a standard deviation of about \qty{4}{\kilo\gram\per\cubic\meter}, because
cells become denser as they age \cite{maurer2022continuous}, so that sorting alone spreads a
suspension continuously along the tube.  Instead, discrete bands are observed
[Fig.~\ref{fig:intro}\panlab{a}]; the net buoyancy that sorts the cells is the second of the two
mechanisms, and the bands arise where aggregation overcomes it.

\looseness=-1 The scales involved span six orders of magnitude [Fig.~\ref{fig:intro}].  A sample holds a column
of about \qty{5}{\centi\meter} of a suspension at a volume fraction of a few percent, and the bands
are spaced by a few millimeters [Fig.~\ref{fig:intro}\panlab{a}].  In a crowded suspension, the
cells, each with a volume of about \qty{90}{\micro\meter\cubed}~\cite{evans1972improved}, form
networks whose structure is resolved at the scale of a few cell diameters
[Fig.~\ref{fig:intro}\panlab{b}].  The attraction acts over about a micrometer at the contact of
two cells [Fig.~\ref{fig:intro}\panlab{c}], and the Percoll particles that cause it are about
\qty{20}{\nano\meter} in radius~\cite{maurer2025band}.  At $2000\,g$, a cell whose density differs from that of the
medium by \qty{4}{\kilo\gram\per\cubic\meter} moves at about \qty{80}{\micro\meter\per\second},
whereas a Percoll particle moves at most a few micrometers per second, so that the cells sort
within minutes in a gradient that changes only slowly.  The question is therefore how an interaction
that is measured at the contact of two cells sets a pattern that is three to four orders of
magnitude larger.

\looseness=-1 Here, we measure the Percoll-induced interaction of red blood cells at the scale of a cell pair,
by optical tweezers, and at the scale of a network, by confocal microscopy, and we use these
measurements as the interaction input of the band model of Ref.~\cite{maurer2025band}, in which
the aggregation of cells competes with their net buoyancy in a density gradient.  The tweezer and
confocal data are new; the band patterns are those of Ref.~\cite{maurer2025band}, analyzed here
from the original camera frames.

\section*{Results}

\subsection*{Band patterns and their model}

\begin{figure*}[t!]
\includegraphics[width=\textwidth]{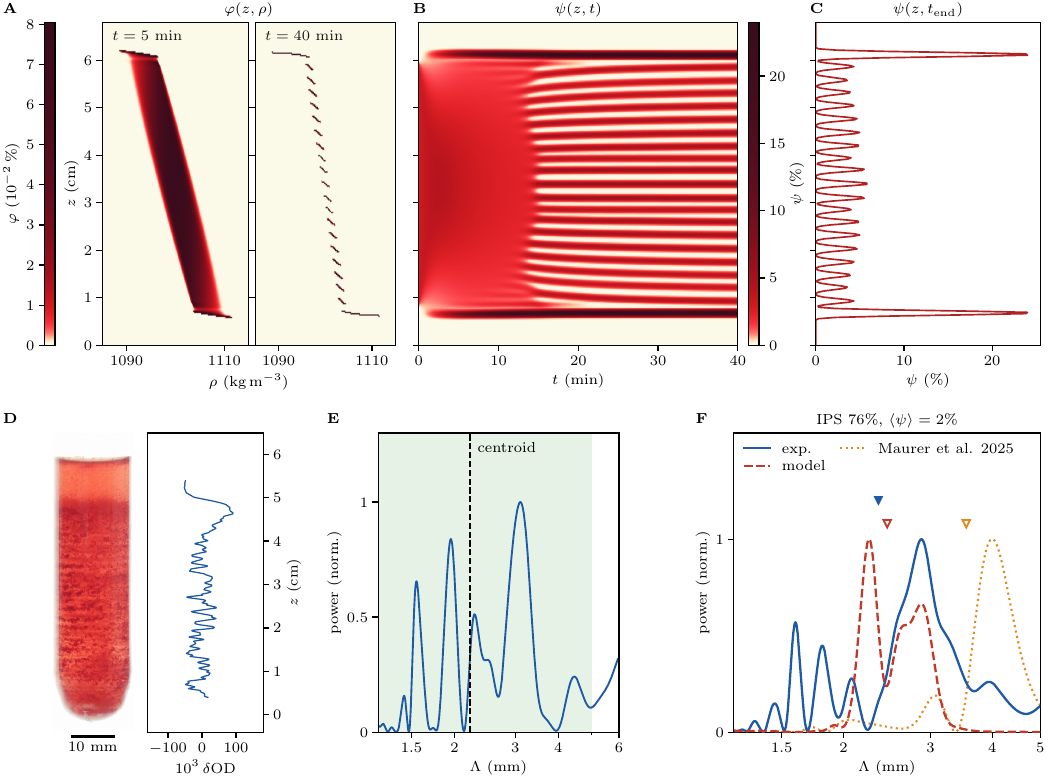}
\caption{\label{fig:methods}
The band model and the measurement of the band spacing.
(\panlab{a}--\panlab{c})~Numerical solution of the model for an illustrative interaction, chosen
strong enough for bands to form early; it is not one of the measured conditions.  The three
panels share the height $z$ measured from the bottom of the tube.
(\panlab{a})~The field $\varphi(z,\rho)$, i.e., the volume fraction of cells of intrinsic density
$\rho$ at height $z$, at \qty{5}{\minute} (sorting) and \qty{40}{\minute} (end state); its color
bar spans the interior to its 99th percentile.
(\panlab{b})~Time evolution of the observable $\psi(z,t)=\int\varphi\,\mathrm{d}\rho$; color scale
(between \panlab{b} and \panlab{c}) from zero to the maximum along the tube, as in
Ref.~\cite{maurer2025band}.
(\panlab{c})~The end-state profile $\psi(z)$.
(\panlab{d})~Sample at IPS 90\% (Ref.~\cite{maurer2025band}) and, on the same height axis, its
detrended optical density $\delta\mathrm{OD}$; scale bar \qty{10}{\milli\meter}.
(\panlab{e})~Fourier power spectrum of that profile, with the band window (shaded) and the
power-weighted centroid of this frame (dashed).
(\panlab{f})~Fourier power spectra of a different sample, at hematocrit $\langle\psi\rangle=2\%$ and
IPS 76\% in the hematocrit series of Ref.~\cite{maurer2025band}: measurement (blue solid), present
model (red dashed; measured cohesive binding energy and $\ell=\qty{270}{\micro\meter}$, mean of
three random perturbations) and simulation of the published model (orange dotted), each normalized
to its maximum in the band window, which spans the axis.  Triangles: power-weighted centroids
(filled: measurement; open: simulations).  All five banded samples are compared in the same way in
Fig.~\ref{fig:bands}\panlab{f}.}
\end{figure*}

\looseness=-1 Figure~\ref{fig:methods} illustrates the instability identified previously, together with the
model that describes it~\cite{maurer2025band}.  The suspension is described by two variables,
namely the height $z$ along the centrifuge axis and the intrinsic mass density $\rho$ of an
individual cell, which is distributed continuously over the population.  Cells of different
$\rho$ are carried by the centrifugal field into a pre-formed linear Percoll gradient, and each of
them settles at the height where the medium density equals its own, its isodensity (isopycnic)
level.  This net buoyancy spreads the suspension along the tube and therefore opposes RBC
aggregation in the vertical direction: a band that holds cells of several densities at one height
must hold some of them away from their isodensity level.
Conversely, a higher concentration of Percoll favors aggregation.  The model predicts the
evolution of the mass-density-specific volume fraction $\varphi(z,\rho)$ under these two
competing effects,
\begin{equation}
\begin{split}
\zeta\,\partial_t\varphi \;=\;& \frac{2\pi}{V}\,\partial_z\!\Bigl[\varphi\!\int\!(z'-z)\,
\tilde u(|z'-z|)\,\psi(z')\,\mathrm{d}z'\Bigr]\\
&+\; aV\,\partial_z\!\bigl[\varphi\,(\rho-p(z))\bigr] ,
\end{split}
\label{eq:ddft_main}
\end{equation}
where $\zeta$ is the Stokes drag of a cell~\cite{happel1983low}, $V$ its volume, $a$ the
centrifugal acceleration, $p(z)$ the density of the surrounding medium, which is constant in time
in a pre-formed gradient, and $\tilde u$ the effective pair interaction.  An experiment observes the total volume fraction
$\psi(z,t)=\int\varphi(z,\rho)\,\mathrm{d}\rho$, in which bands grow once the attraction exceeds
the sorting.

\looseness=-1 A numerical solution shows the sequence of events [Fig.~\ref{fig:methods}\panlab{a}--\panlab{c}].
Sorting carries each density class to its isodensity level within minutes, and pile-ups form at
the boundaries of the tube.  The bands form afterwards, once the cells are close to their
isodensity positions, for this illustrative interaction after about \qty{14}{\minute}
[Fig.~\ref{fig:methods}\panlab{b}], and the end state is a train of bands of nearly equal spacing
[Fig.~\ref{fig:methods}\panlab{a}, \qty{40}{\minute}, and \panlab{c}].  In Ref.~\cite{maurer2025band}, the interaction $\tilde u$ was not measured.  It
was built from a Lennard-Jones potential weighted with an assumed, Gaussian pair distribution, and
its amplitude was chosen such that bands form.  With this choice, the model reproduced the
temporal evolution of the patterns and the dependence of their structure on the hematocrit.

\looseness=-1 The band spacing is the quantity that connects the model to the experiment, and we measure it by
Fourier analysis of the density profile along the tube (Materials and Methods).  The optical
density along the central part of the tube gives the profile shown for the strongest banding
condition of the Percoll series of Ref.~\cite{maurer2025band} in
Fig.~\ref{fig:methods}\panlab{d}, and its Fourier power spectrum gives the spacing as the
power-weighted centroid of the band window, $1.2$ to \qty{5}{\milli\meter}
[Fig.~\ref{fig:methods}\panlab{e}].  The spectrum of this sample is not a single sharp line.  Its
power extends from $1.6$ to \qty{3.2}{\milli\meter}, with two comparable maxima near $1.9$ and
\qty{3.1}{\milli\meter} whose relative height differs between the two photographic sessions of
the same sample.  This limitation arises from reading a band pattern as an optical density through a
curved glass wall.  The centroid of the whole line, in contrast, is stable: over the fifty frames
of the series, which were taken at eight exposures in two sessions, it is
$\Lambda_{\mathrm{exp}}=2.3\pm\qty{0.2}{\milli\meter}$, with the width of the line as its
uncertainty.  The two sessions give \qty{2.31(10)}{\milli\meter} and \qty{2.20(4)}{\milli\meter},
and the frame of Fig.~\ref{fig:methods}\panlab{e} gives \qty{2.22}{\milli\meter}.  Its dependence on
the analysis is given in SI Appendix, section S7.

\looseness=-1 The same analysis applies to the hematocrit series of Ref.~\cite{maurer2025band}.  At
$\langle\psi\rangle=2\%$, the tallest spectral peak gives \qty{2.9}{\milli\meter}
($2.5$ to \qty{3.2}{\milli\meter}) for the measured sample and \qty{4.0}{\milli\meter} ($3.7$ to
\qty{4.5}{\milli\meter}) for the published simulation [Fig.~\ref{fig:methods}\panlab{f}], and the
interaction kernel used there predicts \qty{3.5}{\milli\meter} (SI Appendix, section S1).  The
centroids of the same spectra, $2.4$ and \qty{3.5}{\milli\meter}, lie below the peaks, because the
measured spectrum has further maxima near $1.6$ and \qty{1.8}{\milli\meter} and the simulated one
near \qty{3.1}{\milli\meter}.  The published model thus reproduces the millimeter scale of the
pattern once its interaction is chosen, with a centroid \qty{1.2}{\milli\meter} above the measured
one at this hematocrit.  The present work moves beyond that model: it keeps Eq.~\eqr{eq:ddft_main}
and replaces the assumed interaction by the measured cohesive binding energy and a stiffness length
set by the band spacing.  With these, the simulated centroid at this hematocrit
is \qty{2.45}{\milli\meter}, \qty{0.1}{\milli\meter} above the measured one, and the second
maximum of the simulated spectrum lies at the measured peak [Fig.~\ref{fig:methods}\panlab{f}].
The same model gives the band spacing of all five banded
samples to within \qty{0.16}{\milli\meter} on average [Fig.~\ref{fig:bands}\panlab{f}].

\subsection*{The pair potential from optical tweezers}

\begin{figure*}[t!]
\includegraphics[width=\textwidth]{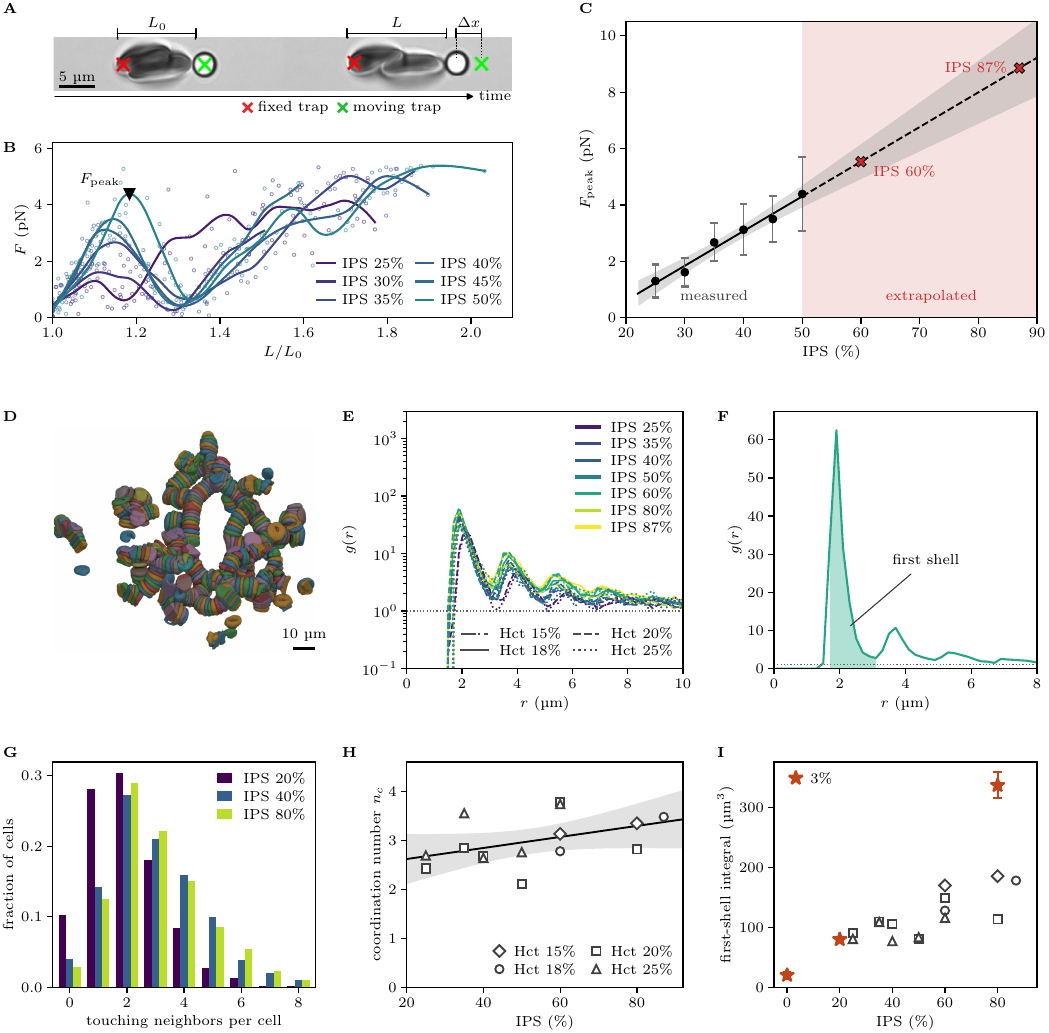}
\caption{\label{fig:Tweezers}
The two microscale measurements, i.e., optical tweezer disaggregation, \panlab{a}--\panlab{c},
and confocal pair structure, \panlab{d}--\panlab{i}.
(\panlab{a})~Two RBCs held in optical traps (red cross: fixed trap; green cross: moving trap),
in the contact configuration at length $L_0$ (left) and stretched to length $L$ (right).  The
force is $F=k_\mathrm{trap}\,\Delta x$, with $\Delta x$ the lag of the bead behind the moving
trap; scale bar \qty{5}{\micro\meter}, calibrated on the \qty{3}{\micro\meter} bead.
(\panlab{b})~Force versus normalized aggregate length $L/L_0$ for IPS 25 to 50\% (circles: raw
data; lines: smoothed).  The depletion peak $F_\mathrm{peak}$ is marked on the IPS 50\% curve
(filled triangle).
(\panlab{c})~$F_\mathrm{peak}$ versus IPS (error bars: standard deviation within the peak) with
the linear fit and its 95\% confidence band.  Above IPS 50\% (shaded) the cells escape the trap,
and the fit is extrapolated (dashed); the red crosses at IPS 60 and 87\% are read off it.
(\panlab{d})~Segmented RBC network (IPS 60\%, hematocrit 18\%; one color per cell); scale bar
$10\,\upmu\mathrm{m}$.
(\panlab{e})~Pair distribution function $g(r)$, computed from the cell centroids, for all
fifteen analyzed conditions (color: IPS; line style: hematocrit; dotted line: $g=1$).
(\panlab{f})~The first shell of one curve (hematocrit 20\%, IPS 60\%), from $5\%$ of the peak
value to the first minimum (Materials and Methods), which gives the coordination number
[Eq.~\eqr{eq:nc}].
(\panlab{g})~Distribution of the number of touching neighbors per cell, counted on the
segmentation masks by an independent analysis (C.H.) at a prepared volume fraction of 20\%, which
also covers IPS 20\%.
(\panlab{h})~$n_c$ for the fifteen conditions (shape: hematocrit) with the least-squares line
and its 95\% confidence band.
(\panlab{i})~First-shell integral of $g(r)$ over the fixed window \qtyrange{1.3}{3.3}{\micro\meter}
for the dense conditions (open symbols; shape: hematocrit as in \panlab{h}) and for suspensions at
the volume fraction of the band experiments, 3\% (stars; error bars: standard error over stacks).
In \panlab{d}--\panlab{i}, hematocrit is the prepared volume fraction.}
\end{figure*}

\looseness=-1 At the scale of a single pair, the interaction is measured by pulling a doublet apart with optical
tweezers [Fig.~\ref{fig:Tweezers}\panlab{a}].  We give the Percoll content of a medium as IPS, the
volume percentage of isotonic Percoll suspension it contains (Materials and Methods).  The force
needed to separate the two cells grows with the Percoll concentration
[Fig.~\ref{fig:Tweezers}\panlab{b}], and each force curve carries
two peaks.  The first one, which is closest to the contact configuration at $L/L_0=1$, grows with
IPS and originates from the depletion interaction~\cite{moreno2025aggregation}.  The second one,
at larger extension, originates from bridging by mobile membrane bonds; its height stays constant
as the Percoll concentration increases.

\looseness=-1 We build the aggregation potential from the first peak alone, and we state this as a working
hypothesis.  Near the onset of the instability, the suspension starts from a state in which the
cells are not yet bonded and are already close to their isodensity positions, so that the dominant
process is the formation of bonds rather than their rupture.  Bond formation is initiated by the
depletion attraction, which acts before the membranes are in full contact, whereas bridging
requires full contact.  In addition, the band patterns depend on the Percoll
concentration~\cite{maurer2025band}, as the first peak does, whereas the second peak does not
change with concentration and is therefore consistent with an independent bridging mechanism.

\looseness=-1 As shown in Fig.~\ref{fig:Tweezers}\panlab{c}, the peak depletion force is linear in
concentration, $F_\mathrm{peak}=0.123\,\mathrm{IPS}-1.85$~pN with IPS in percent and $R^2=0.978$.
Above IPS\,50\%, this force exceeds the trap force, and the cells escape the trap before they
separate.  The force was therefore measured up to IPS\,50\% and extrapolated to the concentrations
at which bands form, IPS\,60 to 90\% [Fig.~\ref{fig:Tweezers}\panlab{c}, shaded].  Integrating
the averaged well (Materials and Methods) yields a bond depth $W_\mathrm{tw}$ that rises from \qty{1.4}{\atto\joule}
at IPS 25\% to \qty{10.0}{\atto\joule} at IPS 87\%, i.e., from $3\times10^{2}$ to
$2\times10^{3}\,k_BT$.  Hence, the bond is three orders of magnitude deeper than the thermal
energy over the whole range of experimental conditions.

\subsection*{The pair structure from confocal microscopy}

\looseness=-1 A bond depth alone does not set the cohesion of a crowded suspension, because each cell binds
several neighbors.  These neighbors are counted by the pair distribution function $g(r)$, which
we measured by confocal microscopy on dense networks
[Fig.~\ref{fig:Tweezers}\panlab{d},\panlab{e}].  The samples were prepared at volume fractions
$\varphi_s$ of 15 to 25\%, to which we refer as their hematocrit, as distinct from the volume
fraction $\langle\psi\rangle$ of a few percent in the band experiments.  The fifteen analyzed
conditions span hematocrit 15 to 25\% and IPS 25 to 87\% (Materials and Methods).

\looseness=-1 The curves reveal the structure of a partly disordered system, i.e., a steric exclusion at
short range, a strong first peak produced by the short-range Percoll-induced attraction, and
further peaks that decay and broaden.  Since the depletion interaction acts between first
neighbors, the first peak is the relevant feature.  With increasing Percoll concentration, it
moves slightly inward and sharpens, its height rising from $g_{\max}\simeq23$ at IPS 25\% to about
$60$ at IPS 60 to 87\%.

\looseness=-1 Integrating that peak [Fig.~\ref{fig:Tweezers}\panlab{f}] at the volume fraction $\varphi_s$ of
each sample gives the coordination number, i.e., the number of cells in the first shell of a
given cell,
\begin{equation}
n_c = 4\pi\,\frac{\varphi_s}{V}\!\int_{\text{1st shell}}\! g(r)\,r^2\,\mathrm{d}r ,
\label{eq:nc}
\end{equation}
since each $g(r)$ is normalized by the number density $\varphi_s/V$ of its own sample.  Across the
fifteen conditions, $n_c=2.1$ to $3.8$ (mean $3.0$).  These values agree on average with an
independent count of touching cells in the segmented stacks, whose mean coordination is, over the
eleven conditions covered by both analyses, within $5\%$ of $n_c$, although the two counts scatter
from condition to condition (SI Appendix, section S1).  The most
frequent coordination in that count is close to $2$ [Fig.~\ref{fig:Tweezers}\panlab{g}], as
expected for cells stacked face to face in rouleaux, where a cell inside a chain touches its two
neighbors along the chain.  The mean exceeds $2$ because of the cross-links and branch points that
join the chains into a network [Fig.~\ref{fig:Tweezers}\panlab{d}], and the tail of high
coordination lengthens as the Percoll concentration increases.  A directed distribution that
resolves the face-to-face stacking within rouleaux is given in SI Appendix, section S5.  Since the
bonds are much deeper than the thermal energy, the large-scale architecture of the network also
depends on the hydrodynamics during its assembly.

\looseness=-1 Across the fifteen conditions, the coordination rises only weakly with the depletant
concentration [Fig.~\ref{fig:Tweezers}\panlab{h}].  A least-squares line gives
$n_c=2.39+0.011\,\mathrm{IPS}$, with IPS in percent and a slope of $0.011\pm0.006$, i.e., an increase of about $0.7$
neighbors between IPS 25 and 87\%, with a correlation coefficient of $r=0.44$ ($R^2=0.20$,
$p=0.10$).  The trend is therefore not significant at the $5\%$ level, and the spread between
hematocrits at fixed IPS, e.g., $2.8$ to $3.8$ at IPS\,60\%, is comparable to the change over the
whole range.  The coordination does not correlate with the hematocrit ($r=-0.03$).

\looseness=-1 Additional measurements at $\langle\psi\rangle=3\%$, the volume fraction of the band experiments,
give a first-shell integral within about $10\%$ of the dense samples at IPS\,20\% and two to
three times larger at IPS\,80\%, where the cells are already aggregated
[Fig.~\ref{fig:Tweezers}\panlab{i}; SI Appendix, section S12].  The first shell measured in dense
networks is therefore not an artifact of crowding.

\subsection*{The banding instability as a competition of two terms}\label{sec:theory}

\begin{figure}[t!]
\centering
\includegraphics[width=\columnwidth]{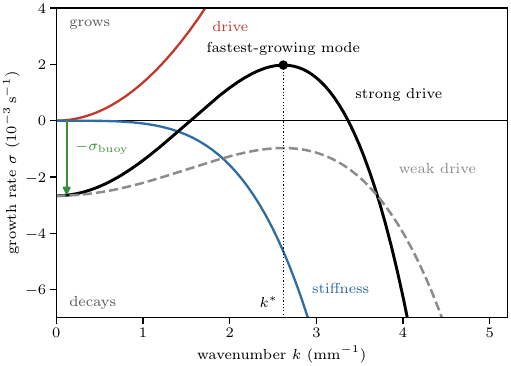}
\caption{\label{fig:growth}
Growth rate $\sigma$ of a perturbation of wavenumber $k$ about the uniform suspension, for a weak
(dashed) and a strong drive (solid).  The drive (red) and the stiffness (blue) are the two terms of
the strong curve; the buoyant relaxation $\sigma_\mathrm{buoy}$ (green) lowers all wavenumbers
alike.  Dot and dotted line: the fastest-growing mode $k^{*}$.}
\end{figure}

\looseness=-1 To see how the microscopy and force measurements enter the model, we examine the linear stability of
Eq.~\eqr{eq:ddft_main}.  Conserved dynamics of this kind, which are obtained by projecting the
overdamped many-body problem onto the one-particle density (dynamic density functional
theory~\cite{marconi1999dynamic,archer2004dynamical,tevrugt2020classical}), belong to the class of
the Cahn--Hilliard equation~\cite{cahn1958free,cahn1961spinodal,bray1994theory}.

\looseness=-1 Integrated over $\rho$, the first term of Eq.~\eqr{eq:ddft_main} is the aggregation flux of the
total volume fraction, which we write as $\varphi(z)$ from here on, with $u(r)$ for $\tilde u$.  The
pair interaction enters through the odd kernel $K(z)=z\,u(|z|)$ as a convolution over the
concentration field,
\begin{equation}
J_{\mathrm{agg}}(z) \;=\; -\,\frac{2\pi}{\zeta V}\,\varphi(z)\!\int\! K(z'-z)\,\varphi(z')\,\mathrm{d}z' .
\label{eq:convolution}
\end{equation}
Here, $J_{\mathrm{agg}}$ is the flux of cells along the axis produced by the pair interaction,
i.e., a cell at $z$ is pulled toward its neighbors, and the convolution sums that pull over the
profile.  The kernel $K$ and the prefactor $2\pi$ arise from the transverse integration that
reduces the three-dimensional interaction to one axis: only the axial component of the pair force
moves a cell along the centrifuge axis, and in a one-dimensional description a cell interacts with
all neighbors in a plane at axial distance $z'-z$, so that the axial force is integrated over that
plane.  This flux adds to the net-buoyancy flux and can destabilize a uniform suspension.
Since the depletion interaction is short-ranged compared with the band spacing, the convolution
in Eq.~\eqr{eq:convolution} may be Taylor-expanded in the slowly varying field.  Expanding
$\varphi(z')$ about $z$ and integrating term by term, the odd symmetry of $K$ removes all even
derivatives and leaves
\begin{equation}
\int\! K(z'-z)\,\varphi(z')\,\mathrm{d}z'
 = \nu\,\partial_z\varphi + \mu\,\partial_z^{3}\varphi + \dots ,
\label{eq:gradexp_main}
\end{equation}
At this order, the interaction is characterized by two numbers, the
coefficients of the first and third derivatives.  They are the second and fourth moments of the
interaction,
\begin{equation}
\nu = 2\!\int_0^\infty\! r^2\,u(r)\,\mathrm{d}r,
\qquad
\mu = \tfrac13\!\int_0^\infty\! r^4\,u(r)\,\mathrm{d}r ,
\label{eq:moments}
\end{equation}
The factors $2$ and $1/3$ and the weights $r^{2}$ and $r^{4}$ follow from the Taylor expansion (SI
Appendix, section S1).  Equivalently, $\nu=(2\pi)^{-1}\!\int\!u(r)\,\mathrm{d}^{3}r$ is the volume
integral of the interaction and $\mu=(12\pi)^{-1}\!\int\!r^{2}u(r)\,\mathrm{d}^{3}r$ its second
spatial moment, so that $\nu$ can be expressed through a three-dimensional neighbor count.
Consequently, both coefficients describe the axial direction; SI Appendix, section S8 treats the
plane and what breaks the symmetry between the two.  In the following, we refer to $\nu$ as the
\emph{drive}, since it destabilizes the uniform suspension, and to $\mu$ as the
\emph{stiffness}, since it opposes sharp gradients of the concentration profile.

\looseness=-1 Linearizing the transport equation about a uniform state $\varphi_0$ with a Fourier mode
$\propto e^{ikz+\sigma t}$ turns Eq.~\eqr{eq:gradexp_main} into the growth rate
\begin{equation}
\sigma(k)=\frac{2\pi\varphi_0}{\zeta V}\bigl(-\nu\,k^{2}+\mu\,k^{4}\bigr)-\sigma_{\mathrm{buoy}},
\label{eq:growth}
\end{equation}
in which the drag $\zeta$ enters because the dynamics is overdamped: each cell moves at the velocity
at which drag balances force.  Further, $\sigma_{\mathrm{buoy}}=aVG/\zeta$ is
the stabilizing response of the imposed gradient of steepness $G$: a cell displaced by $\delta z$ from the height at which the medium matches its
density feels the net buoyant force $-aVG\,\delta z$ and returns at the velocity
$-(aVG/\zeta)\,\delta z$.  The full linearization, including this term, is given in SI
Appendix, section S1.  For an attractive interaction ($u<0$), the second moment is negative,
$\nu<0$, so that $-\nu k^{2}>0$ destabilizes and is opposed by $\sigma_{\mathrm{buoy}}$; the
fourth moment satisfies $\mu<0$, so that $\mu k^{4}<0$ stabilizes [Fig.~\ref{fig:growth}].  The
linear stability is therefore set by two terms: the $k^{2}$ term amplifies long-wavelength
fluctuations because the interaction is attractive, and the $k^{4}$ term suppresses short
wavelengths.  The
fastest-growing mode~\cite{cahn1961spinodal,cross1993pattern}, which is given by
$\mathrm{d}\sigma/\mathrm{d}k=0$, has the wavelength
\begin{equation}
\Lambda^{*}=2\pi\sqrt2\,\sqrt{\left|\mu/\nu\right|} ,
\label{eq:lambda}
\end{equation}
which is $\sqrt2$ longer than the marginal wavelength $2\pi\sqrt{|\mu/\nu|}$ at which
$\sigma$ changes sign if $\sigma_{\mathrm{buoy}}=0$ (SI Appendix, section S2).  The drive $\nu$ decides whether a pattern
forms, because only its term in Eq.~\eqr{eq:growth} can make the growth rate positive; this is
analogous to a negative second virial coefficient, which is also an integral of $r^{2}$ times
the interaction and controls the phase behavior of particles with short-range
attractions~\cite{noro2000extended}.  What remains is to identify $\nu$ and $\mu$ with measured
quantities.

\subsection*{The drive is the cohesive binding energy}

\looseness=-1 $\nu$ requires the effective pair interaction $u(r)$ in the crowded suspension, which the two
measurements supply: the bond depth $W_{\mathrm{tw}}$ from the tweezers and the mean number of
neighbors at each separation from $g(r)$.  The depletion well is deep, $W_{\mathrm{tw}}\sim10^{3}\,k_BT$ ($3\times10^{2}$ to
$2\times10^{3}\,k_BT$ over the measured range), so that thermal fluctuations neither create nor
break a bond on the experimental time scale.  Consequently, the aggregated cells form an
athermal network, as in gels of colloids with deep short-range
attractions~\cite{zaccarelli2007colloidal,lu2008gelation}, which ages only through the mechanical
forces of buoyancy and of the cell-cell interactions; the direct test of this statement is given
in SI Appendix, section S3.  In this limit, the energy density around a cell is the bond depth of
each neighbor, weighted by the number of neighbors.  The effective interaction is therefore the
measured bond depth weighted by the measured structure,
\begin{equation}
u(r) = -\,W_{\mathrm{tw}}\,g(r),
\label{eq:ucoh}
\end{equation}
with no Boltzmann closure.  Eq.~\eqr{eq:ucoh} is an effective, structure-weighted interaction, of
which only the first-shell integral enters: it returns the bond depth times the number of bonded
neighbors.  Inserting Eq.~\eqr{eq:ucoh} into the second moment of
Eq.~\eqr{eq:moments} and restricting the integral to the first coordination shell, where the
short-ranged depletion contact acts, gives
\begin{equation}
\nu \;=\; -\,2W_{\mathrm{tw}}\!\!\int_{\text{1st shell}}\!\! g(r)\,r^2\,\mathrm{d}r .
\label{eq:nu_integral}
\end{equation}
The integral in Eq.~\eqr{eq:nu_integral} is the one that counts neighbors in Eq.~\eqr{eq:nc}.
Combining Eqs.~\eqr{eq:nc} and \eqr{eq:nu_integral} eliminates it, so that
\begin{equation}
\nu = -\,\frac{V}{2\pi\,\varphi_s}\,n_c\,W_{\mathrm{tw}} .
\label{eq:Ecoh}
\end{equation}
This is the central link of the paper across scales: up to geometric factors, the
destabilizing coefficient is the cohesive binding energy of a cell, i.e., the number of its
first-shell neighbors times the depth of one bond.  Both factors are measured, the coordination
from $g(r)$ and the bond depth from the tweezers.  The first-shell restriction in
Eq.~\eqr{eq:nu_integral} follows from the contact nature of depletion: the weight $r^{2}$
grows while $g\to1$ only asymptotically, so that a moment over the full measured range would
collect a spurious long-range contribution.  The hypernetted-chain closure of liquid-state
theory~\cite{hansen2013theory} in its strong-adhesion limit gives the same identification with
the same restriction (SI Appendix, section S4).

\medskip\noindent\looseness=-1 What remains is to choose the volume fraction at which the measured first shell
enters the drive.\label{sec:phichoice}
Two volume fractions enter Eq.~\eqr{eq:growth}.  The first is the mean-field prefactor
$\varphi_0$ of the linearized flux.  The second is the sample volume fraction $\varphi_s$ inside
$\nu$ [Eq.~\eqr{eq:Ecoh}], which converts the measured coordination back into the pair integral.
The choice of $\varphi_0$ and $\varphi_s$ matters, because the volume fraction in the bands is expected to be that of a rouleau
network, e.g., $20$ to $30\%$, which is $7$ to $10$ times higher than that of the dilute initial
suspension, $\varphi_{\mathrm{bulk}}\simeq0.03$, in which the instability starts.

\looseness=-1 This choice is settled by the location of the cohesive contacts.  A bonded cell sits in an
aggregate, whatever the bulk dilution, and its neighbors are at the local density of that
aggregate; the measured $g(r)$ describes precisely this local environment, whose mean volume
fraction within \qty{8}{\micro\meter} of a cell is about $0.5$ in the confocal samples (SI
Appendix, section S1).  We take the density of the bonded phase as $\varphi_{\mathrm{gel}}=0.30$,
the upper end of the range expected for a rouleau network, and treat the local value of $0.5$ as an
upper bound (SI Appendix, section S1).  We therefore characterize the drive by the cohesive
binding energy of a cell whose measured first shell is carried over to that density,
\begin{equation}
\boxed{\;E_{\mathrm{int}} \;=\; \frac{2\pi\varphi_{\mathrm{gel}}}{V}\,|\nu|
\;=\; \frac{\varphi_{\mathrm{gel}}}{\varphi_s}\,n_c\,W_{\mathrm{tw}}(\mathrm{IPS})\;}
\label{eq:Eint}
\end{equation}
Assuming a locally jammed system, we divide the interaction term by the bulk volume fraction
$\varphi_{\mathrm{bulk}}$, so that at $\varphi_0=\varphi_{\mathrm{bulk}}$ the drive enters
Eq.~\eqr{eq:growth} as $2\pi|\nu|/(\zeta V)=E_{\mathrm{int}}/(\varphi_{\mathrm{gel}}\zeta)$.
The factor $\varphi_{\mathrm{gel}}/\varphi_s$ in Eq.~\eqr{eq:Eint}, between $1.2$ and $2$ for the
samples studied here, is part of this closure and not a property of the measured structure.  Two
consequences follow.  First, the sample volume fraction cancels identically, since
$E_{\mathrm{int}}=4\pi(\varphi_{\mathrm{gel}}/V)\,W_{\mathrm{tw}}\int g\,r^{2}\,\mathrm dr$
depends on the sample only through its pair structure, so that the hematocrit of the confocal
sample does not enter the drive directly.  Second, the amplitude contains no fitted factor, since
$\varphi_{\mathrm{gel}}$ is fixed by the density of the bonded phase and not adjusted.

\subsection*{The stiffness length}\label{sec:stiffness}

\looseness=-1 Both coefficients of Eq.~\eqr{eq:moments} are moments of one kernel, and they differ only in
their weight.  Their ratio cancels the strength of the interaction, so that the stiffness is the drive times the square of a length,
\begin{equation}
\ell^{2} \;\equiv\; \frac{\mu}{\nu}
\;=\; \frac{\int r^{4}\,u\,\mathrm{d}r}{6\int r^{2}\,u\,\mathrm{d}r} ,
\qquad
\mu=\ell^{2}\nu ,
\qquad
\Lambda^{*} = 2\pi\sqrt2\,\ell .
\label{eq:stiff}
\end{equation}
We call $\ell$ the \emph{stiffness length}, i.e., the length over which the interaction resists
sharp spatial variations of the concentration profile.  It is the analog of the length
$\sqrt{\kappa/|f''|}$ of the Cahn--Hilliard free energy
$\mathcal F=\int[f(\varphi)+\tfrac{\kappa}{2}(\partial_z\varphi)^{2}]\,\mathrm dz$, i.e., the
square-gradient coefficient $\kappa$ divided by the bulk curvature $f''$, with $\nu$ in the role
of $f''$ and $\mu$ in that of $\kappa$ (SI Appendix, section S2).  Equation~\eqr{eq:stiff} is an
identity of the gradient expansion, and it requires no closure, temperature or equilibrium
assumption.  It is the only place in the model where a length enters, and it sets the spacing of
the bands.

\looseness=-1 The two coefficients weight the same kernel differently.  Doubling the separation multiplies
the $r^{2}$ weight of $\nu$ by four and the $r^{4}$ weight of $\mu$ by sixteen.  Consequently,
$\nu$ is dominated by the first coordination shell, where cells touch and where the confocal
measurement is reliable, whereas $\mu$ collects most of its value at large separations.

\looseness=-1 The confocal data show what the pair structure contributes at large separations.  We calculated
the stiffness length of Eq.~\eqr{eq:stiff}, with $u\propto g$, on the confocal curves from the
first shell up to an upper limit $R$ (SI Appendix, section S6).  For all fifteen conditions it
rises in proportion to $R$,
\begin{equation}
\ell \simeq 0.29\,R \qquad (R = 6\ \text{to}\ 20~\upmu\mathrm{m}).
\label{eq:slope}
\end{equation}
An uncorrelated suspension, $g=1$, gives $\ell=R/\sqrt{10}=0.32\,R$, since
$\int_0^R r^4\mathrm dr\big/6\!\int_0^R r^2\mathrm dr=R^2/10$.  The calculated stiffness length
lies within $15\%$ of this value over the whole field of view and approaches it as $R$ grows,
because the weight $r^{4}$ is carried by the uniform background, whereas the deviation
$g-1$, below $0.3$ beyond \qty{10}{\micro\meter}, contributes little.  The pair structure
therefore fixes $\nu$ through its first shell, but it contains no information on $\ell$ beyond
that of an uncorrelated suspension.

\looseness=-1 The stiffness length is instead obtained from the band spacing
[Fig.~\ref{fig:methods}\panlab{e}].  The bands are the fastest-growing mode of the
instability, sharpened by nonlinear growth and frozen in
[Fig.~\ref{fig:methods}\panlab{a}--\panlab{c}], so that the measured spacing is the macroscopic
measurement of $\ell$.  Setting $\Lambda^{*}=\Lambda_{\mathrm{exp}}$ gives
$\ell=\Lambda_{\mathrm{exp}}/(2\pi\sqrt2)=\qty{259(18)}{\micro\meter}$, i.e., $\ell$ is known to
about $7\%$.  The drive $\nu$ is fixed independently by the measured cohesive binding energy
[Eq.~\eqr{eq:Ecoh}], and the stiffness follows as $\mu=\ell^{2}\nu$.  Being a length, $\ell$ does
not touch the athermal energy scale that enters the amplitude.  The bending rigidity of rouleaux
and of the network they form~\cite{flormann2017buckling} is one possible origin of a stiffness on
this scale.  The relation $\Lambda^{*}=2\pi\sqrt2\,\ell$ is tested by the solver, which
reproduces it over a factor $1.8$ in $\ell$ within $15\%$, the deviation expected from the
finite-difference discretization and from the finite length of the tube, which holds only an
integer number of bands (SI Appendix, section S9).

\subsection*{Onset of bands across Percoll concentrations}\label{sec:onset}\label{sec:worth}\label{sec:lambda}

\begin{figure*}[!t]
\includegraphics[width=\textwidth]{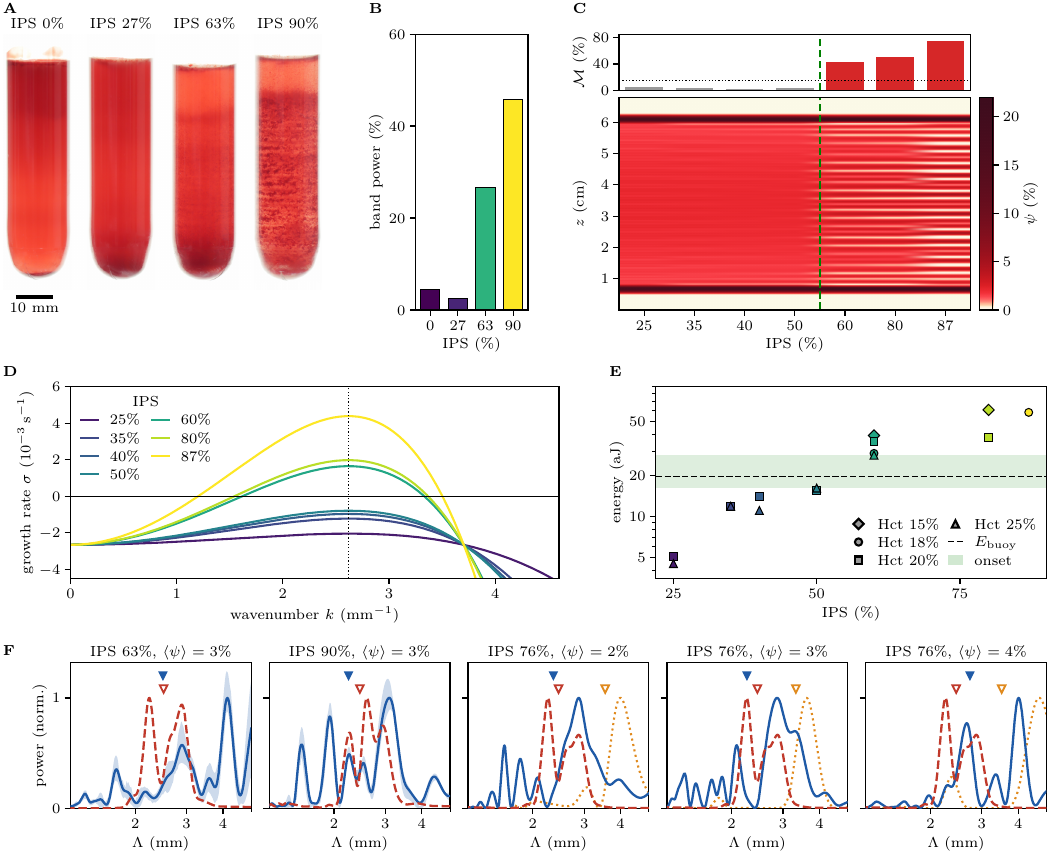}
\caption{\label{fig:bands}
Band patterns across Percoll concentrations: experiment, model, the measured drive, and the
spectra of the banded samples.
(\panlab{a})~Experimental band patterns (IPS 0/27/63/90\%, bulk volume fraction 3\%,
Ref.~\cite{maurer2025band}) on a common millimeter scale.
(\panlab{b})~Fraction of each sample's spectral power between $2$ and \qty{5}{\milli\meter}.
(\panlab{c})~Simulated end-state volume fraction $\psi(z)$ of a 3\% sample, with the drive measured
at hematocrit 20\% (18\% at IPS 87\%, where 20\% was not measured) and
$\ell=\qty{270}{\micro\meter}$; all fifteen conditions are shown in SI Appendix,
Fig.~\ref{fig:si-allconds}.  Bars: band score $\mathcal{M}$ [Eq.~\eqr{eq:relmod}]; dotted line:
$15\%$ threshold; dashed vertical line: boundary between the unbanded and the banded group.
(\panlab{d})~Growth rate [Eq.~\eqr{eq:growth}] of the conditions in \panlab{c} (color: IPS);
dotted line: the fastest-growing mode.
(\panlab{e})~Cohesive binding energy $E_\mathrm{int}$ [Eq.~\eqr{eq:Eint}] per condition (color:
IPS; shape: hematocrit).  Dashed line: $E_\mathrm{buoy}$ [Eq.~\eqr{eq:onset}], the predicted
boundary between unbanded and banded conditions; shaded: simulated onset window.
(\panlab{f})~Spectra of the five banded samples of Ref.~\cite{maurer2025band}, as in
Fig.~\ref{fig:methods}\panlab{f}: measurement (blue solid; at IPS 63 and 90\%, mean of 50 frames,
shaded: 16th to 84th percentile; otherwise one frame), present model at
$\ell=\qty{270}{\micro\meter}$ and the cohesive binding energy (red dashed; mean of three random
perturbations; Materials and Methods) and simulation of Ref.~\cite{maurer2025band} (orange dotted;
hematocrit series only), each normalized to its maximum.  Triangles: centroids (filled:
measurement; open: simulations); centroids and distances in SI Appendix,
Table~\ref{tab:si-spectra} and Fig.~\ref{fig:si-spectra}\panlab{a}.}
\end{figure*}

\looseness=-1 The measured drive and the stiffness length from the band spacing now fix every term of the
growth rate, and the onset of band formation follows without a further parameter.  The
experiments of Ref.~\cite{maurer2025band} (SI Appendix there) vary the Percoll concentration at a
fixed volume fraction of 3\% [Fig.~\ref{fig:bands}\panlab{a}]; the strongest of them is the sample
depicted in Fig.~\ref{fig:methods}\panlab{d},\panlab{e}, which provided the band spacing.  The
Fourier transform that gave the spacing also classifies the samples: as a fraction of each
profile's resolvable power, the window between $2$ and \qty{5}{\milli\meter} holds 4\% and 3\% at
IPS 0 and 27\%, and 27\% and 46\% at IPS 63 and 90\% [Fig.~\ref{fig:bands}\panlab{b}; SI Appendix,
section S7].  The experimental onset therefore lies between IPS 27 and 63\%, the two neighboring
concentrations of the series.

\looseness=-1 The full one-dimensional model, solved with the measured drive of each of the fifteen conditions
and with $\ell=\qty{270}{\micro\meter}$, within one standard deviation of the value from the
band spacing, agrees with this grouping [Fig.~\ref{fig:bands}\panlab{c} and SI Appendix,
Fig.~\ref{fig:si-allconds}].  Across conditions only the drive changes, through $n_c$ and
$W_\mathrm{tw}(\mathrm{IPS})$; $\ell$ is the same for all, so that $\mu=\ell^{2}\nu$ follows
$\nu$, and the ordering of the conditions comes from the measured drive alone.  The band score,
i.e., the relative modulation of the simulated end state (Materials and Methods), is $2.9$ to
$4.9\%$ for the eight conditions at IPS\,50\% and below and $30$ to $75\%$ for the seven at
IPS\,60\% and above, so that a band-score threshold of $15\%$ separates them.  The simulated onset window, i.e., the interval between the largest binding
energy that stays unbanded and the smallest that bands, is $16.2$ to \qty{28.2}{\atto\joule}.
The end-state spacing of the seven banding runs, read with the same centroid as the measured profiles, is
\qty{2.25}{\milli\meter} ($2.23$ to \qty{2.34}{\milli\meter}), against \qty{2.40}{\milli\meter} from
Eq.~\eqr{eq:lambda} and the measured $\Lambda_\mathrm{exp}=2.3\pm\qty{0.2}{\milli\meter}$; since $\ell$
was obtained from the spacing, this agreement is a consistency check.  The model also predicts
when the pattern appears, because neither $\ell$ nor the drive involves a rate: the seven banding
conditions reach the band-score threshold between $48$ and \qty{69}{\minute}, against a
centrifugation of \qty{60}{\minute} (SI Appendix, section S10).

\looseness=-1 The growth rate explains the grouping.  With the closure of Eq.~\eqr{eq:Eint}, the peak growth
rate of Eq.~\eqr{eq:growth} is
$\sigma_{\max}=E_{\mathrm{int}}/(4\varphi_{\mathrm{gel}}\zeta\ell^{2})-\sigma_{\mathrm{buoy}}$, so
that the homogeneous suspension bands where
$E_{\mathrm{int}}>4\varphi_{\mathrm{gel}}\ell^{2}aVG$, i.e., about \qty{21}{\atto\joule} at
$\ell=\qty{270}{\micro\meter}$.  At IPS\,50\% and below, $\sigma$ stays negative at every
wavenumber, whereas at IPS\,60\% and above, a band of wavenumbers around $k^{*}$ grows
[Fig.~\ref{fig:bands}\panlab{d}].  A nearly identical threshold follows from a comparison of the binding energy with the buoyant stabilization of the imposed
gradient,
\begin{equation}
E_{\mathrm{int}} \gtrsim E_{\mathrm{buoy}} = a\,V\,\sigma_\rho\,r_c .
\label{eq:onset}
\end{equation}
Here, $\sigma_\rho$ is the spread of intrinsic cell densities and
$r_c=(3V/4\pi)^{1/3}\approx2.8~\upmu\mathrm{m}$ the displacement over which the density
mismatch acts, which is taken as the equivalent-sphere radius of a cell.  With $a=2000\,g$,
$V=90~\upmu\mathrm{m}^3$~\cite{evans1972improved} and $\sigma_\rho\approx4~\mathrm{kg\,m^{-3}}$,
i.e., the standard deviation of the intrinsic density distribution resolved by Percoll gradient
centrifugation~\cite{maurer2022continuous,maurer2025band}, one obtains
$E_{\mathrm{buoy}}\approx20$\,aJ.  The two thresholds coincide for
$\ell=\sqrt{\sigma_\rho r_c/(4\varphi_{\mathrm{gel}}G)}=\qty{264}{\micro\meter}$, within the
uncertainty of the value from the band spacing.  Equation~\eqr{eq:onset} contains no length, and
both of its sides are measured.

\looseness=-1 Because $E_{\mathrm{int}}$ grows with the depletant concentration through the measured linear bond
law, Eq.~\eqr{eq:onset} predicts one critical Percoll concentration for all confocal samples.  In
Fig.~\ref{fig:bands}\panlab{e}, where $E_{\mathrm{int}}$ is plotted against IPS for every sample,
it is the horizontal dashed line $E_{\mathrm{int}}=E_{\mathrm{buoy}}$, and conditions above it are
predicted to band.  All fifteen measured energies fall on the correct side of it: the eight
conditions at IPS\,50\% and below carry $E_{\mathrm{int}}=4.5$ to $\qty{16.2}{\atto\joule}$, the
seven at IPS\,60\% and above carry $28.2$ to $\qty{60.7}{\atto\joule}$, and
$E_{\mathrm{buoy}}=\qty{19.6}{\atto\joule}$ falls in the gap and inside the simulated onset
window.  This reproduces the observed onset, between IPS 27 and 63\%, for every confocal sample
between hematocrit 15 and 25\%.

\subsection*{Band spectra of the present model}

\looseness=-1 The five banded samples of Ref.~\cite{maurer2025band} are IPS 63 and 90\% at
$\langle\psi\rangle=3\%$, and $\langle\psi\rangle=2$, $3$ and $4\%$ at an IPS of about 76\%.  The
stiffness length was taken from the sample at IPS 90\%, so that the other four test it.  We
simulated all five with $\ell=\qty{270}{\micro\meter}$ on $1024$ grid points, at the cohesive binding
energy of each sample (Materials and Methods; SI Appendix, section S13).  All five form bands by
\qty{90}{\minute}; the one at IPS 63\% crosses the band-score threshold at $76$ to \qty{78}{\minute},
just after the \qty{75}{\minute} at which the spectra are taken.  The simulated centroids
lie between $2.45$ and \qty{2.50}{\milli\meter}, around $\Lambda^{*}=\qty{2.40}{\milli\meter}$; on
the $256$ points of the onset map, the centroid is \qty{2.25}{\milli\meter}.  The measured centroids
($2.24$ to \qty{2.73}{\milli\meter}, mean \qty{2.42}{\milli\meter}, standard deviation
\qty{0.20}{\milli\meter}) lie on average \qty{0.16}{\milli\meter} from the simulated ones (mean
\qty{2.46}{\milli\meter}) [Fig.~\ref{fig:bands}\panlab{f}; SI Appendix, Fig.~\ref{fig:si-spectra}\panlab{a}].  The sample at IPS 90\% is measured at
\qty{2.24}{\milli\meter} and simulated at \qty{2.45}{\milli\meter}.

\looseness=-1 For the hematocrit series, the present model lies $0.1$ to \qty{0.3}{\milli\meter} from the measured
centroids and the simulation of Ref.~\cite{maurer2025band} $0.8$ to \qty{1.2}{\milli\meter}.  The
earth mover's distance between simulated and measured spectra (SI Appendix, Eq.~\eqr{eq:w1}; $0.10$
corresponds to a shift of about $10\%$ in wavelength) is $0.16$ to $0.20$ for the present model and $0.26$ to $0.39$ for that
simulation in this series; it is $0.23$ and $0.15$ at IPS 63 and 90\%.  The gain lies in the position
of the spectrum: stretched in wavelength until its centroid meets the measured one, the simulation
of Ref.~\cite{maurer2025band} reaches $0.12$ to $0.24$, and the stretch corresponds to $\ell=249$ to
\qty{281}{\micro\meter} instead of the \qty{397}{\micro\meter} of its kernel.  At
$\langle\psi\rangle=4\%$, a scan of $\ell$ from $230$ to \qty{330}{\micro\meter} moves the simulated
centroid from $2.0$ to \qty{2.8}{\milli\meter}, along $\Lambda^{*}$, and the distance falls from
$0.38$ to $0.13$ at \qty{290}{\micro\meter} (SI Appendix, Fig.~\ref{fig:si-spectra}\panlab{b},\panlab{c}).

\looseness=-1 One value of $\ell$ therefore gives the mean band spacing of both series.  The residuals equal the
spread between the samples, each of which is one realization.  The three hematocrit samples share one
simulated spectrum, because at equal binding energy the drive scales as $1/\langle\psi\rangle$ and
the flux as $\langle\psi\rangle$, so that the model carries no hematocrit dependence (Discussion).
The measured maxima near $1.6$ and
\qty{1.9}{\milli\meter} at IPS 90\% and the tallest peak at
$\langle\psi\rangle=4\%$, \qty{4.0}{\milli\meter} [Fig.~\ref{fig:bands}\panlab{f}], are absent from the model, whose spectra are
narrower (SI Appendix, Fig.~\ref{fig:si-width}).

\begin{figure*}[t!]
\includegraphics[width=\textwidth]{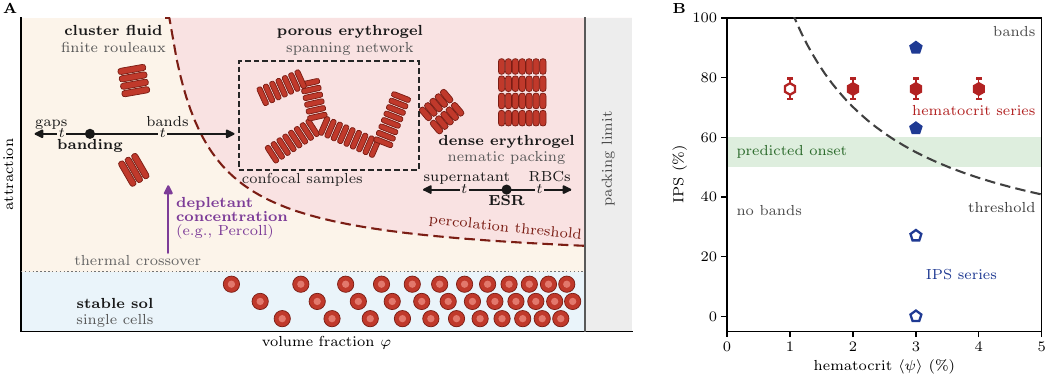}
\caption{\label{fig:map}
The samples in the state map of RBC suspensions, and band formation in the plane of hematocrit
and Percoll concentration.
(\panlab{a})~Scheme of the state map of RBC suspensions at rest, after
Ref.~\cite{trappe2001jamming} and F.~M.~Maurer (dissertation, Saarland University, 2026): below the
thermal crossover, where a bond is no deeper than a few $k_BT$, single cells form a stable sol;
above it, finite rouleaux form a cluster fluid, which becomes a porous erythrogel beyond the
percolation threshold (dashed) and a dense erythrogel of aligned stacks at the packing limit.
Arrow: increase of attraction with the depletant concentration.  Dots and arrows: banding into
bands and gaps, and erythrocyte sedimentation (ESR), over time $t$.  Dashed box: the confocal samples.  The scheme has no numerical
axes, and its percolation threshold is distinct from the band threshold of \panlab{b}.
(\panlab{b})~Band formation in the plane of hematocrit and Percoll concentration.  Pentagons: the IPS series at
3\% (Figs.~\ref{fig:methods} and \ref{fig:bands}); hexagons: the hematocrit series of
Ref.~\cite{maurer2025band} [Fig.~\ref{fig:methods}\panlab{f}], at an IPS of $76\%$ from the densities of
its two media, 1.089 and \qty{1.097}{\gram\per\milli\liter}.  Filled: bands; open:
no bands.  Shaded: predicted onset, between the IPS of the strongest unbanded and of the weakest
banded confocal condition (Fig.~\ref{fig:bands}\panlab{e}).  Error bars: range of IPS between the
two media.  Dashed: schematic threshold consistent with both series, along which the Percoll
concentration needed for bands decreases with increasing hematocrit.}
\end{figure*}

\section*{Discussion}
\looseness=-1 In this study, we showed that an interaction characterized through independent microscale
measurements, i.e., the coordination number $n_c$ from confocal pair distributions and the bond
depth $W_\mathrm{tw}(\mathrm{IPS})$ from optical tweezers, reproduces the band instability.  Their
product predicts the observed critical Percoll concentration for every confocal sample studied,
without any fitted interaction strength.  In the earlier description of the same
instability~\cite{maurer2025band}, the interaction was assumed, and the drive of the kernel used
there corresponds, in the same solver and at the same volume fraction, to a binding energy of
about \qty{820}{\atto\joule}, i.e., $14$ to $29$ times the measured values of the banding
conditions (SI Appendix, section S1).  The measured binding energies, in contrast, lie within a
factor of $3$ of the threshold.  Percoll is a convenient medium for such measurements: as a
single-component suspension, it reaches aggregation forces above physiological values, which
fibrinogen and dextran do not reach and which otherwise require plasma-based solutions with their
donor-to-donor variation, and it is commercially available.

\looseness=-1 The structure behind this energy is that of a network of rouleaux: a cell
has about three neighbors in the confocal samples, two of them along its chain in the most frequent
case, and the cross-links between chains supply the remainder.  Such networks span the sample, as
dense aggregating RBC suspensions are known to form gels that collapse under
gravity~\cite{darras2022gel,dasanna2022gel}.

\looseness=-1 In the state map of RBC suspensions [Fig.~\ref{fig:map}\panlab{a}], the band samples start as
dilute suspensions, from a stable sol without Percoll to a fluid of finite clusters at high
Percoll concentration, whereas the confocal samples are spanning networks.
Figure~\ref{fig:map}\panlab{b} places both band series of Ref.~\cite{maurer2025band} in the plane of
hematocrit and Percoll concentration, together with the predicted onset (shaded), which does not
depend on the bulk volume fraction in the closure used here.  The IPS series runs vertically at
$\langle\psi\rangle=3\%$ (pentagons): its samples at IPS 0 and 27\% lie below the predicted onset
and form no bands, and those at 63 and 90\% lie above it and form bands.  The hematocrit series
runs horizontally at an IPS of about 76\% (hexagons), above the predicted onset.  Its samples at 2
to 4\% form bands, as predicted, whereas the sample at 1\% forms none.  The two series therefore
suggest a threshold along which the Percoll concentration needed for bands decreases with
increasing hematocrit [Fig.~\ref{fig:map}\panlab{b}, dashed].  A dependence of the drive on the
bulk volume fraction, e.g., through the rate at which cells meet in a dilute suspension, is the
next ingredient that a complete description requires.

\looseness=-1 Whereas the onset of band formation follows from the measured drive, the spacing of the bands is
set by the stiffness length.  The pair structure does not contain this length: evaluated on the
measured $g(r)$, the stiffness length grows with the field of view as it does for an uncorrelated
suspension, $\ell\simeq R/\sqrt{10}$.  In the model, the bands are the fastest-growing mode,
sharpened and frozen in, and the simulated pattern has the spacing of that mode
(\qty{2.25}{\milli\meter} on the grid of the onset map and $2.45$ to \qty{2.50}{\milli\meter} on the
finer grid, against \qty{2.40}{\milli\meter}).  The measured band spacing is therefore the macroscopic measurement of
$\ell$, and one value gives the mean spacing of the five banded samples of both series
[Fig.~\ref{fig:bands}\panlab{f}].  The same value of $\ell$ also gives the drive at which the simulated transition is
sharpest and the time at which bands appear (SI Appendix, sections S9 and S10).  Horizontal bands
further require rouleaux that stack along the field, as observed under centrifugation in
Ref.~\cite{hoffman2006directly}; in the measured structure, growth along the field overtakes
growth in the plane just above the simulated onset window (SI Appendix, section S8).  In the
pair-level theory of colloidal phase separation~\cite{dhont1992spinodal}, the stiffness is a
moment of the pair force weighted by the fifth power of the distance, so that it is set by the
range of the interaction.  The measured potential covers the depletion well, which extends over
micrometers, and is taken to vanish beyond it (Methods).  A stiffness length of a few hundred
micrometers therefore requires an interaction or a structure on that scale, such as a mesoscale
structure of the gel, or a mechanism outside that theory, such as hydrodynamic coupling.
Profiles recorded during centrifugation would decide this, because they would show
whether the pattern grows in place at its final wavelength; such data do not exist for the
present series.

\section*{Materials and Methods}

\subsection*{Sample preparation}
\looseness=-1 Human blood was withdrawn from healthy volunteers after explicitly obtaining their informed
consent.  Blood withdrawal and handling were performed according to the Declaration of Helsinki
and were approved by the ethics committee ``\"{A}rztekammer des Saarlandes'' (No 176/21) and by
the Ethics Committee Research UZ/KU Leuven (S69804).  For the band-pattern measurements, blood
was drawn by venous sampling into EDTA tubes, whereas for the optical-tweezer and confocal
experiments it was obtained by finger prick.  The samples were washed three times by
centrifugation ($1700\times g$, \qty{5}{\minute}) and resuspension, twice in phosphate-buffered
saline (PBS, Sigma Aldrich) and once in the relevant buffer.  For confocal imaging, the washed
pellet was resuspended at \qty{60}{\micro\liter} packed RBCs in \qty{800}{\micro\liter} PBS and
stained with \qty{0.2}{\micro\liter} CellMask Deep Red Plasma Membrane Stain (Invitrogen,
Waltham, MA, USA) for \qty{5}{\minute} at room temperature, followed by three more
washes.  Isotonic Percoll suspensions (IPS) at 300\,mOsM were prepared by mixing $10\times$ PBS
with stock Percoll and titrating to pH 7.4 with \ce{HCl}.  IPS $x\%$ denotes a medium
containing $x\%$ (v/v) of this suspension.

\subsection*{Optical tweezer force measurements}
\looseness=-1 The first measurement quantifies the depth of the pair bond.  RBC doublets were disaggregated
in IPS diluted with PBS at volume ratios of 25:75, 30:70, 35:65, 40:60, 45:55 and 50:50, with
the cells diluted 1:500 from whole blood.  In addition, a stock suspension of
\qty{3}{\micro\meter} polystyrene beads (Flyka, Germany; $\sigma\le\qty{0.1}{\micro\meter}$)
was diluted 1:100 in PBS and mixed with the cell suspension, which gave a few beads per field
of view.  During disaggregation, one trap held the aggregate while a second trap, holding a
bead attached to the opposite cell, was displaced stepwise, as shown in
Fig.~\ref{fig:Tweezers}\panlab{a}.  Under load, the bead lags behind the center of the moving trap
by $\Delta x$, so that the disaggregation force at each step is given by
\begin{equation}
    F = k_\mathrm{trap}\,\Delta x,
\end{equation}
where $k_\mathrm{trap}$ is the trap stiffness~\cite{neuman2004optical}.  The instrumentation is described in
SI Appendix, section S11.

\looseness=-1 Following the working hypothesis stated in Results, only the first, depletion peak of each force
curve enters the analysis; the second, bridging peak was not always recorded completely, because
the cells could not be fully disaggregated in all cases.  On each curve, the depletion
peak and the first minimum beyond it are located, the latter defining the outer edge of the
depletion well.  The curves are then averaged into a single well shape, whose amplitude is set
by the linear law $F_\mathrm{peak}(\mathrm{IPS})$ of Fig.~\ref{fig:Tweezers}\panlab{c}.
Integrating the force inward from the outer edge, where the potential is assumed to vanish,
yields the pair potential
\begin{equation}
U(r) = -\!\int_r^{r_\mathrm{cut}}\! F(r')\,\mathrm{d}r' ,
\label{eq:Uint}
\end{equation}
and the bond depth is defined as its minimum, $W_\mathrm{tw}(\mathrm{IPS})=\left|\min_r U(r)\right|$.
The upper limit $r_\mathrm{cut}$ is that first minimum, so that the integral covers the
depletion well alone and stops short of the bridging peak.  The coordinate of the integral is
the imposed displacement of the moving trap, i.e., the quantity that the experiment controls.
Therefore, $W_\mathrm{tw}$ is the work done against the bond in separating the pair.  Because the
well shape is common to all concentrations and only its amplitude varies, $W_\mathrm{tw}$ is
proportional to the measured peak force, $W_\mathrm{tw}=\ell_w F_\mathrm{peak}$, with an
effective width $\ell_w=\qty{1.13}{\micro\meter}$ that is, by this construction, the same for all
conditions; the resulting depths span $1.4$ to \qty{10.0}{\atto\joule} over IPS 25 to 87\%.
The same construction defines the normalized well shape
\begin{equation}
s(r) = U(r)/W_\mathrm{tw}, \qquad \min_r s(r) = -1 ,
\label{eq:shape}
\end{equation}
which is used in the athermal test of SI Appendix, section S3.

\subsection*{From confocal imaging to the pair correlation function}
\looseness=-1 The second measurement quantifies how many neighbors a cell has.  In order to prevent the
gravitational collapse of the networks during imaging, the IPS
($\rho_{\mathrm{IPS}}=\qty{1.120}{\gram\per\milli\liter}$) was diluted with mixtures of PBS
($\qty{1.005}{\gram\per\milli\liter}$) and Optiprep, an iso-osmotic iodixanol
medium~\cite{ford1994iodixanol} (OP; Serumwerk Bernburg, Germany;
$\qty{1.34}{\gram\per\milli\liter}$), and the PBS:OP ratio was adjusted before each experiment
so that the medium matched the mean cell density $\rho_{\mathrm{RBC}}$.  The stained pellet was
suspended at a volume fraction of $\varphi_{\mathrm{RBC}}=0.18$ to $0.3$ in IPS:PBS-OP mixtures
with volume ratios of 25:75, 35:65, 40:60 and 50:50.  The analyzed set comprises fifteen
conditions, which span hematocrit 15 to 25\% and IPS 25 to 87\%.  A series at a hematocrit of
30\% is excluded, because the segmentation reaches its limits in these densest and most strongly
overlapping stacks; consistent with this, its first-shell coordination varies non-monotonically
with the depletant concentration and falls below that of the more dilute samples at the same IPS.
Four of the fifteen conditions (IPS\,25\% at
hematocrit 25\%, IPS\,50\% at 20 and 25\%, and IPS\,60\% at 20\%) belong to an earlier series in
which the density matching was less precise; imperfect matching can affect the condensation of
aggregates into larger clusters.  Without these four conditions, the binding energies of
Fig.~\ref{fig:bands}\panlab{e} span $5.1$ to \qty{14.0}{\atto\joule} for the unbanded and $28.2$
to \qty{60.7}{\atto\joule} for the banded group, and $E_{\mathrm{buoy}}$ still falls in the gap.  The volume fraction of each sample was verified from the slice-wise
two-dimensional segmentation of the $z$-stacks.  Within a sample, it is not constant: cells
migrate toward the center of the channel during filling, aggregation redistributes them, and
the detection efficiency decreases with depth.  The hematocrit labels therefore refer to the
prepared suspensions.  These are the concentrations at which the \emph{structure} was probed,
and they were chosen to test how crowding shapes the pair correlation; they should not be
confused with the local volume fraction of the aggregated network in a centrifuged band, which
is not accessible in these experiments.  Dilute suspensions at a volume fraction of 3\% were
imaged in the same way at IPS 0, 20 and 80\% (SI Appendix, section S12).

\looseness=-1 The cells were imaged by confocal fluorescence microscopy and located by three-dimensional
instance segmentation of the $z$-stacks; the acquisition, deconvolution and segmentation
procedures are described in SI Appendix, section S11.  Isotropic pair correlation
functions $g(r)$~\cite{hansen2013theory,allen2017computer} were
then computed from the segmented centroids, using an in-house Python script, with an analytic correction for the part of each spherical shell that falls
outside the field of view [SI Appendix, section S11, Eq.~\eqr{eq:shellvol}].  Each $g(r)$ is
normalized by the number density of its own sample, so that the first-shell integral at the
sample volume fraction gives the coordination number $n_c$ of Eq.~\eqr{eq:nc}.  The first shell
starts at the first bin at which $g(r)$ exceeds $5\%$ of its peak value, which suppresses isolated
pair counts at separations below contact, and ends at the first minimum beyond the peak.
Starting the shell at the first nonzero bin instead raises the first-shell integral by 0 to $9\%$
(mean $5\%$) across the fifteen conditions.  Touching
neighbors were counted independently on the segmentation masks (SI Appendix, section S1).  The
density of the bonded phase, $\varphi_{\mathrm{gel}}=0.30$, which enters the binding energy of
Eq.~\eqr{eq:Eint}, is the same for every condition; the consequences of this choice are
quantified in SI Appendix, section S1.

\subsection*{Macroscopic band patterns}
\looseness=-1 Band patterns were prepared in \emph{pre-formed linear} density gradients, which were laid down
before centrifugation with a syringe-pump gradient former (SI Appendix, section S11), the second of
the two protocols of Ref.~\cite{maurer2025band}.  Both series analyzed here were prepared in this
way: the hematocrit series shown in the main text of Ref.~\cite{maurer2025band} and the series at
varying Percoll concentration shown in its SI Appendix.  In contrast to the self-forming protocol, the gradient is not built by the centrifugation
itself; the run only lets the cells find their isodensity positions, which is why
a moderate acceleration suffices.  The density-matching point was held fixed while the Percoll
concentration was varied between conditions, and the target density was restored by blending
the Percoll suspension with Optiprep.  The two syringe solutions carried equal Percoll content
at the mean cell density $\rho_\mathrm{RBC}\pm\qty{0.005}{\gram\per\centi\meter\cubed}$, chosen to straddle
the intrinsic spread of cell densities.  The tubes were then centrifuged (HERMLE Z 36 HK)
at $2000\times g$, with acceleration/deceleration setting 0/0, at \qty{22}{\celsius}.

\looseness=-1 For the series shown in Fig.~\ref{fig:bands}\panlab{a}, the laboratory record gives the donor's mean
cell density as \qty{1.1028}{\gram\per\milli\liter}, and the two syringe solutions
were set $\pm\qty{0.007}{\gram\per\milli\liter}$ around it.  The four media contained 0, 30, 70
and 100\% Percoll suspension with the balance Optiprep, which, with the $0.90$ stock fraction,
corresponds to IPS 0, 27, 63 and 90\%.  The cell volume fraction was 3\%, the
tubes had a diameter of \qty{16}{\milli\meter}, which sets the image scale, and
centrifugation lasted \qty{60}{\minute}.

\subsection*{Image analysis of the band patterns}
\label{meth:lambda}
\looseness=-1 The band spacing was measured on the tube photographs of Ref.~\cite{maurer2025band} (SI Appendix
there), i.e., the four samples of Fig.~\ref{fig:bands}\panlab{a}, read from the original
camera frames.
Each tube is located, rotated to vertical and calibrated on its own
diameter of \qty{16}{\milli\meter}, which gives \qty{20}{\micro\meter} per pixel.  The mean color
of every row over the central 60\% of the tube is converted to an optical density
$-\log_{10}(I/I_0)$, which is monotone in the number of cells the light crosses at these
concentrations~\cite{roggan1999optical,meinke2007optical}; a monotone measure suffices, because
the spacing is read from the position of a periodicity.  The series comprises fifty frames taken
at eight exposures in two sessions, all of which are analyzed.  The detrended profile is
Fourier transformed, and the spacing is the power-weighted centroid of the spectrum over the
band window, $1.2$ to \qty{5}{\milli\meter}, which is stable between frames of the same
sample.  The three samples of the hematocrit series of Ref.~\cite{maurer2025band}
[Figs.~\ref{fig:methods}\panlab{f} and \ref{fig:bands}\panlab{f}] were read from their raw frames
with the same profile preparation.  For the sample of Fig.~\ref{fig:methods}\panlab{f}, the
tallest peak in the band window is also quoted, with the half-power interval as its uncertainty,
for the measurement and for the published simulation; only one frame of each sample exists, so
that its stability between frames cannot be tested.  The detrending
and the grid of analysis choices are given in SI Appendix, sections S7 and S11.

\subsection*{Numerical model}
\looseness=-1 The model of Eq.~\eqr{eq:ddft_main} is solved in a linear density gradient with the measured
cohesive binding energy as the sole interaction input.  The reduction of Eq.~\eqr{eq:ddft_main} to the linear growth
rate is given in SI Appendix, section S1, and the numerical scheme and its parameters in
section S11 and Table~\ref{tab:numu}.  The runs use
$256$ grid points and are integrated over \qty{90}{\minute}.

\looseness=-1 Each run is classified by a single scalar, which we call the \emph{band score}.  The end-state
profile $\psi(z)$ is first passed through a three-point filter (weights $1/4$, $1/2$, $1/4$,
applied three times; SI Appendix, section S11), then restricted to the interior
$30$ to $70\%$ of the simulated tube to avoid the accumulation layers at either end,
and detrended by a least-squares cubic.  The band score is defined as the
root-mean-square of what remains, divided by the mean volume fraction over the same interval,
\begin{equation}
\mathcal{M}\;=\;\frac{\mathrm{rms}\bigl[\,\psi-\psi_{\mathrm{cubic}}\,\bigr]}
                     {\langle\psi\rangle}\Bigg|_{\,0.3L\,\le\, z\,\le\, 0.7L} ,
\label{eq:relmod}
\end{equation}
where $L$ is the length of the tube; $\mathcal{M}$ is quoted in percent, and
$\mathcal{M}>15\%$ marks a banded state.  The threshold
is uncritical, because the scores fall into two well-separated groups: unbanded runs
stay below about $5\%$, the level of the residual sorting structure, whereas banded runs
saturate above $30\%$, so that any threshold in between gives the same
classification.  The \emph{simulated onset window} is bounded by the cohesive binding energies
of the two conditions on either side of the transition: the largest $E_\mathrm{int}$
without bands and the smallest with bands.

\looseness=-1 The spectra of Figs.~\ref{fig:methods}\panlab{f} and \ref{fig:bands}\panlab{f} come from runs on $1024$ grid points,
since at $256$ points a ripple from the sorting stage sets the spectral maxima.  Each sample is run
with $\ell=\qty{270}{\micro\meter}$, its cohesive binding energy with the drive divided by the
volume fraction after sorting, $0.62\langle\psi\rangle$, and three random perturbations of rms
amplitude $1\%$ added at \qty{40}{\minute}.  A numerical diffusion term gives each density class a width of
\qty{100}{\micro\meter}.  Centroid and earth mover's distance are taken over the band window at
\qty{75}{\minute} (SI Appendix, section S13).  Claude Opus 5.5 (Anthropic)
assisted with code and text.

\subsection*{Data, Materials, and Software Availability}
\looseness=-1 The analysis and simulation code, including the $g(r)$ scripts, and processed data (force
curves, pair distributions, band profiles, simulation output) are available on GitHub
(\href{https://github.com/FelixMaurer/percoll-gr}{\nolinkurl{github.com/FelixMaurer/percoll-gr}}) and archived on Zenodo (\href{https://doi.org/10.5281/zenodo.25008745}{\nolinkurl{doi.org/10.5281/zenodo.25008745}}), and the raw force
curves and tube photographs on Zenodo (\href{https://doi.org/10.5281/zenodo.25008741}{\nolinkurl{doi.org/10.5281/zenodo.25008741}}).  The confocal stacks with Omnipose masks
(\href{https://doi.org/10.48804/VAPVWP}{\nolinkurl{doi.org/10.48804/VAPVWP}}) and the Omnipose model with training data and segmentation script
(\href{https://doi.org/10.48804/CNL04Y}{\nolinkurl{doi.org/10.48804/CNL04Y}}) are in the KU Leuven Research Data Repository and become
public on publication.

\acknow{C.H. was funded by a doctoral fellowship of the Research Foundation - Flanders (FWO), Grant No. 1108426N. We thank Jan K.~G.~Dhont (Forschungszentrum J\"ulich) for discussions on the theoretical description of band formation.  A.D. acknowledges support from The Royal Society through a Research Grant (RGS\textbackslash{}R1\textbackslash{}261010).  A.D. and C.W. acknowledge support from the Deutsche Forschungsgemeinschaft (DFG, German Research Foundation), Project number 555960810 (``Band patterns of erythrocytes induced by density gradients (BAND-ID)'').}
\showacknow{}

\bibliography{references}

\end{document}


\maketitle

\SItext

\subsection*{S1. From the transport equation to the moments and the growth rate}
\label{app:moments}

In this appendix, we carry out step by step the reduction that is quoted in the main text,
i.e., the chain transport equation $\rightarrow$ Taylor (gradient) expansion $\rightarrow$ the
two moments $\rightarrow$ the growth rate.

\paragraph*{(i) The transport equation.}
The macroscopic model describes the overdamped dynamics of the conserved cell number density
$n(\mathbf r,t)=\varphi/V$ in the centrifuge~\cite{maurer2025band}, i.e., it is a dynamic density
functional theory formulated at the level of the one-particle density~\cite{marconi1999dynamic}.
A cell of volume $V$ and intrinsic density $\rho$, subject to the drag $\zeta$, moves at the
velocity $\mathbf v=\mathbf f/\zeta$ at which the drag balances the force $\mathbf f$.  The force
is the net buoyancy in the imposed Percoll gradient together with the pair force of all other
cells.  With $z$ the height above the bottom of the tube and the centrifugal acceleration $a$
pointing toward the bottom, the conservation of cell number gives
\begin{equation}
\partial_t n = -\nabla\!\cdot(n\mathbf v),\quad
\mathbf v = -\frac{aV}{\zeta}\bigl(\rho-p(z)\bigr)\hat{\mathbf z}
 - \frac{1}{\zeta}\!\int\! n(\mathbf r')\,\nabla u(|\mathbf r-\mathbf r'|)\,\mathrm d^3r',
\label{eq:ddft}
\end{equation}
where $p(z)$ is the density of the medium and $u$ is the effective pair interaction in the
crowded suspension, which already contains the pair structure [main text,
Eq.~\eqr{eq:ucoh}].  A cell denser than the medium ($\rho>p$) therefore moves toward the bottom.

\paragraph*{(ii) Reduction to one axis.}
For a profile that depends only on $z$, only the axial component of the pair force contributes,
and the integral over $\mathbf r'$ can be split into an integral over the axial position $z'$
and one over the transverse plane at that position.  With $t=z-z'$ and $r_\perp$ the transverse
distance, the transverse integral of the axial force is
\begin{equation}
\int\!\mathrm d^2r_\perp\,\partial_t\,u\bigl(\sqrt{t^2+r_\perp^2}\bigr)
=\frac{\mathrm d}{\mathrm dt}\,2\pi\!\int_{|t|}^{\infty}\! r\,u(r)\,\mathrm dr
=-2\pi\,t\,u(|t|) ,
\end{equation}
where the transverse integral was written in terms of $r=\sqrt{t^2+r_\perp^2}$.  The axial
velocity produced by the interaction is therefore
\begin{equation}
v_{\mathrm{agg}}(z)=-\frac{2\pi}{\zeta V}\!\int\! K(z'-z)\,\varphi(z')\,\mathrm dz',
\qquad K(s)=s\,u(|s|),
\end{equation}
and the aggregation flux $J_{\mathrm{agg}}=\varphi\,v_{\mathrm{agg}}$ is Eq.~\eqr{eq:convolution}.
For an attraction ($u<0$) and a neighbor above ($z'>z$), $K<0$ and $v_{\mathrm{agg}}>0$, i.e.,
the cell moves toward its neighbor.  The odd kernel $K$ and the prefactor $2\pi/(\zeta V)$ are
thus the result of the transverse integration.

\paragraph*{(iii) Taylor expansion of the convolution.}
Because the depletion range ($\sim\upmu$m) is small compared with the band spacing ($\sim$mm),
$\varphi(z')$ may be expanded about $z$.  With $s=z'-z$, the expansion reads
\begin{equation}
\varphi(z+s)=\varphi(z)+s\,\varphi'(z)+\tfrac{s^2}{2}\varphi''(z)+\tfrac{s^3}{6}\varphi'''(z)+\dots,
\end{equation}
and inserting it term by term gives
\begin{equation}
\int\! K(s)\,\varphi(z+s)\,\mathrm ds
= \varphi\!\!\int\! K\,\mathrm ds + \varphi'\!\!\int\! sK\,\mathrm ds
+ \tfrac12\varphi''\!\!\int\! s^{2}K\,\mathrm ds + \tfrac16\varphi'''\!\!\int\! s^{3}K\,\mathrm ds+\dots
\end{equation}
Since $K$ is odd, every even moment $\int s^{2m}K\,\mathrm ds$ vanishes identically, so that
only the odd-derivative terms survive,
\begin{equation}
\int K(z'-z)\,\varphi(z')\,\mathrm dz' = \nu\,\varphi'(z)+\mu\,\varphi'''(z)+\dots,
\label{eq:gradexp}
\end{equation}
which is Eq.~\eqr{eq:gradexp_main}.  With $K(s)=s\,u(|s|)$, the two surviving moments are
$\int sK\,\mathrm ds=\int s^{2}u(|s|)\,\mathrm ds=2\int_0^\infty r^{2}u\,\mathrm dr=\nu$ and
$\tfrac16\int s^{3}K\,\mathrm ds=\tfrac16\cdot2\int_0^\infty r^{4}u\,\mathrm dr=\mu$, i.e.,
exactly Eq.~\eqr{eq:moments}: the factor $2$ counts neighbors above and below, and the factor
$1/3$ is the $1/6$ of the Taylor series times that same $2$.  Moreover, the truncation after
$\mu$ is controlled by the ratio of the interaction range to the pattern wavelength, which is
$\sim10^{-3}$ here.

\paragraph*{(iv) Linear stability.}
Inserting Eq.~\eqr{eq:gradexp} into the continuity equation, the aggregation term reads
\begin{equation}
\partial_t\varphi\big|_{\mathrm{agg}}=-\partial_z J_{\mathrm{agg}}
=\frac{2\pi}{\zeta V}\,\partial_z\!\bigl[\varphi\,(\nu\,\varphi'+\mu\,\varphi''')\bigr].
\end{equation}
We write $\varphi=\varphi_0+\delta\varphi$ about a homogeneous state $\varphi_0$ and keep terms
linear in $\delta\varphi$, which gives
\begin{equation}
\partial_t\delta\varphi\big|_{\mathrm{agg}}=\frac{2\pi\varphi_0}{\zeta V}\,
\bigl(\nu\,\delta\varphi''+\mu\,\delta\varphi''''\bigr).
\end{equation}
For a Fourier mode $\delta\varphi\propto e^{ikz+\sigma t}$, $\delta\varphi''=-k^{2}\delta\varphi$
and $\delta\varphi''''=k^{4}\delta\varphi$, so that the aggregation contributes
$(2\pi\varphi_0/\zeta V)(-\nu k^{2}+\mu k^{4})$ to the growth rate.

The buoyancy term follows from the first part of Eq.~\eqr{eq:ddft}.  In the pre-formed linear
gradient, the medium density decreases with height as $p(z)=\rho-G\,(z-z_\rho)$, where
$z_\rho$ is the height at which the medium matches the intrinsic density $\rho$ of a given cell
and $G$ is the steepness of the gradient.  A cell displaced by $\xi=z-z_\rho$ from that height
therefore moves at the velocity
\begin{equation}
v_{\mathrm{buoy}}=-\frac{aV}{\zeta}\bigl(\rho-p(z)\bigr)=-\frac{aVG}{\zeta}\,\xi ,
\end{equation}
i.e., every density class relaxes exponentially to its isodensity (isopycnic) height at the rate
$\sigma_{\mathrm{buoy}}=aVG/\zeta$, independently of its density.  In the base state, every cell
sits at its isodensity height.  A perturbation displaces the cells by a field $\xi(z,t)$, which
changes the volume fraction by $\delta\varphi=-\partial_z(\varphi_0\xi)$; since
$\partial_t\xi=-\sigma_{\mathrm{buoy}}\xi$, the perturbation decays as
$\partial_t\delta\varphi|_{\mathrm{buoy}}=-\sigma_{\mathrm{buoy}}\,\delta\varphi$, at the same
rate for every wavenumber.  Adding the two contributions gives the dispersion relation of
Eq.~\eqr{eq:growth},
\begin{equation}
\sigma(k)=\frac{2\pi\varphi_0}{\zeta V}\bigl(-\nu k^2+\mu k^4\bigr)-\sigma_\mathrm{buoy},
\qquad \sigma_\mathrm{buoy}=\frac{aVG}{\zeta}.
\end{equation}
For $\nu<0$, the term $-\nu k^{2}>0$ destabilizes long wavelengths, whereas the buoyant
relaxation $\sigma_\mathrm{buoy}$ opposes all wavelengths equally; moreover, $\mu<0$ implies
that $\mu k^{4}$ stabilizes short wavelengths.  The fastest-growing mode follows from
$\mathrm d\sigma/\mathrm dk=0$, i.e., $k^{*2}=\nu/(2\mu)$, which gives
$\Lambda^{*}=2\pi/k^{*}=2\pi\sqrt2\,\sqrt{|\mu/\nu|}$ [Eq.~\eqr{eq:lambda}], and its growth
rate is $\sigma_{\max}=2\pi\varphi_0\nu^{2}/(4\zeta V|\mu|)-\sigma_{\mathrm{buoy}}$.  A pattern
grows if $\sigma_{\max}>0$.

\paragraph*{(v) The closure of the main text.}
Assuming a locally jammed system, the main text divides the interaction term by the bulk volume
fraction $\varphi_{\mathrm{bulk}}$, evaluated at $\varphi_0=\varphi_{\mathrm{bulk}}$, and expresses $|\nu|$ through the cohesive binding energy of Eq.~\eqr{eq:Eint},
$|\nu|=VE_{\mathrm{int}}/(2\pi\varphi_{\mathrm{gel}})$.  The growth rate then reads
\begin{equation}
\sigma(k)=\frac{E_{\mathrm{int}}}{\varphi_{\mathrm{gel}}\,\zeta}\bigl(k^{2}-\ell^{2}k^{4}\bigr)
-\sigma_{\mathrm{buoy}},
\qquad
\sigma_{\max}=\frac{E_{\mathrm{int}}}{4\varphi_{\mathrm{gel}}\zeta\ell^{2}}-\sigma_{\mathrm{buoy}},
\end{equation}
so that a pattern grows for $E_{\mathrm{int}}>4\varphi_{\mathrm{gel}}\ell^{2}aVG$, independently
of $\zeta$.  This is the convention in which every simulation of the present work was run, except
those of section S13: the solver receives $\nu=-VE_{\mathrm{int}}/(2\pi\varphi_{\mathrm{gel}}\psi_0)$
with the loading volume fraction $\psi_0=0.03$ and multiplies it by the local volume fraction, which
starts at $\psi_0$.  The runs of section S13 divide by the bulk volume fraction of the column after
sorting, $\psi_b=0.624\langle\psi\rangle$.  Since
$E_{\mathrm{int}}/\varphi_{\mathrm{gel}}=n_cW_{\mathrm{tw}}/\varphi_s$, the drive in the solver
does not depend on $\varphi_{\mathrm{gel}}$; this density enters only the scale on which
$E_{\mathrm{int}}$ is quoted and, through it, the comparison with $E_{\mathrm{buoy}}$ in
Eq.~\eqr{eq:onset}.

\paragraph*{(vi) The interaction of the earlier model.}
The model of Ref.~\cite{maurer2025band} used an assumed kernel, a Lennard-Jones potential weighted
with a Gaussian pair distribution and scaled by an intensity factor.  Its sampled moments are
$\nu_K=-2.83\times10^{-30}$ and $\mu_K=-4.47\times10^{-37}$ in the units of the solver, so that
its stiffness length is $\ell_K=\sqrt{\mu_K/\nu_K}=\qty{397}{\micro\meter}$ and its
fastest-growing wavelength $\Lambda^{*}=2\pi\sqrt2\,\ell_K=\qty{3.53}{\milli\meter}$.  The drive is a small residual of two nearly
cancelling lobes, $2.5\times10^{-5}$ of each.  With the intensity factor of the linear gradient,
$0.4625$, and in the same solver at the same loading volume fraction, it corresponds to a binding
energy of about \qty{820}{\atto\joule} on the scale of Eq.~\eqr{eq:Eint}, i.e., $14$ to $29$ times
the measured values of the banding conditions, and $42$ times $E_{\mathrm{buoy}}$.

\paragraph*{The coordination number and the density of the bonded phase.}
Since each pair correlation is normalized to one at large separation, the number density of
its sample is divided out, and an absolute neighbor count requires that density to be
restored; this is the role of $\varphi_s$ in Eq.~\eqr{eq:nc}.  The result is the number of
neighbors that a cell actually has in the confocal sample, $n_c=2.1$ to $3.8$ (mean $3.0$).
This count can be compared with an independent analysis of the confocal stacks (C.H.), in which
touching segmentation masks are counted directly.  Over the eleven conditions covered by both
analyses, the ratio of $n_c$ to the mean of that direct count is $1.05$ on average ($0.89$ to
$1.37$), whereas the mode of the direct count stays close to $2$, as expected for cells in
rouleaux, and its tail toward higher coordination lengthens with increasing IPS.  The
per-condition scatter between the two counts (correlation coefficient $0.3$) reflects the
different definitions of a neighbor, i.e., centers within the first shell of $g(r)$ versus
touching masks, and the segmentation uncertainty in crowded stacks.

The touching-neighbor distributions of Fig.~\ref{fig:Tweezers}\panlab{g} were read from the
vector figure of the direct count, which gives one histogram per condition; the histograms
reproduce the printed mean of every one of the twenty-five panels of that figure.

One caveat fixes the absolute scale of $E_{\mathrm{int}}$ in the main text.  The binding energy
is quoted at the density of the bonded phase, $\varphi_{\mathrm{gel}}=0.30$, the same for every
condition, so that
$E_{\mathrm{int}}=(\varphi_{\mathrm{gel}}/\varphi_s)\,n_cW_{\mathrm{tw}}$ [Eq.~\eqr{eq:Eint}]:
the measured first shell is carried over from the sample to the bonded phase, and the factor
$\varphi_{\mathrm{gel}}/\varphi_s$, between $1.2$ and $2$, is part of the closure and not of the
measured structure.  With the closure of section S1(v), the same factor divides the
drive again, so that the simulations do not depend on it; it sets the scale on which
$E_{\mathrm{int}}$ is compared with $E_{\mathrm{buoy}}$.  The pair correlations themselves support a local density of this order:
the mean volume fraction within a sphere of radius $R$ around a cell,
$\varphi_s\,(3/R^{3})\int_0^R g(r)\,r^{2}\,\mathrm dr$, is $0.55$ ($0.41$ to $0.75$) at
$R=\qty{8}{\micro\meter}$ and $0.43$ ($0.34$ to $0.60$) at $R=\qty{10}{\micro\meter}$, averaged
over the fifteen conditions, i.e., above every sample volume fraction and comparable to or
above $\varphi_{\mathrm{gel}}$.  Alternatively, the flux could be evaluated at the density of
each sample, i.e., $E_{\mathrm{int}}=n_cW_{\mathrm{tw}}$, which would lower the binding energies
by $17$ to $50\%$ and move the simulated onset window from $16.2$ to $28.2$\,aJ to $13.5$ to
$17.4$\,aJ.  The ordering survives this choice, i.e., banding and non-banding conditions still
separate without overlap, but $E_{\mathrm{buoy}}$ would no longer fall between the two groups
for all hematocrits.  The choice thus affects the absolute scale and the margin against
$E_{\mathrm{buoy}}$ in Eq.~\eqr{eq:onset}.  Settling it rigorously requires the local volume
fraction of the aggregated network in the bands, which the present confocal measurements do not
resolve.

\subsection*{S2. Relation to the Cahn--Hilliard equation}
\label{app:ch}

The Cahn--Hilliard equation for a conserved order parameter is known to follow from a
square-gradient free energy
$\mathcal F=\int[f(\varphi)+\tfrac{\kappa}{2}(\partial_z\varphi)^2]\,\mathrm dz$ with
conserved (Model~B) relaxation $\partial_t\varphi=M\partial_z^2(\delta\mathcal F/\delta\varphi)$,
which gives~\cite{cahn1958free,cahn1961spinodal,bray1994theory}
\begin{equation}
\sigma_{\mathrm{CH}}(k) = -M\,k^{2}\bigl[f''(\varphi_0)+\kappa k^{2}\bigr].
\label{eq:chdisp}
\end{equation}
A term-by-term comparison of Eq.~\eqr{eq:chdisp} with Eq.~\eqr{eq:growth} identifies
\begin{equation}
M f''(\varphi_0) \;\longleftrightarrow\; \frac{2\pi\varphi_0}{\zeta V}\,\nu ,
\qquad
M\kappa \;\longleftrightarrow\; -\frac{2\pi\varphi_0}{\zeta V}\,\mu ,
\end{equation}
so that the destabilizing coefficient $\nu<0$ plays the role of a negative bulk curvature
$f''<0$, which is the signature of a state inside the spinodal, while $\mu$ plays that of the
interfacial stiffness $\kappa>0$.  The stiffness length of Eq.~\eqr{eq:stiff} is then the
statement $\kappa/|f''|=\ell^{2}$, i.e., that the ratio of interfacial to bulk terms defines a
length.

However, there are two differences from the classical treatment.  First, in the
Cahn--Hilliard free energy the square-gradient coefficient $\kappa$ is a parameter of its own,
independent of the bulk term $f$.  Here, in contrast, both coefficients are moments of one
interaction kernel, and the destabilizing one is measured independently as the cohesive
binding energy [Eq.~\eqr{eq:Eint}].  The observed wavelength, about
\qty{2}{\milli\meter}, is three orders of magnitude larger than the micrometer range of the
contact interaction.  Therefore, $\mu$ cannot be set by the contact itself, and the pair
structure measured over the confocal window does not determine it (section S6).  Second, Eq.~\eqr{eq:chdisp} distinguishes two wavelengths that are often conflated,
i.e., the \emph{marginal} mode $\sigma=0$ at $k_c=\sqrt{|f''|/\kappa}$ and the
\emph{fastest-growing} mode $\mathrm d\sigma/\mathrm dk=0$ at $k^*=k_c/\sqrt2$.  The pattern
that appears is the fastest-growing one, $\Lambda^{*}=2\pi\sqrt2\,\ell$ [Eq.~\eqr{eq:lambda}],
which is longer by $\sqrt2$ than the marginal $2\pi\ell$.  This distinction is not cosmetic
here, because the main text obtains $\ell$ from the observed spacing through that relation: reading the
observed spacing as the marginal wavelength instead would raise $\ell$ by $\sqrt2$ and, since
the onset threshold scales as $\ell^{2}$, would double it.  Indeed, a numerical check of the
prefactor on the solver itself, over a factor $3.2$ in $\ell$, returns
$\Lambda/\Lambda^{*}=0.98\pm0.05$ and excludes $2\pi\ell$ by $34\%$.

\subsection*{S3. The bond is athermal: the Boltzmann test}

\begin{figure}[t]
\includegraphics[width=\textwidth]{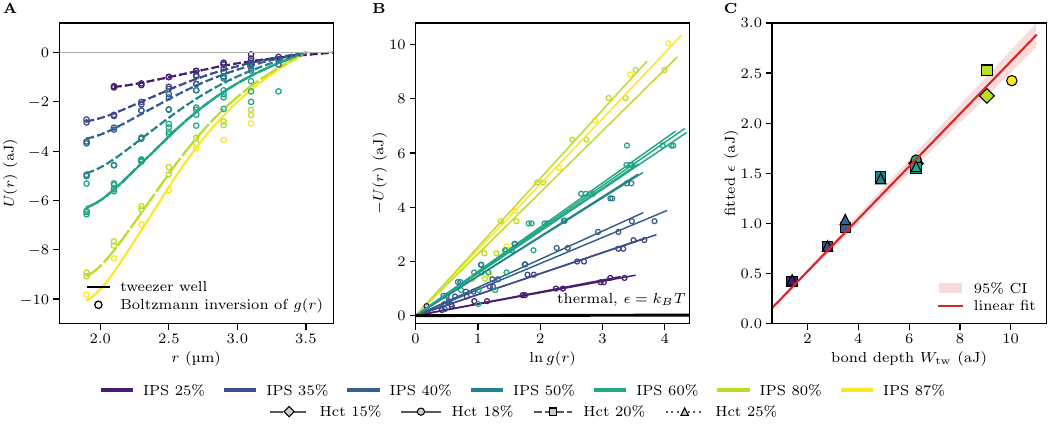}
\caption{\label{fig:pmf}
The Boltzmann test of Eq.~\eqr{eq:pmf} between the tweezer potential and the confocal structure.
(\panlab{a})~Force-derived well $U(r)=W_\mathrm{tw}\,s(r)$ (lines; color encodes IPS and line
style encodes hematocrit) together with the inverted structure $-\epsilon\ln g(r)$ (open
symbols) over the outward flank of the first coordination shell, where $\epsilon$ is fitted per
condition.  The shapes collapse.
(\panlab{b})~Parametric plot of $-U(r)$ against $\ln g(r)$.  A single Boltzmann law would place
every condition on one line of slope $\epsilon$, and the thermal law $\epsilon=k_BT$ is shown as
the near-horizontal black line.  Instead, each condition defines its own slope.
Panel \panlab{c} shows the fitted $\epsilon$ against the bond depth $W_\mathrm{tw}$, which grows
linearly ($\epsilon\simeq0.26\,W_\mathrm{tw}$, red line) and lies $10^{2}$ to $10^{3}$ times
above $k_BT$.  Conditions at equal IPS but different hematocrit coincide.
The equivalent statement, namely that the structural well depth $k_BT\ln g_\mathrm{max}$ stays
near $3.6\,k_BT$ while $W_\mathrm{tw}$ varies sevenfold, is shown in section S5.}
\end{figure}

Since the tweezer potential $U(r)$ of Eq.~\eqr{eq:Uint} and the confocal structure $g(r)$
describe the same pair of cells, a direct test of thermality is whether they are linked by the
equilibrium Boltzmann relation.  Writing $g_1(r)$ for the first-peak part of the pair
distribution, the potential-of-mean-force relation reads
\begin{equation}
g_1(r)\simeq\exp\!\left[-\frac{U(r)}{\epsilon}\right],
\qquad
U(r)\simeq-\epsilon\,\ln g_1(r),
\label{eq:pmf}
\end{equation}
with a single energy scale $\epsilon$ that, in thermal equilibrium, is required to equal $k_BT$
for every condition.  We write the tweezer well as $U(r)=W_\mathrm{tw}(\mathrm{IPS})\,s(r)$,
with $W_\mathrm{tw}$ and the IPS-independent shape $s(r)$ defined by Eqs.~\eqr{eq:Uint} and
\eqr{eq:shape} of Materials and Methods in the main text, and we obtain $\epsilon$ per condition from a least-squares
fit of $-U(r)$ against $\ln g(r)$ across the outward flank of the first shell
[Fig.~\ref{fig:pmf}\panlab{a},\panlab{b}].  Although the shapes collapse, the magnitude does
not support a thermal reading.  Indeed, the fitted scale exceeds the thermal energy by two to
three orders of magnitude, $\epsilon=0.4$ to $2.1$\,aJ ($\epsilon/k_BT\approx10^{2}$ to
$5\times10^{2}$), and it grows in proportion to the bond depth,
$\epsilon\simeq0.26\,W_\mathrm{tw}$ (Pearson $r=0.99$), without any systematic hematocrit
dependence [Fig.~\ref{fig:pmf}\panlab{c}].  Equivalently, the structural well depth
$k_BT\ln g_\mathrm{max}$ stays at $3.6\pm0.3\,k_BT$ while $W_\mathrm{tw}$ varies sevenfold
(section S5), whereas a thermal factor would require
$\ln g_\mathrm{max}=W_\mathrm{tw}/k_BT\approx10^{2}$ to $10^{3}$ and hence contact peaks of
order $10^{140}$ to $10^{1020}$, in contrast to the measured $g_\mathrm{max}\simeq23$ to $63$.
This demonstrates that an energy scale which tracks the interaction it is meant to weight is
not a temperature: the aggregated phase is athermal, i.e., its structure is set by kinetics and
geometry and not by thermal population.  Therefore, the main-text interaction is the
structure-weighted cohesive form $u(r)=-W_\mathrm{tw}g(r)$, and the aggregation strength is a
cohesive binding energy [main text, Eq.~\eqr{eq:Eint}] and not a thermal average.

\subsection*{S4. Consistency with the hypernetted-chain closure}

\begin{figure}[htb]
\includegraphics[width=0.92\textwidth]{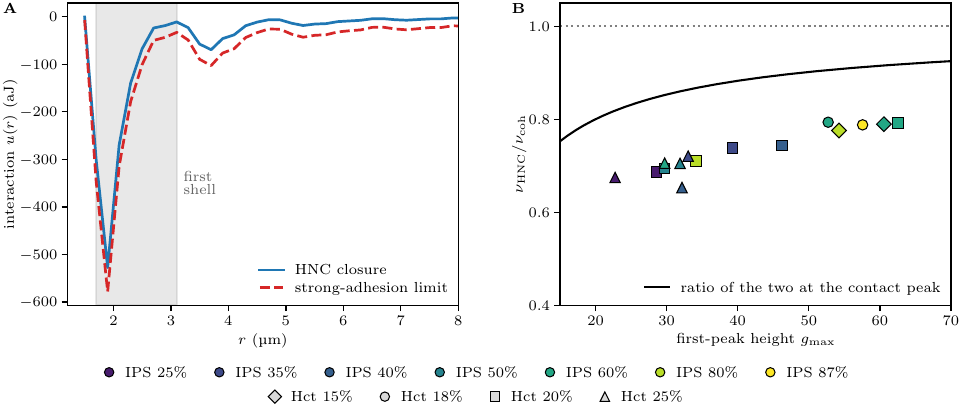}
\caption{\label{fig:hncS}
The cohesive interaction is the strong-adhesion limit of the hypernetted-chain kernel.
(\panlab{a})~The HNC interaction $u_\mathrm{HNC}=-W_\mathrm{tw}[g-1-\ln g]$ (solid) and its
strong-coupling limit $u=-W_\mathrm{tw}\,g$ (dashed) are shown for a representative condition
(Hct\,18\%, IPS\,87\%).  The shaded region marks the first coordination shell over which the
moments are taken, while the steric exclusion hole, where $-\ln g$ diverges and the closure is
inapplicable, is omitted.
Panel \panlab{b} shows the ratio of the resulting second moments,
$\nu_\mathrm{HNC}/\nu_\mathrm{coh}$, for every analyzed condition against the first-peak height
$g_\mathrm{max}$, together with the asymptotic form $(g-1-\ln g)/g$ evaluated at the peak.
Here, the line depicts an upper bound, since $g<g_\mathrm{max}$ over the flanks of the shell.
The two closures agree to $\simeq0.72$ and converge as the bond deepens.}
\end{figure}

The cohesive interaction $u(r)=-W_\mathrm{tw}\,g(r)$ used in the main text is the
strong-adhesion limit of a standard liquid-state closure.  Specifically, the hypernetted-chain
(HNC) form of the excess correlation energy reads~\cite{hansen2013theory}
\begin{equation}
u_\mathrm{HNC}(r) = -W_\mathrm{tw}\bigl[\,g(r)-1-\ln g(r)\,\bigr],
\label{eq:uhnc}
\end{equation}
where the energy scale is set by the measured bond depth $W_\mathrm{tw}$ instead of $k_BT$, as
justified by the athermal test of Section~S3.  In the first coordination shell, where the
adhesion is deep and $g\gg1$, the bracket reduces to its leading term $g-1-\ln g\to g$, so that
$u_\mathrm{HNC}\to-W_\mathrm{tw}\,g(r)$ and its second moment is exactly the coordination number
times the bond depth,
\begin{equation}
\nu \xrightarrow[\;g\gg1\;]{} -2W_\mathrm{tw}\!\!\int_{\text{1st shell}}\!\! g(r)\,r^2\,\mathrm dr
= -\frac{V}{2\pi\varphi_s}\,n_c\,W_\mathrm{tw},
\label{eq:hnc2coh}
\end{equation}
which recovers Eqs.~\eqr{eq:nu_integral} and~\eqr{eq:Ecoh} of the main text.
Figure~\ref{fig:hncS}\panlab{a} compares the two forms for a representative condition: they
are indistinguishable where the pair distribution is peaked and differ only in the weakly
correlated region $g\!\to\!1$, where the HNC form vanishes quadratically,
$g-1-\ln g\simeq(g-1)^2/2$.  When evaluated on the measured curves, the two closures give
second moments that agree to $\nu_\mathrm{HNC}/\nu_\mathrm{coh}=0.72$ (range $0.65$ to $0.79$),
and the ratio rises toward unity with the first-peak height as $(g-1-\ln g)/g$
[Fig.~\ref{fig:hncS}\panlab{b}].  Therefore, the cohesive closure used in the main text is the
strong-adhesion limit of the HNC kernel, in which the physical content (i.e., how many bonds
and how deep) is made explicit.

However, two practical considerations apply.  First, the moment integral must be restricted to
the first coordination shell, because $g\to1$ only asymptotically while the moment weight $r^2$
grows, so that extending it over the full measured range would accumulate a spurious
contribution from residual long-range correlations and from the finite confocal sampling
volume.  Second, the same restriction cannot be applied to the fourth moment, whose $r^{4}$
weight puts the integral outside the first shell by construction: evaluated there, it returns
a stiffness length three orders of magnitude below the observed spacing, and evaluated over
the whole confocal window, it follows the value of an uncorrelated suspension (section S6).
Therefore, the closure determines $\nu$ and leaves $\mu$ open, as stated in the main-text
discussion of the stiffness length.

\subsection*{S5. The directed pair distribution and the chain-versus-network decomposition}

The directed (axial) pair distribution $g_\parallel(r)$ counts neighbor pairs within a narrow
cone around each cell's symmetry axis, and it therefore resolves the face-to-face stacking
within a rouleau.  In order to compare it with the isotropic measurement, we convert it to a
three-dimensional shell-equivalent form,
\begin{equation}
g_{\parallel\to3\mathrm D}(r) = C\,\frac{g_\parallel(r)}{r^2},
\label{eq:dir3D}
\end{equation}
where the prefactor $C$ is fixed by geometry and not by matching to the undirected curve.
Specifically, a biconcave disc has two faces, so that its axial first shell holds at most two
neighbors, and $C$ is set such that the directed first shell integrates to exactly
$n_\mathrm{axial}=2$,
\begin{equation}
4\pi\,\frac{\varphi_\mathrm{gel}}{V}\int_\mathrm{peak} g_{\parallel\to3\mathrm D}(r)\,r^2\,\mathrm dr
= n_\mathrm{axial}=2,
\label{eq:axial2}
\end{equation}
with $V=90~\upmu\mathrm m^3$ and $\varphi_\mathrm{gel}=0.30$.  Hence, the directed curve is
anchored in geometry, independently of the undirected measurement.

\begin{figure}[htb]
\centering
\includegraphics[width=\textwidth]{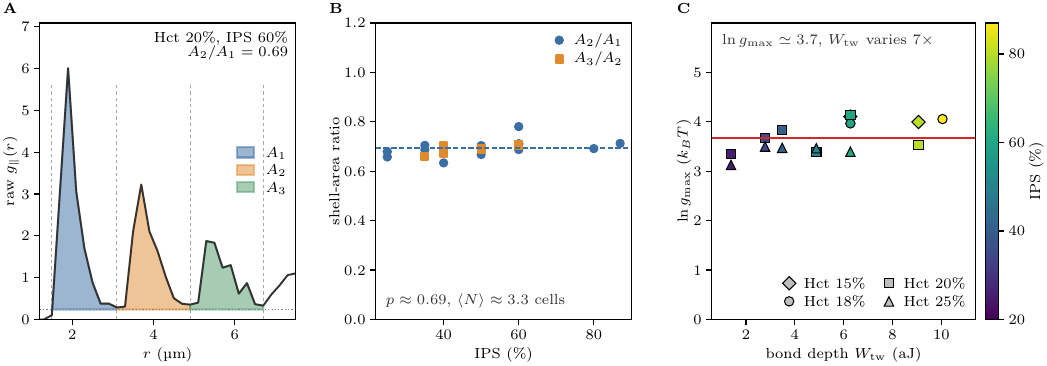}
\caption{\label{fig:si-axial}
The directed pair distribution and the chain-versus-network decomposition.
(\panlab{a})~Representative raw directed curve $g_\parallel(r)$ (Hct 20\%/IPS 60\%) with the first
three coordination shells shaded.  Each shell area is the integral of $g_\parallel$ in excess
of the far-field baseline (dotted, here $0.24$; the raw axial curve is not tail-normalized),
taken between the minima flanking the peak.  Therefore, the shaded regions are bounded below by
that baseline and not by zero, and they reproduce the integrated areas exactly, while the
excluded background counts pairs that happen to lie at a given separation without being stacked.
Panel \panlab{b} shows the shell-area ratios $A_2/A_1$ and $A_3/A_2$ per condition, which are
both $\approx0.69$ and give an axial occupancy $p\approx0.69$ per face and a mean rouleau
length $\langle N\rangle=1/(1-p)\approx3.3$ cells.
(\panlab{c})~The structure is athermal (companion to Fig.~\ref{fig:pmf}).  The structural well
depth $\ln g_\mathrm{max}$ (in units of $k_BT$) stays near $3.7\,k_BT$ (red line) across every
condition while the tweezer bond depth $W_\mathrm{tw}$ varies sevenfold, so that the first-peak
height is set by contact coordination and not by a thermal weight.  Marker color encodes IPS
and marker shape encodes hematocrit.}
\end{figure}

Integrating the raw directed curve between the minima flanking each peak, above the far-field
baseline [Fig.~\ref{fig:si-axial}\panlab{a}], gives shell-area ratios $A_2/A_1 = 0.69\pm0.03$ and
$A_3/A_2 \approx 0.69$ across all conditions [Fig.~\ref{fig:si-axial}\panlab{b}].  When read as
a per-face occupancy $p=A_2/A_1$, this implies a mean rouleau length
$\langle N\rangle = 1/(1-p) \approx 3$ cells and a mean axial coordination $2p\approx1.4$, which
lies below the saturated value $n_\mathrm{axial}=2$; consequently, the two-face normalization
is an upper bound on the chain contribution.

\begin{figure}[htb]
\centering
\includegraphics[width=\textwidth]{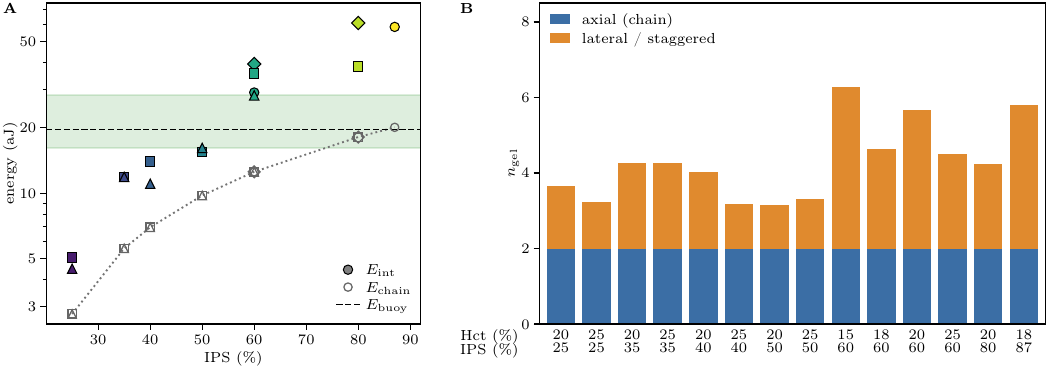}
\caption{\label{fig:si-chainnet}
The chain-only binding energy falls short, while the cross-linked network carries the onset.
(\panlab{a})~Per-condition binding energy against the buoyant stabilization $E_\mathrm{buoy}$
(dashed) and the simulated onset window (shaded).  The full first-shell energy
$E_\mathrm{int}=n_\mathrm{gel}W_\mathrm{tw}$ (filled markers; color encodes IPS and shape encodes
hematocrit) enters the window at IPS\,60\%, whereas the chain-only energy
$E_\mathrm{chain}=2W_\mathrm{tw}$ (open markers, dotted) stays below it until
IPS\,80\%.
Panel \panlab{b} shows the decomposition of the first-shell coordination at the density of the
bonded phase, $n_\mathrm{gel}=(\varphi_\mathrm{gel}/\varphi_s)\,n_c$, into the axial (chain)
contribution $n_\mathrm{axial}=2$ (blue) and the lateral/staggered cross-link contribution
$n_\mathrm{gel}-2$ (orange).  About half of the contacts are cross-links (mean axial fraction
$\approx48\%$), with an axial occupancy $p\approx0.69$ and a mean rouleau length
$\langle N\rangle\approx3.2$ cells.}
\end{figure}

Since the directed curve is normalized at the density of the bonded phase
[Eq.~\eqr{eq:axial2}], the decomposition is carried out there as well, i.e., on the first-shell
coordination carried over to that density,
$n_\mathrm{gel}=(\varphi_\mathrm{gel}/\varphi_s)\,n_c$, which is the coordination that enters
$E_\mathrm{int}=n_\mathrm{gel}W_\mathrm{tw}$ [main text, Eq.~\eqr{eq:Eint}].  The chain-only
binding energy $E_\mathrm{chain}=2W_\mathrm{tw}$ reaches the buoyant threshold and the simulated
onset window only at the two highest concentrations, IPS 80 and 87\%, so that a chain-only
aggregate would band somewhere between IPS 60 and 80\%, in contrast to the measured onset of
$\sim$60\%.  Therefore, reproducing the onset requires the full first shell, with the lateral
cross-links ($n_\mathrm{gel}-2\approx2.3$) carrying about half of the cohesion
[Fig.~\ref{fig:si-chainnet}].  Table~\ref{tab:coord} lists the decomposition and the two
competing energies for every condition.

The decomposition inherits the closure choice discussed in Section~S1, i.e., the first shell is
carried over to $\varphi_\mathrm{gel}=0.30$ for every condition, whereas $n_\mathrm{axial}=2$ is
fixed by geometry and $E_\mathrm{chain}=2W_\mathrm{tw}$ contains no coordination at all.
Evaluating everything at the density of each sample instead, i.e., with the counted $n_c$ and
$E_\mathrm{int}=n_cW_\mathrm{tw}$, would leave the chain-only comparison unchanged, since
$E_\mathrm{chain}$ still reaches the (then lower) onset window only at IPS\,80 and 87\%, but it
would reduce the lateral contribution $n_c-2$ to between $0.1$ and $1.8$.  This implies that
the share of the cohesion carried by cross-links, and not the conclusion that chains alone are
insufficient, is the part of this decomposition that depends on the density of the bonded
phase.  At the density of the samples, a cell has $n_c\approx3$ neighbors, the most frequent
count in a direct segmentation is close to the two neighbors of a cell inside a rouleau, and
the cross-links make up the remainder (Section~S1).

\begin{SCtable}[][htb]
\caption{\label{tab:coord}
Chain-versus-network decomposition (Hct 30\% excluded).  Here, $n_c$ is the
counted first-shell coordination of the sample, $n_\mathrm{gel}=(\varphi_\mathrm{gel}/\varphi_s)\,n_c$
the same first shell carried over to the bonded phase, $n_\mathrm{lat}=n_\mathrm{gel}-2$ the
lateral/staggered contribution, and $E_\mathrm{chain}=2W_\mathrm{tw}$ and
$E_\mathrm{int}=n_\mathrm{gel}W_\mathrm{tw}$ are given in aJ.  The simulated onset window is $16.2$ to
$28.2$\,aJ, and $E_\mathrm{buoy}=19.6$\,aJ falls inside it.  The chain-only binding energy
reaches the window only at IPS\,80 and 87\%.  The hematocrit-15\%/IPS-80\% condition is absent
because its directed pair count stops at $r=\qty{1.7}{\micro\meter}$, inside the first shell,
while it is retained everywhere else.}
\begin{tabular}{lccccccc}
\hline\hline
Hct/IPS & $W_\mathrm{tw}$ & $n_c$ & $n_\mathrm{gel}$ & $n_\mathrm{lat}$ & $E_\mathrm{chain}$ & $E_\mathrm{int}$ & bands \\
\hline
20/25 & 1.39 & 2.43 & 3.64 & 1.64 & 2.8 & 5.1 & no \\
25/25 & 1.39 & 2.69 & 3.23 & 1.23 & 2.8 & 4.5 & no \\
20/35 & 2.79 & 2.84 & 4.26 & 2.26 & 5.6 & 11.9 & no \\
25/35 & 2.79 & 3.56 & 4.27 & 2.27 & 5.6 & 11.9 & no \\
20/40 & 3.48 & 2.68 & 4.01 & 2.02 & 7.0 & 14.0 & no \\
25/40 & 3.48 & 2.64 & 3.17 & 1.17 & 7.0 & 11.1 & no \\
20/50 & 4.88 & 2.11 & 3.16 & 1.16 & 9.8 & 15.4 & no \\
25/50 & 4.88 & 2.76 & 3.31 & 1.31 & 9.8 & 16.2 & no \\
15/60 & 6.27 & 3.13 & 6.26 & 4.26 & 12.5 & 39.3 & yes \\
18/60 & 6.28 & 2.78 & 4.63 & 2.63 & 12.6 & 29.1 & yes \\
20/60 & 6.28 & 3.78 & 5.67 & 3.67 & 12.6 & 35.6 & yes \\
25/60 & 6.28 & 3.74 & 4.49 & 2.49 & 12.6 & 28.2 & yes \\
20/80 & 9.06 & 2.82 & 4.23 & 2.23 & 18.1 & 38.3 & yes \\
18/87 & 10.04 & 3.48 & 5.80 & 3.80 & 20.1 & 58.2 & yes \\
\hline\hline
\end{tabular}
\end{SCtable}

\subsection*{S6. The stiffness length evaluated on the pair structure}
\label{app:moment}

The stiffness length of Eq.~\eqr{eq:stiff} is a ratio of two moments of one kernel.  In this
section, we evaluate it on the measured undirected pair distribution with the cohesive kernel of
Eq.~\eqr{eq:ucoh}, from the inner edge $r_1$ of the first coordination shell out to an upper
limit $R$,
\begin{equation}
\ell^{2}(R) \;=\; \frac{1}{6}\,
\frac{\int_{r_1}^{R} r^{4}\,g(r)\,\mathrm{d}r}{\int_{r_1}^{R} r^{2}\,g(r)\,\mathrm{d}r} ,
\label{eq:ellR}
\end{equation}
and compare it with the value for an uncorrelated suspension, $g=1$, on the same limits,
\begin{equation}
\ell_{g=1}^{2}(R) \;=\; \frac{R^{5}-r_1^{5}}{10\,(R^{3}-r_1^{3})}
\;\longrightarrow\; \frac{R^{2}}{10} \qquad (r_1\ll R).
\label{eq:ellg1}
\end{equation}

\begin{figure}[htb]
\centering
\includegraphics[width=\textwidth]{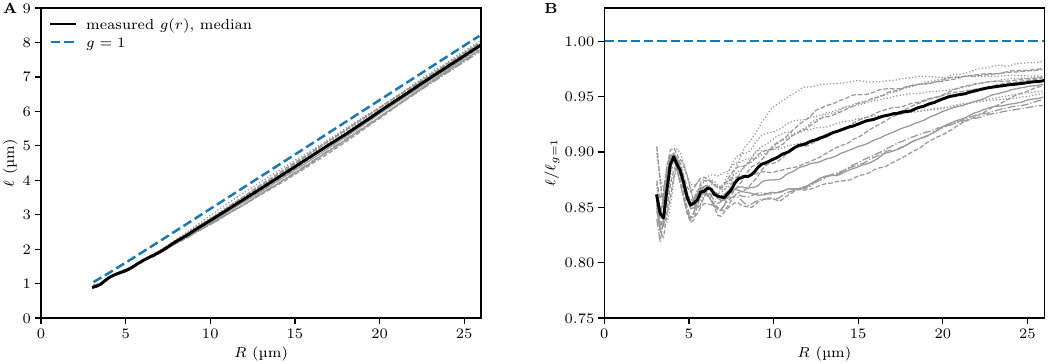}
\caption{\label{fig:si-moment}
The stiffness length evaluated on the pair structure follows that of an uncorrelated suspension.
(\panlab{a})~Stiffness length $\ell(R)$ of Eq.~\eqr{eq:ellR} for all fifteen conditions (gray;
line style encodes hematocrit) and their median (black), against the upper limit $R$ of the
moment integrals, together with the value for $g=1$ [Eq.~\eqr{eq:ellg1}, dashed, at the median
$r_1=\qty{1.7}{\micro\meter}$].
(\panlab{b})~Ratio of the measured to the $g=1$ value for each condition (gray) and their median
(black).}
\end{figure}

Figure~\ref{fig:si-moment}\panlab{a} shows $\ell(R)$ for every condition.  The fifteen curves lie
on top of one another and rise in proportion to $R$; over $R=6$ to \qty{20}{\micro\meter}, the
median gives $\ell\simeq0.29\,R$ with a logarithmic slope of $1.08$, which is Eq.~\eqr{eq:slope}
of the main text.  For $g=1$, Eq.~\eqr{eq:ellg1} gives $\ell=R/\sqrt{10}=0.32\,R$.  The ratio
$\ell/\ell_{g=1}$ [Fig.~\ref{fig:si-moment}\panlab{b}] is $0.85$ to $0.88$ at
$R=\qty{6}{\micro\meter}$ and $0.92$ to $0.97$ at $R=\qty{20}{\micro\meter}$, and it rises toward
one as $R$ grows; this approach makes the fitted slope slightly larger than one.  The measured
$g(r)$ is not yet equal to one inside the window: averaged over $10$ to \qty{20}{\micro\meter},
$g-1$ is $0.02$ to $0.31$ (median $0.14$) across the conditions, and it decreases slowly with
$r$.  At $R=\qty{20}{\micro\meter}$, this residual correlation carries at most $20\%$ (median
$11\%$) of the fourth-moment integral, so that $\ell(R)$ is set mainly by the uniform background.

Two consequences follow.  First, the growth of $\ell$ with $R$ is a property of the estimator:
for any suspension whose correlations decay, $\int r^{4}g\,\mathrm dr$ grows as $R^{5}$ and $\ell(R)$
approaches $R/\sqrt{10}$.  The curves of Fig.~\ref{fig:si-moment} therefore carry no information
on $\ell$ at the scale of hundreds of micrometers, where the band spacing places it; an
uncorrelated suspension alone reaches $\ell=\qty{270}{\micro\meter}$ at
$R\approx\qty{850}{\micro\meter}$.  Second, the two moments are exposed differently.  The window
over which $n_c$ is taken is set by the pair distribution itself, between the two minima that
flank the first peak, so that the coordination number counts contacts inside a shell that the
data define.  The fourth moment has no such boundary: past the first minimum, its $r^{4}$ weight
carries the integral through every further shell and into the background.  The confocal
measurement therefore determines $\nu$, and $\ell$ is obtained from the band spacing.

\subsection*{S7. The band spacing from the Fourier spectrum}
\label{app:lambda}

The main text reports the band spacing as the power-weighted centroid of the Fourier spectrum
of the density profile over the band window.  In this section, we describe the measurement,
its robustness against the analysis choices, and what limits it.

\paragraph*{Source.}
The four tubes are those of Ref.~\cite{maurer2025band}, which were read here from the original
camera frames.  The frames are $6000\times4000$, and each tube was located, rotated to
vertical, and calibrated on its own \qty{16}{\milli\meter} diameter, which is $795$ to $822$
px across, so that the sampling is $19.5$ to \qty{20.1}{\micro\meter} per pixel.  Residual tilts are $-0.5$ to $-1.3^{\circ}$.
The profile is the optical density averaged across the central $60\%$ of the diameter, which
is monotone in the number of cells the light crosses at these
concentrations~\cite{roggan1999optical,meinke2007optical}.  The series contains fifty frames
at eight exposures, taken in two sessions twenty-five minutes apart, which supplies the
reproducibility of the measurement directly.  The optical density is what a wavelength needs,
since the spacing is read from the position of a periodicity.

\begin{figure}[htb]
\includegraphics[width=\textwidth]{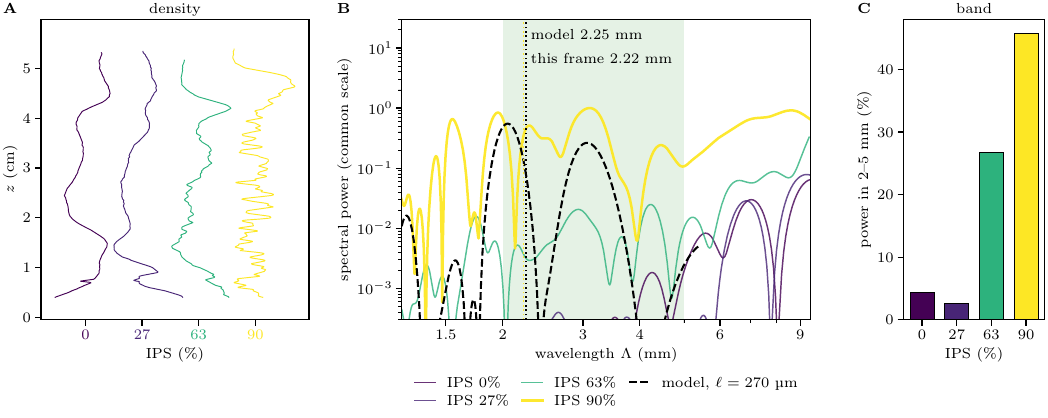}
\caption{\label{fig:si-spacing}
How the band spacing is measured, from the four published tubes of Fig.~\ref{fig:bands}\panlab{a}.
(\panlab{a})~Optical density along the central part of each tube, calibrated on the tube
diameter, de-grained and detrended.  The profiles of the three lowest concentrations vary
irregularly without a dominant period, whereas that of IPS\,90\% oscillates regularly along
the whole tube.
(\panlab{b})~The same four profiles in reciprocal space on one common absolute scale, together
with the simulated end state of the strongest condition for comparison (black dashed,
$\ell=\qty{270}{\micro\meter}$).  The ordinate is logarithmic because the band-window power
spans a factor $1400$ across the four tubes.  Ordered in IPS, the power integrated over the
shaded window is $2.5\times10^{-3}$, $1.7\times10^{-3}$, $8.2\times10^{-2}$ and $3.5$ in these
units, so that IPS\,63\% carries some forty times the band-window power of the two lowest
concentrations and IPS\,90\% some forty times that again.  The IPS\,90\% line is broad, with
comparable maxima near $1.9$ and \qty{3.1}{\milli\meter}, and its power-weighted spacing is
$\Lambda_\mathrm{exp}=\qty{2.3(2)}{\milli\meter}$, with $68\%$ of the power between $1.6$ and
\qty{3.2}{\milli\meter} over the fifty frames of the series.  At the calibration of
section S9, the seven banding runs give a centroid of \qty{2.25}{\milli\meter}
($2.23$ to \qty{2.34}{\milli\meter}) and Eq.~\eqr{eq:lambda} gives \qty{2.40}{\milli\meter},
i.e., both lie inside the measured line.
(\panlab{c})~Fraction of the resolvable spectral power that falls between $2$ and
\qty{5}{\milli\meter} (the window shaded in \panlab{b}).  This is a fraction of each tube's
own power, whereas \panlab{b} is a level, which is why IPS\,63\% reads $27\%$ here while
sitting an order of magnitude below IPS\,90\% there.  Hence, the same transform that supplies
the spacing separates banded from unbanded conditions, and it is the experimental counterpart
of the band score of section S9.}
\end{figure}

\paragraph*{The estimator.}
The power spectrum $P(k)$ of the detrended profile, with $k=1/\Lambda$ the spatial frequency,
is computed as a Hann-windowed and zero-padded periodogram; the Hann window is chosen for its
low side-lobe level, which keeps the envelope of the profile from leaking into the band
window~\cite{harris1978use}.  The spacing is the power-weighted centroid of that spectrum over
the band window $[k_1,k_2]$,
\begin{equation}
\bar\Lambda=\frac{1}{\langle k\rangle} ,
\qquad
\langle k\rangle=\frac{\int_{k_1}^{k_2} k\,P(k)\,\mathrm{d}k}{\int_{k_1}^{k_2} P(k)\,\mathrm{d}k} ,
\qquad
\sigma_k^{2}=\frac{\int_{k_1}^{k_2} (k-\langle k\rangle)^{2} P(k)\,\mathrm{d}k}
                  {\int_{k_1}^{k_2} P(k)\,\mathrm{d}k} ,
\label{eq:centroid}
\end{equation}
whose width $\sigma_k$ is quoted as the uncertainty on $\bar\Lambda$.  The window is
$\Lambda=1.2$ to \qty{5}{\milli\meter}, restricted to wavelengths that repeat at least five
times inside the analysis window, because a periodicity asserted from fewer repeats is beyond
what the tube can support.

Table~\ref{tab:lambda} evaluates the centroid over sixteen combinations of the four analysis
choices that a reader could reasonably make differently, i.e., the trim at each end of the
tube, the width of the Gaussian baseline, the de-graining kernel, and the band window itself.
Against those choices, the centroid returns $2.26$ to \qty{2.72}{\milli\meter}, and fourteen of
the sixteen choices give $2.26$ to \qty{2.30}{\milli\meter}.

\paragraph*{What limits the measurement.}
The band-window power of the IPS\,90\% tube is not concentrated in one sharp line but spread
from $1.6$ to \qty{3.2}{\milli\meter}, with comparable maxima near $1.9$ and
\qty{3.1}{\milli\meter} [Fig.~\ref{fig:si-spacing}\panlab{b}].  Which of the two maxima is
higher changes between the two photographic sessions, and not with the exposure: over the fifty
frames, the higher one lies near \qty{3.1}{\milli\meter} in the first session and near
\qty{1.9}{\milli\meter} in the second, also at identical exposure settings, on the same
undisturbed tubes, with heights of the cell column that agree to \qty{0.3}{\milli\meter}.  In
the second session, the two maxima are nearly equal in height, so that the tallest peak is not a
reproducible estimator of this line.  The centroid of the whole
line, in contrast, is \qty{2.31(10)}{\milli\meter} and \qty{2.20(4)}{\milli\meter} in the two
sessions.  This implies that the limit of the measurement is the width of the line, which
arises from reading a band pattern as an optical density through a curved glass wall, and not
the analysis.  We therefore quote $\Lambda_{\mathrm{exp}}=\qty{2.3(2)}{\milli\meter}$, with the
width of the line as the uncertainty.

The same consideration fixes a detail of the detrending.  Replacing the Gaussian baseline by a
running mean of the same width moves the centroid only from $2.30$ to \qty{2.27}{\milli\meter},
but it redistributes power between the two maxima of the line.  Indeed, a boxcar has side
lobes at multiples of its own width, so that subtracting one does not remove the envelope of
the profile cleanly but spreads it across the band window.  The Gaussian baseline has a
monotone transfer function and no such lobes, and every Gaussian width between $4$ and
\qty{16}{\milli\meter} gives the same centroid to \qty{1}{\micro\meter}.  This is why
Materials and Methods in the main text specify a Gaussian.

\paragraph*{The tubes at lower concentration.}
The band-window power falls steeply below IPS\,90\%.  Integrated over $1.2$ to
\qty{5}{\milli\meter}, their spectral power averaged over the fifty frames is
$1.2\times10^{-2}$, $5.9\times10^{-3}$ and $1.5\times10^{-1}$ in the units of
Fig.~\ref{fig:si-spacing}\panlab{b} at IPS 0, 27 and 63\%, against $6.2$ at IPS\,90\%, i.e., a
factor $500$ to $1000$ above the two lowest and $40$ above IPS\,63\%.  The spectra at IPS 0 and
27\% are dominated by the envelope of the profile near \qty{9}{\milli\meter}, which the five-cycle
rule already places at the edge of what a \qty{58}{\milli\meter} tube can resolve, and their
centroids in Table~\ref{tab:lambda2} describe the center of a noise floor.  At IPS\,63\%, the
line is weak but carries $27\%$ of the resolvable power of the tube
[Fig.~\ref{fig:si-spacing}\panlab{c}], and this sample counts as banded.  The ordering of the
band-window power, which is monotone in IPS and jumps by a factor $40$ between IPS 63 and 90\%,
is the experimental counterpart of the band score [Fig.~\ref{fig:si-spacing}\panlab{c}].

\begin{table}[htb]
\caption{\label{tab:lambda}
Robustness of the band spacing on the IPS\,90\% tube of frame IMG\_0696.  Each row is one
analysis choice.  The defaults, which are used where a row does not say otherwise, are trim
$4/\qty{5}{\milli\meter}$, de-graining $\sigma=\qty{0.10}{\milli\meter}$, Gaussian baseline
\qty{8}{\milli\meter}, and band window $1.2$ to \qty{5.0}{\milli\meter}.  $\bar\Lambda$ is the
power-weighted centroid of Eq.~\eqr{eq:centroid}.  The last two rows give the spread over the
fifty frames of the series, which is what limits the measurement.}
\begin{ruledtabular}
\begin{tabular}{lc}
analysis choice & $\bar\Lambda$ (mm) \\
\hline
trim 3/3 mm                        & 2.29 \\
trim 4/5 mm                        & 2.30 \\
trim 6/6 mm                        & 2.30 \\
trim 8/8 mm                        & 2.30 \\
Gaussian baseline 5 mm             & 2.30 \\
Gaussian baseline 8 mm             & 2.30 \\
Gaussian baseline 12 mm            & 2.30 \\
Gaussian baseline 16 mm            & 2.30 \\
de-graining $\sigma=0$             & 2.26 \\
de-graining $\sigma=0.05$ mm       & 2.27 \\
de-graining $\sigma=0.10$ mm       & 2.30 \\
de-graining $\sigma=0.20$ mm       & 2.43 \\
window 1.0--6.0 mm                 & 2.30 \\
window 1.2--5.0 mm                 & 2.30 \\
window 1.5--4.0 mm                 & 2.29 \\
window 1.8--6.0 mm                 & 2.72 \\
\hline
range over the 16 choices          & 2.26--2.72 \\
running-mean baseline 8 mm         & 2.27 \\
\hline
50 frames, session 1 ($n=24$)      & 2.31(10) \\
50 frames, session 2 ($n=26$)      & 2.20(4) \\
\end{tabular}
\end{ruledtabular}
\end{table}

\begin{table}[htb]
\caption{\label{tab:lambda2}
The four tubes, averaged over the fifty frames.  $\bar\Lambda$ is the power-weighted centroid of
the $1.2$ to \qty{5}{\milli\meter} window, the interval is the central $68\%$ of the band
power, and $P$ is the integrated band-window power in the units of
Fig.~\ref{fig:si-spacing}\panlab{b}.  The centroids at IPS 0 and 27\% describe a noise floor and
are given only to show that these tubes carry no line.  Uncertainty: standard deviation over the
frames.}
\begin{ruledtabular}
\begin{tabular}{lccc}
IPS (\%) & $\bar\Lambda$ (mm) & central $68\%$ (mm) & $P$ \\
\hline
 0  & 3.15(33) & 2.32--4.62 & $1.2\times10^{-2}$ \\
27  & 2.58(24) & 1.84--4.10 & $5.9\times10^{-3}$ \\
63  & 2.49(12) & 1.71--4.06 & $1.5\times10^{-1}$ \\
90  & 2.25(11) & 1.62--3.20 & $6.2$ \\
\end{tabular}
\end{ruledtabular}
\end{table}

\subsection*{S8. Orientation: growth in the plane and along the axis}
\label{app:orient}

The reduction to one dimension that is used throughout is exact as a solution branch.  If the
density is uniform in every horizontal plane, then for any cell the neighbors to its left and
to its right are equally numerous, so that the horizontal components of the pair force cancel
identically and a state that starts transversely uniform stays so:
\begin{equation}
n(\mathbf r,t)=n(z,t)
\quad\Longrightarrow\quad
v_{\mathrm{agg},x}=v_{\mathrm{agg},y}=0 .
\label{eq:exact1d}
\end{equation}
However, Eq.~\eqr{eq:exact1d} does not say that the system stays on that branch, and this
appendix tests whether it does.  Interestingly, the two obvious ingredients both point the
wrong way.

\paragraph*{Why the question is not trivial.}
We carry both components of the wavevector,
$\delta n\propto\exp(i\mathbf k_\perp\!\cdot\!\mathbf r_\perp+ik_zz+\sigma t)$.  If the
interaction kernel is a function of the separation alone, its Fourier transform depends on
$|\mathbf k|$, and the gradient expansion returns the two moments in the combination
$k_\perp^{2}+k_z^{2}$,
\begin{equation}
\sigma_{\mathrm{agg}} = \frac{2\pi\varphi_0}{\zeta V}
\bigl(|\nu|\,|\mathbf k|^{2}-|\mu|\,|\mathbf k|^{4}\bigr),
\label{eq:isotropic}
\end{equation}
so that a transverse mode and an axial mode of equal $|\mathbf k|$ grow at exactly the same
rate.  This implies that the aggregation sector selects no orientation, and its superposition
over directions is an interconnected morphology of mesh $\Lambda^{*}$, not a stack of bands.
Moreover, confinement does not break the tie either, since the lowest transverse mode that a
no-flux wall admits, $k_\perp^{\min}=j'_{11}/R_{\mathrm{tube}}=1.841/R_{\mathrm{tube}}$, lies
well inside the unstable band for a tube of a few millimeters.

The buoyant term does distinguish the axis, but it does so against the bands.  A cell moves
along $\mathbf k$ because the aggregation force is a gradient, only the vertical part of that
motion takes a cell off its isodensity level, and only the part of the buoyant push that lies
back along $\mathbf k$ can undo the clumping.  Consequently, two factors of the cosine follow,
and with $\theta$ the angle between $\mathbf k$ and the vertical,
\begin{equation}
\sigma(\mathbf k)=\frac{2\pi\varphi_0}{\zeta V}
\bigl(|\nu|\,|\mathbf k|^{2}-|\mu|\,|\mathbf k|^{4}\bigr)
-\sigma_{\mathrm{buoy}}\cos^{2}\theta .
\label{eq:orient}
\end{equation}
The penalty is largest for $\theta=0$ and vanishes in the plane, which is the physical
statement that a horizontal band holds cells of several intrinsic densities at one height,
i.e., exactly the state that isodensity sorting exists to undo, whereas a transverse structure
leaves every cell at its own level, at no buoyant cost.  With $\sigma_{\mathrm{buoy}}=aVG/\zeta$
and the prepared gradient, this penalty is $\qty{2.67e-3}{\per\second}$, i.e., about a third of
the peak growth rate at the strongest condition, and over the \qty{60}{\minute} spin it compounds
to a factor $e^{\sigma_{\mathrm{buoy}}t}\approx10^{4}$ in favor of the plane.  Therefore, an
isotropic kernel does not give bands.

\paragraph*{What breaks the tie.}
However, the kernel is not isotropic.  A red cell is a disc about \qty{8}{\micro\meter} across~\cite{evans1972improved}
and \qty{2}{\micro\meter} thick, and it bonds face to face, so that a bonded neighbor lies
about \qty{2}{\micro\meter} away along the stacking direction and about
\qty{8}{\micro\meter} away across it.  A structure with different lengths in different
directions has a second moment that is a tensor.  The volume integral of the interaction, which
sets the drive $\nu$ [main text, Eq.~\eqr{eq:moments}], is unaffected, because it is an integral
over all space with no direction in it, so that $\nu$ stays a scalar and only the stiffness splits,
\begin{equation}
\hat u(\mathbf k)=\hat u_0\bigl[1-\ell_\parallel^{2}k_z^{2}-\ell_\perp^{2}k_\perp^{2}\bigr],
\qquad
\nu\ \text{unchanged},
\qquad
\ell\to\ell_\parallel,\ \ell_\perp .
\end{equation}
A shorter stiffness length allows a faster peak growth rate, because
$\sigma_{\max}=2\pi\varphi_0|\nu|/(4\zeta V\ell^{2})$.  Maximizing Eq.~\eqr{eq:orient} over $k$
at $\theta=0$ and at $\theta=\pi/2$ and comparing the two results gives the condition under
which the axial mode wins,
\begin{equation}
\frac{\ell_\parallel}{\ell_\perp}
\;<\;\sqrt{\,1-\frac{\sigma_{\mathrm{buoy}}}{\sigma_{\max}}\,},
\qquad
\sigma_{\max}=\frac{2\pi\varphi_0\,|\nu|}{4\,\zeta V\,\ell_\parallel^{2}} .
\label{eq:orientcrit}
\end{equation}
Because $\sigma_{\max}$ is proportional to the measured drive, the right-hand side rises with
$E_{\mathrm{int}}$, i.e., the stronger the cohesion, the less anisotropy the axial mode needs.
Using Eq.~\eqr{eq:Eint} to write the peak rate in terms of the measured drive,
$\sigma_{\max}=C\,E_{\mathrm{int}}/\ell_\parallel^{2}$ with $C$ the transport prefactor of the
solver ($C=\qty{8.8e6}{\per\second\per\joule\meter\squared}$ at the loading and acceleration
used), the two thresholds follow,
\begin{equation}
E_{\mathrm{any}} = \frac{\sigma_{\mathrm{buoy}}\,\ell_\parallel^{2}}{C},
\qquad
E_{\mathrm{ax}} = \frac{E_{\mathrm{any}}}{1-(\ell_\parallel/\ell_\perp)^{2}},
\label{eq:Eax}
\end{equation}
where $E_{\mathrm{any}}$ is the drive above which any pattern grows at all.  Both thresholds
come out of the same expression, so that the comparison between them is parameter free once
$\ell_\parallel$ and the anisotropy are given, and both scale as $\ell_\parallel^{2}$ in the
same way as the onset threshold of Section~S9.

\begin{figure}[htb]
\centering
\includegraphics[width=\textwidth]{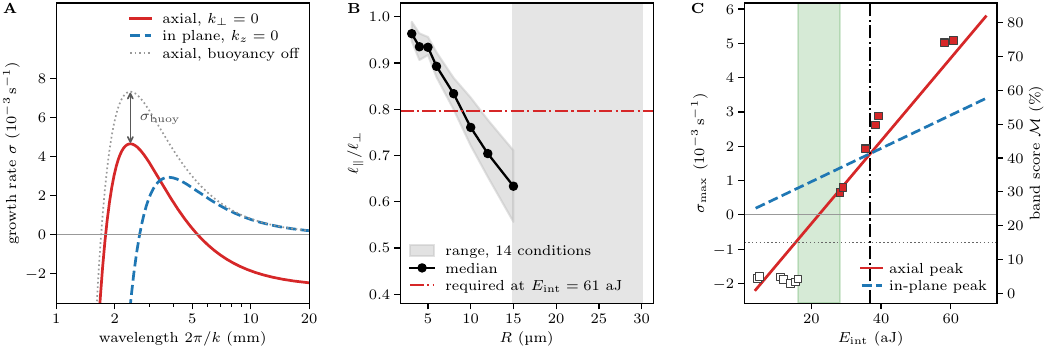}
\caption{\label{fig:si-orient}
Orientation: growth in the plane against growth along the axis.
(\panlab{a})~The two branches of Eq.~\eqr{eq:orient} at the strongest measured condition
($E_{\mathrm{int}}=\qty{61}{\atto\joule}$, $\ell_\parallel=\qty{270}{\micro\meter}$).  The
axial branch (red) has the shorter stiffness length, so that its peak is higher and at a
shorter wavelength, but it alone pays the buoyant penalty $\sigma_{\mathrm{buoy}}$, while the
dotted gray curve is the same branch with the penalty removed.  The in-plane branch (blue
dashed) pays nothing and carries the longer stiffness length.
(\panlab{b})~Anisotropy $\ell_\parallel/\ell_\perp$ plotted against the upper limit $R$ of the
moment integral, as median and full range over the fourteen conditions with usable directed
curves.  It falls from $0.96$ over the first shell to $0.63$ at $R=\qty{15}{\micro\meter}$ with
no plateau, as for $\ell$ itself (section S6).
Shading marks the range beyond the reach of the directed curves.  The red line is the value
that Eq.~\eqr{eq:orientcrit} requires at the strongest condition, and the ratio crosses it at
$R\approx\qty{9}{\micro\meter}$.
(\panlab{c})~The numerical experiment, showing the peak growth rate of the axial (red) and
in-plane (blue dashed) branches against the measured cohesive binding energy, with the band
scores of the fifteen solver runs on the right axis (filled: banded).  The axial branch
overtakes the in-plane one at \qty{37}{\atto\joule} (dash-dotted), i.e., immediately above the
simulated onset window (green), so that the two thresholds fall in the same range of drive.}
\end{figure}

\paragraph*{The anisotropy, measured.}
The anisotropy is obtained from the directed and undirected pair distributions.  We take the
second-moment length of each over the same window, i.e., from the inner edge of the first
coordination shell out to a limit $R$,
\begin{equation}
\ell^{2}(R)=\frac{1}{6}\,
\frac{\int_{r_1}^{R} r^{4}g\,\mathrm dr}{\int_{r_1}^{R} r^{2}g\,\mathrm dr},
\end{equation}
which is evaluated on the directed curve in its shell-equivalent form for $\ell_\parallel$ and
on the undirected curve for $\ell_\perp$, and which returns a ratio that is itself a function
of $R$ [Fig.~\ref{fig:si-orient}\panlab{b} and Table~\ref{tab:aniso}].  Over the first shell,
the two lengths differ by only $4\%$, $\ell_\parallel/\ell_\perp=0.96$, because both curves
have their first peak at the same face-to-face contact distance, whereas the edge-on neighbors
that carry the anisotropy sit further out.  When the window is extended, the ratio falls
monotonically and reaches $0.63$ ($0.56$ to $0.71$ over the fourteen conditions with usable
directed curves) at $R=\qty{15}{\micro\meter}$, which is the largest limit at which every
directed curve exists, with no plateau anywhere inside the window.  As for $\ell$ itself
(section S6), both lengths are dominated over the window by large separations, where the pair
correlation is weak, so that the ratio depends on where the window ends.

\paragraph*{The numerical experiment.}
Equation~\eqr{eq:Eax} can now be compared with the solver, and two of its features are worth
separating.  The \emph{ratio} of the two thresholds,
\begin{equation}
\frac{E_{\mathrm{ax}}}{E_{\mathrm{any}}} = \frac{1}{1-(\ell_\parallel/\ell_\perp)^{2}} = 1.67 ,
\label{eq:axratio}
\end{equation}
depends on the measured anisotropy alone, because $\ell_\parallel$ cancels between the two, so
that this number is untouched by the value of the stiffness length taken from the band spacing.  However,
their \emph{absolute} placement does inherit it, because both scale as $\ell_\parallel^{2}$.

At the production value, $\ell_\parallel=\qty{270}{\micro\meter}$, and with the
anisotropy read at the edge of the directed data, $\ell_\parallel/\ell_\perp=0.63$, the two
thresholds are
\begin{equation}
E_{\mathrm{any}} = \qty{22.1}{\atto\joule},
\qquad
E_{\mathrm{ax}} = \qty{36.9}{\atto\joule} ,
\end{equation}
which is to be compared with a simulated onset window of $16.2$ to \qty{28.2}{\atto\joule} and
a buoyant stabilization $E_{\mathrm{buoy}}=\qty{19.6}{\atto\joule}$
[Fig.~\ref{fig:si-orient}\panlab{c}].  Both thresholds carry $\ell_\parallel^{2}$, so that
both move together when $\ell_\parallel$ moves, e.g., at $\ell_\parallel=\qty{340}{\micro\meter}$
they would rise to \qty{34.7}{} and \qty{58}{\atto\joule}.  The comparison that does not move
is Eq.~\eqr{eq:axratio}: whatever the value of $\ell_\parallel$, the axial mode needs $1.67$ times the
drive at which a pattern grows at all, and the seven conditions that band span a factor $2.2$
in drive, from $28.2$ to \qty{60.7}{\atto\joule}.  Therefore, the axial threshold falls inside
the banding set, i.e., in the same range of cohesive drive in which the bands appear.  Which of
the banding conditions clear it does depend on $\ell_\parallel$, with four of the seven at
\qty{270}{\micro\meter} and two at \qty{340}{\micro\meter}.  Thus, the orientation argument
adds no independent difficulty, since it inherits the one length that the model takes from the
band spacing.

Three properties of this result should be stated together with it.  First, it is not fitted,
because $\nu$ comes from the two microscale measurements, the anisotropy from the directed
against the undirected pair correlation, and $\ell_\parallel$ is the single quantity that the main
text takes from the band spacing.  Second, it is sensitive to where the moment integral is
stopped, in exactly the way the main text says it must be: with the first-shell
anisotropy $0.96$ in place of the edge-of-window $0.63$, Eq.~\eqr{eq:axratio} would read
$14$ in place of $1.67$, which would put $E_{\mathrm{ax}}$ at about \qty{310}{\atto\joule}, and no
measured condition would band axially.  Third, it assumes that the uniaxial axis, i.e., the
stacking axis of the rouleaux, is aligned with the field.  The directed pair correlation gives
the size of the anisotropy without its orientation, but the orientation has been observed
directly.  In a centrifuge polarizing microscope, red cells settling in a Percoll gradient were
followed under centrifugation~\cite{hoffman2006directly}.  Single cells turned edge-on, with the
disc plane along the field, as the force was raised, as also found in simulations of a single
sedimenting cell~\cite{matsunaga2016reorientation}.  A cell that touched a rouleau, however,
recovered its biconcave shape and flipped onto the top of the stack, and the rouleaux grew
along the field, with cells added at their top and bottom~\cite{hoffman2006directly}.  It is
therefore the aggregation into stacks, and not the orientation of a single sedimenting cell,
that sets the axis, and it sets it along the field, as Eq.~\eqr{eq:orientcrit} requires for
horizontal bands.  These observations were made on dilute suspensions in a microscope chamber;
the distribution of stack orientations in the band experiments themselves has not been
measured, so that this remains the least constrained link in the chain.

A direction-resolved measurement of the collective structure at small wavevector would give
$\ell_\parallel$ and $\ell_\perp$ separately, together with their orientation relative to the
field.  In the meantime, a falsifiable consequence is available.  The buoyant penalty is
proportional to the gradient steepness while the anisotropy is not, so that steepening the
gradient at fixed cells and fixed depletant is expected to leave the spacing where it is, drain
the contrast, and above a critical steepness replace the bands by an interconnected texture.

\paragraph*{Relation to the collapse of RBC gels.}
The anisotropy that selects horizontal bands also shapes the gravitational collapse of dense RBC
gels in the erythrocyte sedimentation test, which proceeds through channels and fractures whose
density depends on the aggregation
energy~\cite{pribush2010mechanism,darras2022gel,dasanna2022gel,john2024fracture}.  Their
characteristic spacing, of order \qty{100}{\micro\meter}, requires a field of view of about a
millimeter to be characterized in whole blood~\cite{darras2022imaging}.  This is the scale of the
stiffness length obtained from the band spacing, so that a mesoscale structure of the network may
set both.

\begin{table}[htb]
\caption{\label{tab:aniso}
The anisotropy of the pair structure against the upper limit of the moment integral.
$\ell_\perp$ is the second-moment length of the undirected pair distribution and
$\ell_\parallel$ that of the directed one in its shell-equivalent form, where both are taken
from the inner edge of the first coordination shell to $R$.  Median and range are given over
the fourteen conditions with usable directed curves.  Neither quantity has converged inside the
confocal window.}
\begin{ruledtabular}
\begin{tabular}{rccc}
$R$ ($\upmu$m) & $\ell_\perp$ ($\upmu$m) & $\ell_\parallel/\ell_\perp$ & range \\
\hline
 3.1 & 0.90 & 0.964 & 0.948--0.989 \\
 4.0 & 1.13 & 0.935 & 0.907--0.964 \\
 5.0 & 1.36 & 0.934 & 0.917--0.956 \\
 6.0 & 1.63 & 0.893 & 0.870--0.923 \\
 8.0 & 2.20 & 0.834 & 0.800--0.868 \\
10.0 & 2.82 & 0.761 & 0.722--0.825 \\
12.0 & 3.42 & 0.704 & 0.654--0.777 \\
15.0 & 4.37 & 0.634 & 0.556--0.711 \\
\end{tabular}
\end{ruledtabular}
\end{table}

\subsection*{S9. The stiffness length, the onset and the spacing}
\label{app:xiscan}

\begin{figure}[htb]
\includegraphics[width=\textwidth]{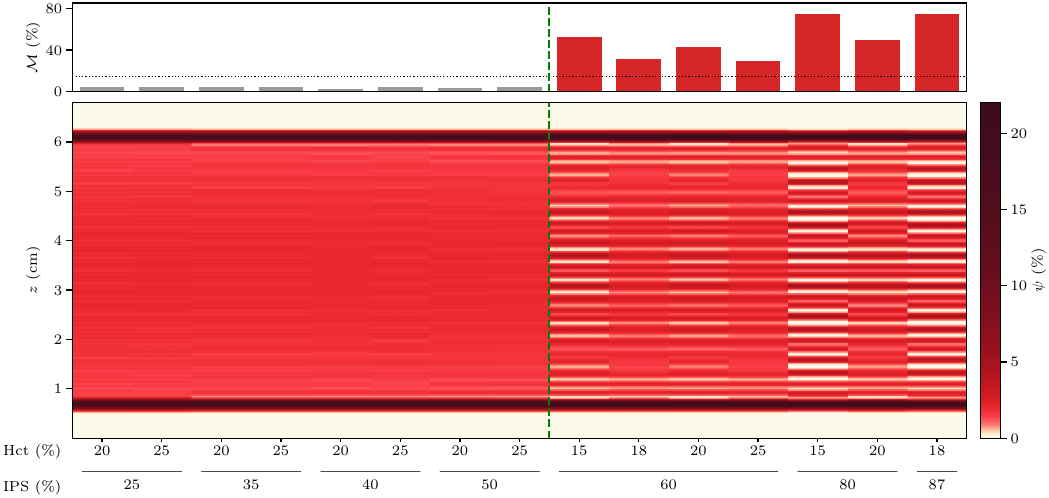}
\caption{\label{fig:si-allconds}
Simulated end states for all fifteen conditions, with the panels grouped by IPS and the
hematocrit varying within each group; Fig.~\ref{fig:bands}\panlab{c} shows one hematocrit per
IPS from this set.  The solutions were obtained with the cohesive binding energy of
Eq.~\eqr{eq:Eint} as the sole interaction input and $\ell=\qty{270}{\micro\meter}$.  The bars
give the band score $\mathcal{M}$ of Eq.~\eqr{eq:relmod}, $2.9$ to $4.9\%$ for the eight
conditions at IPS\,50\% and below and $30$ to $75\%$ for the seven at IPS\,60\% and above; the
dotted line marks the $15\%$ threshold and the dashed vertical line the experimental onset.
Bands develop for IPS\,$\gtrsim$\,60\% at every hematocrit and are absent below, and since the
set spans hematocrit 15 to 25\% and IPS 25 to 87\%, the onset is bracketed from both sides.}
\end{figure}

The main text states that the spacing and the sharpness of the onset are not
independently adjustable, and that both are met at the same $\ell$.  This section presents the
scan on which that statement rests, and it demonstrates that the agreement is not automatic.

\paragraph*{The scan.}
We ran the solver over the fifteen measured conditions at four values of $\ell$, one of which is
the production value $\ell=\qty{270}{\micro\meter}$ used in the main text.  The only
quantity that differs between the arms is $\mu=\nu\ell^{2}$, whereas $\nu$, the grid, the
gradient, the loading, the time step and the acceleration are the production configuration of
Fig.~\ref{fig:si-allconds} ($N=256$, $\Delta t=\qty{5}{\milli\second}$,
$T=\qty{5400}{\second}$, $\psi_0=0.03$, $P_L=\qty{8}{\gram\per\liter}$).  Hence, the scan
comprises sixty runs in all.

\paragraph*{Classifying the end states.}
Every profile is scored by the relative modulation $\mathcal{M}$ of the filtered, detrended
interior, i.e., by Eq.~\eqr{eq:relmod} of Materials and Methods in the main text.  A band-pass fraction taken on the raw
end state, which an earlier version of this analysis used, cannot be carried across the scan,
because the odd central stencils of the conservative scheme have a null at the shortest mode the grid can carry, i.e., one wavelength per two grid cells.
Consequently, that mode receives no $\mu k^{4}$ damping, and where the physical mode is weak it
carries most of the variance, so that the fraction saturates near $0.4$ for every condition.
The three-point filter of Eq.~\eqr{eq:relmod} removes exactly that mode, which is why the scan
uses it.  At $\ell=\qty{270}{\micro\meter}$ this score reproduces the classification of the
stored runs for all fifteen conditions, with the non-banding states at $2.9$ to $4.9\%$ and the
banding ones at $30$ to $75\%$.  Moreover, the torch integration used for the scan reproduces
the stored output to four significant figures in $\mathcal{M}$ for every condition.

\paragraph*{Result: the spacing.}
The end-state spacing is found to follow Eq.~\eqr{eq:lambda} throughout the scan.
Read with the power-weighted centroid of the main text and taken as the median over the banding
runs, it is $1.95$, $2.25$ and \qty{2.78}{\milli\meter} at $\ell=190$, $270$ and
\qty{340}{\micro\meter}, against $\Lambda^{*}=2\pi\sqrt2\,\ell$ of $1.70$, $2.40$ and
\qty{3.01}{\milli\meter}.  Over these three arms, where a pattern actually grows, the ratio is
$0.92$ to $1.15$, i.e., within $15\%$, the deviation expected from the discrete stencils and from
the integer number of bands in a finite tube; at \qty{460}{\micro\meter} nothing grows.  That the
production run returns \qty{2.25}{\milli\meter} inside a measured line running from $1.6$ to
\qty{3.2}{\milli\meter} is not a test, since $\ell$ was set from that measurement; however, that
the relation used to set it holds over a factor $1.8$ in $\ell$ is a test.  The measurement is broad enough that the arms
at $270$ and \qty{340}{\micro\meter} both fall inside it; within this range, the onset is
sharpest at \qty{270}{\micro\meter}.

\begin{figure}[htb]
\centering
\includegraphics[width=\textwidth]{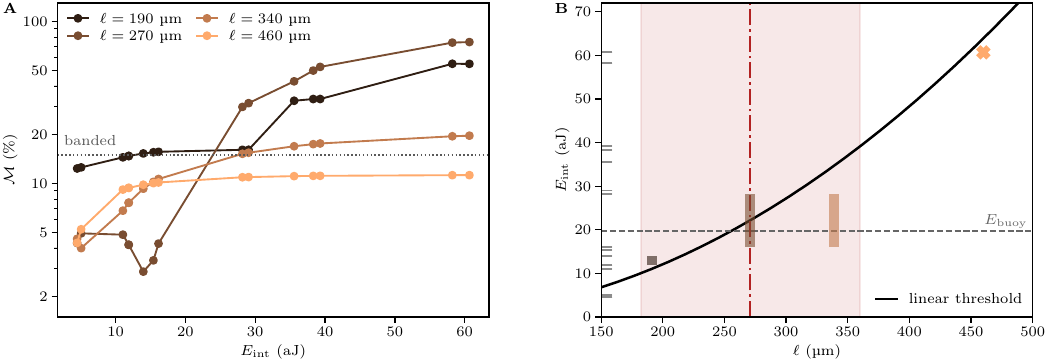}
\caption{\label{fig:si-xiscan}
The stiffness length sets how sharply the onset appears as well as where it appears.
(\panlab{a})~Band score $\mathcal{M}$ of Eq.~\eqr{eq:relmod} against the measured cohesive
binding energy, for the fifteen conditions at each of the four stiffness lengths.  The dotted
line marks the $15\%$ threshold.  At $\ell=\qty{270}{\micro\meter}$ the two populations are
separated by a factor $7$ with nothing between them, whereas at
$\ell=\qty{340}{\micro\meter}$ they are separated by a factor $1.4$ and the threshold falls
inside a smooth ramp; at \qty{190}{} and \qty{460}{\micro\meter} the ramp is flat, so that the
classification follows the placement of the cut.
(\panlab{b})~The simulated onset window at each $\ell$ (colored bars; the cross marks the arm
in which nothing banded, so that only a lower bound exists) is compared with the analytic
threshold $\sigma_{\max}=\sigma_{\mathrm{buoy}}$ (solid black), which scales as $\ell^{2}$ and
is drawn with no fitted quantity.  The gray ticks on the left axis are the fifteen measured
$E_{\mathrm{int}}$, and the gray dashed line is $E_{\mathrm{buoy}}$.  The shaded band is the
range of $\ell$ admitted by the measured spacing, i.e., $\ell=\Lambda/2\pi\sqrt2$ over the
central $68\%$ of the band power, $1.6$ to \qty{3.2}{\milli\meter} (Section~S7); the red
dash-dotted line inside it is the production $\ell=\qty{270}{\micro\meter}$, which is also the
$\ell$ at which the onset is sharpest.  That the two coincide is the statement of
the main text.}
\end{figure}

\paragraph*{Result: the onset, and how sharp it is.}
Table~\ref{tab:xiscan} and Fig.~\ref{fig:si-xiscan} give the classification, and they reveal
that two quantities move with $\ell$ and that they move differently.

The \emph{position} of the transition is stable over the middle of the range.  At both
$\ell=\qty{270}{}$ and \qty{340}{\micro\meter} the same seven conditions band, and the
simulated onset window is the same interval, $16.2$ to \qty{28.2}{\atto\joule}.  Only at the
ends of the range does the window move, i.e., to $11.9$ to \qty{14.0}{\atto\joule} at
\qty{190}{\micro\meter}, where IPS\,40 and 50 band when they should not, and past the whole
measured set at \qty{460}{\micro\meter}, where nothing bands at all.  The analytic threshold
$\sigma_{\max}=\sigma_{\mathrm{buoy}}$, which carries no fitted quantity and scales as
$\ell^{2}$, is $11.0$, $22.1$, $34.7$ and \qty{63.9}{\atto\joule} across the same arms.  These
values carry the aggregation prefactor of the solver, which is $6\%$ smaller than $2\pi/(\zeta V)$
with $\zeta=aV/\alpha$; the closed form $4\varphi_{\mathrm{gel}}\ell^{2}aVG$ of section S1(v) gives
\qty{20.6}{\atto\joule} at \qty{270}{\micro\meter}.  It
passes through the simulated window at the two smallest $\ell$ and lies above it at the two
largest, which implies that the solved runs band somewhat below the nominal linear threshold, as
they must, because the tube is neither uniform nor at the loading value by the time the
pattern forms.

In contrast, the \emph{sharpness} of the transition is not stable, and it is maximal near
\qty{270}{\micro\meter}.  When it is measured as the logarithmic slope of $\mathcal{M}$ across
the gap in the measured drive that separates the two groups, from $16.2$ to
\qty{28.2}{\atto\joule}, it is $0.05$, $3.46$, $0.64$ and $0.13$ at the four values of $\ell$.
At $\ell=\qty{270}{\micro\meter}$ the two populations sit at $3$ to $5\%$ and $30$ to $75\%$
with nothing between them, so that the classification does not depend on where inside that gap
the threshold is placed.  At $\ell=\qty{340}{\micro\meter}$ they sit at $4$ to $11\%$ and $15$
to $20\%$; the classification still agrees with the experimental grouping for all fifteen
conditions, but the threshold now falls inside a smooth ramp, and moving it from $15$ to $13\%$
or $17\%$ would begin to reassign conditions.  At $\ell=\qty{190}{\micro\meter}$ the ramp is
flat at $12$ to $16\%$ below the experimental onset and jumps only at IPS\,60, so that ten
conditions clear a $15\%$ cut.

\paragraph*{What the scan settles.}
Matching the measured spacing and obtaining the sharpest onset are different requirements on the
same number, and both are met at $\ell=\qty{270}{\micro\meter}$.  The scan demonstrates that
this holds beyond one arm, because the sharpness runs $0.05$, $3.46$, $0.64$, $0.13$ over a
factor $2.4$ in $\ell$, i.e., a narrow maximum, and the spacing, which is measured without
reference to the onset, selects it.  Neither requirement touches the ordering, since $\ell$ is
one number shared by all fifteen conditions and cancels from every comparison between them;
consequently, the conditions band in the same sequence at every $\ell$ in the scan.  Nor does
either requirement touch the criterion Eq.~\eqr{eq:onset}, which contains no $\ell$ and
separates the fifteen measured energies at the observed onset by itself.  The scan does not
tell what sets $\ell$; the end of the main-text Discussion names the data that would decide
it.

\begin{table}[htb]
\caption{\label{tab:xiscan}
The onset and the spacing against the stiffness length.  The table lists sixty solver
runs, i.e., fifteen conditions at four values of $\ell$, in which only $\mu=\nu\ell^{2}$ differs
between the arms; \qty{270}{\micro\meter} is the production value used in the main text.
The onset window is bounded by the strongest condition that does not band and the weakest
condition that does, classified by Eq.~\eqr{eq:relmod} at a $15\%$ threshold.
$E_{\mathrm{th}}$ is the analytic threshold $\sigma_{\max}=\sigma_{\mathrm{buoy}}$, which scales
as $\ell^{2}$ and carries no fitted quantity.  The ``sharpness'' is the logarithmic slope of
$\mathcal{M}$ across the gap in the measured drive, i.e., $\mathrm{d}\ln\mathcal{M}/\mathrm{d}\ln E$
from $16.2$ to \qty{28.2}{\atto\joule}.  $\Lambda_{\mathrm{sim}}$ is the median power-weighted
centroid of the banding end states, while $\Lambda^{*}=2\pi\sqrt2\,\ell$ is the continuum
prediction.  For
comparison, $E_{\mathrm{buoy}}=\qty{19.6}{\atto\joule}$ and
$\Lambda_{\mathrm{exp}}=\qty{2.3(2)}{\milli\meter}$, with $68\%$ of the measured band-window
power between $1.6$ and \qty{3.2}{\milli\meter} (Section~S7); the arms at $270$ and
\qty{340}{\micro\meter} both lie inside that line.}
\begin{ruledtabular}
\begin{tabular}{rcccccc}
$\ell$ ($\upmu$m) & banded & onset window (aJ) & $E_\mathrm{th}$ (aJ) & sharpness
 & $\Lambda_\mathrm{sim}$ (mm) & $\Lambda^{*}$ (mm) \\
\hline
190 & 10/15 & 11.9--14.0 & 11.0 & 0.05 & 1.95 & 1.70 \\
\textbf{270} & \textbf{7/15} & \textbf{16.2--28.2} & \textbf{22.1} & \textbf{3.46}
 & \textbf{2.25} & \textbf{2.40} \\
340 &  7/15 & 16.2--28.2 & 34.7 & 0.64 & 2.78 & 3.01 \\
460 &  0/15 & $>60.7$    & 63.9 & 0.13 & ---  & 4.09 \\
\end{tabular}
\end{ruledtabular}
\end{table}

\subsection*{S10. When the pattern appears}
\label{app:bandtime}

The main text reports the time at which each condition reaches the banding threshold,
and this section presents the runs on which that report is based.

\paragraph*{The measurement.}
We integrated the fifteen production conditions once more with the configuration of the band
map, $N=256$, $\Delta t=\qty{5}{\milli\second}$, $T=\qty{5400}{\second}$, $\psi_0=0.03$,
$\alpha=2\times10^{-5}$, $\ell=\qty{270}{\micro\meter}$, which differs from the runs of
Fig.~\ref{fig:si-allconds} only in that the profile is kept every $T/600$, so that the band
score of Eq.~\eqr{eq:relmod} can be formed as a function of time.  The onset time
$t_{\mathrm{band}}$ is defined as the first snapshot at which $\mathcal{M}$ exceeds the $15\%$
threshold.  Nothing in the model was calibrated against a rate, because $\ell$ comes from a
length and the drive from the two microscale measurements; therefore, $t_{\mathrm{band}}$ is a
prediction of the closure.

\paragraph*{Result.}
Table~\ref{tab:bandtime} lists all fifteen conditions.  The seven conditions that band cross the
threshold between $48$ and \qty{69}{\minute}, with a median of \qty{58}{\minute}, which compares
with the \qty{60}{\minute} centrifugation of the experiment (main text, Materials and Methods).  The eight
conditions that never band remain between $2.9$ and $4.9\%$ modulation for the whole
\qty{90}{\minute}.  At the spin time of \qty{60}{\minute}, five of the seven banding conditions
have crossed the threshold, and the two weakest cross it at $67$ and \qty{69}{\minute}
(Table~\ref{tab:bandtime}); the classification reported in the main text is read at the end of
the integration.

The ordering carries more information than the range.  When the conditions are sorted by the
measured cohesive binding energy, the onset times fall monotonically without exception, i.e.,
$69$, $67$, $60$, $58$, $57$, $49$ and \qty{48}{\minute} at $28.2$, $29.0$, $35.6$, $38.3$,
$39.3$, $58.2$ and \qty{60.7}{\atto\joule}, which corresponds to a rank correlation of $-1$.
Hence, a stronger measured bond gives an earlier pattern, which is what Eq.~\eqr{eq:growth}
requires and what the stiffness length could not arrange, since $\ell$ is one number shared by
all fifteen conditions.

\paragraph*{Growth rate.}
The onset time mixes the growth rate with the amplitude of the seed left by the sorting
transient, so that the rate itself is the cleaner comparison.  When fitted over the interval in
which $\mathcal{M}$ runs from $1$ to $10\%$, the two banding conditions at hematocrit 20\% (IPS
60 and 80\%) grow at $2.10$ and $2.27\times10^{-3}\,\mathrm{s}^{-1}$, against
$\sigma_{\max}-\sigma_{\mathrm{buoy}}$ of $1.62$ and $1.95\times10^{-3}\,\mathrm{s}^{-1}$ from
Eq.~\eqr{eq:growth} at the same drives, i.e., ratios of $1.29$ and $1.16$.  Therefore, the
model grows some $20\%$ faster than its own linear estimate, which is the direction expected of
a tube that is still sorting while the pattern forms.  For the same reason, $t_{\mathrm{band}}$
does not diverge at the linear threshold: extrapolating $1/t_{\mathrm{band}}$ linearly in
$E_{\mathrm{int}}$ across the seven banding conditions ($R^{2}=0.97$) reaches zero at a negative
drive, well past the \qty{22.1}{\atto\joule} at which the growth rate itself vanishes, because
the effective seed grows as the drive falls and the quasi-linear sorting phase lengthens.
Consequently, the onset window of the main text is quoted from the end states, where the
amplitude has saturated, and the times reported here stand as a comparison with the spin
duration alone.

\begin{table}[htb]
\caption{\label{tab:bandtime}
When each condition reaches the banding threshold.  $\mathcal{M}$ is the band score of
Eq.~\eqr{eq:relmod}, which is quoted at the \qty{60}{\minute} centrifugation time of the
experiment and at the end of the \qty{90}{\minute} integration, while $t_{\mathrm{band}}$ is the
first time at which $\mathcal{M}$ exceeds $15\%$.  The conditions are ordered by the measured
cohesive binding energy.  The seven conditions that band do so between $48$ and
\qty{69}{\minute}, whereas the eight that do not band stay below $5\%$ throughout.}
\begin{ruledtabular}
\begin{tabular}{lccccc}
condition & Hct (\%) & $E_{\mathrm{int}}$ (aJ) & $\mathcal{M}$(60 min) & $\mathcal{M}$(90 min)
 & $t_{\mathrm{band}}$ (min) \\
\hline
IPS 25 & 25 &  4.5 &  3.5\% &  4.3\% & --- \\
IPS 25 & 20 &  5.1 &  3.5\% &  4.9\% & --- \\
IPS 40 & 25 & 11.0 &  3.1\% &  4.8\% & --- \\
IPS 35 & 20 & 11.9 &  2.9\% &  4.2\% & --- \\
IPS 35 & 25 & 11.9 &  2.9\% &  4.2\% & --- \\
IPS 40 & 20 & 14.0 &  2.4\% &  2.9\% & --- \\
IPS 50 & 20 & 15.4 &  2.3\% &  3.4\% & --- \\
IPS 50 & 25 & 16.2 &  2.5\% &  4.3\% & --- \\
\hline
IPS 60 & 25 & 28.2 & 10.2\% & 29.7\% & 69 \\
IPS 60 & 18 & 29.0 & 10.8\% & 31.3\% & 67 \\
IPS 60 & 20 & 35.6 & 15.4\% & 42.7\% & 60 \\
IPS 80 & 20 & 38.3 & 17.3\% & 49.8\% & 58 \\
IPS 60 & 15 & 39.3 & 17.9\% & 52.4\% & 57 \\
IPS 87 & 18 & 58.2 & 37.9\% & 74.0\% & 49 \\
IPS 80 & 15 & 60.7 & 43.2\% & 74.6\% & 48 \\
\end{tabular}
\end{ruledtabular}
\end{table}

\subsection*{S11. Extended experimental and numerical methods}
\label{app:methods}

This section provides the instrumental and numerical detail that is summarized in Materials and Methods of the main text.

\paragraph*{Optical tweezers.}
\begin{figure}[!htb]
\centering
\includegraphics[width=0.78\textwidth]{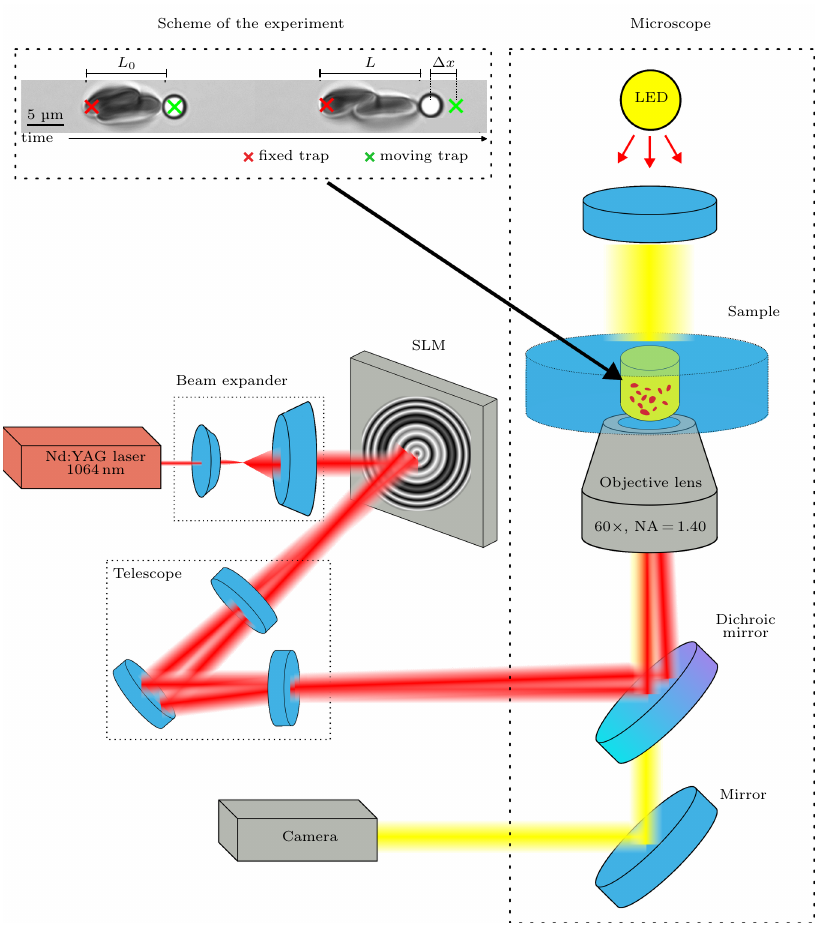}
\caption{\label{fig:si-setup}
Graphical layout of the laser-tweezers setup.  Based on an inverted microscope with a
\qty{1064}{\nano\meter} Nd:YAG laser, a PAL-SLM generated multiple optical traps that were focused
through a $60\times$ oil-immersion objective (NA\,$=$\,1.40).  The inset (top left) is the scheme
of the disaggregation experiment: one fixed trap held the aggregate while a second trap, attached
to a bead, was displaced stepwise (\qty{0.2}{\micro\meter} every \qty{3}{\second}); the force was
determined from the offset $\Delta x$ between the bead and the center of the moving trap.  Scale
bar in the inset: \qty{5}{\micro\meter}, calibrated on the \qty{3}{\micro\meter} bead.}
\end{figure}

Laser tweezers are used to trap and manipulate micro-objects and to measure the forces acting on
them; here, they were applied to single red blood cells following established protocols for RBC
aggregation~\cite{lee2016optical,moreno2025aggregation}.  The setup was built around an inverted
microscope (Eclipse TE 2000, Nikon, Tokyo, Japan), and the complete optical layout is shown in
Fig.~\ref{fig:si-setup}.  A single-mode Nd:YAG laser (\qty{1064}{\nano\meter}, Ventus, Laser
Quantum, Stockport, United Kingdom) was directed onto a parallel-aligned liquid-crystal spatial
light modulator (PAL-SLM, PPM X8267-15, Hamamatsu Photonics, Hamamatsu, Japan) and was focused
into the sample by an oil-immersion objective (60$\times$, NA\,$=$\,1.40, Nikon).  The traps
were positioned by software written in MATLAB, while the cells were monitored with a digital
CMOS camera (Orca-Flash 4.0 V3, Hamamatsu Photonics).  A fixed trap held the left side of the
aggregate, whereas a second trap, which held the microbead attached to the right side, was moved
away once the aggregate had stabilized.  Because of the way in which the PAL-SLM forms the
traps, the right trap was moved stepwise, i.e., the displacement per step and the waiting time
between steps were \qty{0.2}{\micro\meter} and \qty{3}{\second}, which are the smallest values
the setup allows.  All measurements were made at room temperature (\qty{293}{\kelvin}) with
\qty{473}{\milli\watt} of laser power, and the trap stiffness~\cite{neuman2004optical} was calibrated before every set of
experiments.

\paragraph*{Confocal acquisition and segmentation.}
Imaging was performed on a Leica TCS SP8 (Leica Microsystems, Wetzlar, Germany) equipped with a
hybrid detector.  The suspensions were filled into ibiTreat-coated $\mu$-Slide I 0.1 channels
(ibidi, Gr\"afelfing, Germany), which were sealed with silicone oil against flow and
evaporation, and were imaged \qty{5}{\minute} after loading so that the aggregates could
equilibrate.  Z-stacks were taken with a 63$\times$ glycerol-immersion objective (NA 1.30) at a
voxel size of $0.1\times0.1\times0.2~\upmu\mathrm{m}^3$ over $1024\times1024$ pixels.  CellMask
Deep Red was excited at \qty{638}{\nano\meter}, and its emission was collected from 643 to
\qty{787}{\nano\meter} with the pinhole set to one Airy unit.  The stacks were deconvolved with
Huygens Deconvolution Express (Scientific Volume Imaging, Hilversum, The Netherlands) and were
downsampled to $512\times512$ in the $xy$-plane.  Three-dimensional instance segmentation was
carried out with a self-trained network based on 3D Omnipose~\cite{omnipose}, an extension of
Cellpose~\cite{stringer2021cellpose}, for which the
ground truth was produced by a different network followed by manual annotation.

\paragraph*{Boundary correction of the pair distribution.}
For each cell $i$, the neighbors in a spherical shell $[r,r+\Delta r)$ were histogrammed and
were normalized by the local number density $n_0=N/V$ and by the part of the shell that lies
inside the imaging domain,
\begin{equation}
    g(r) = \frac{1}{N} \sum_{i=1}^{N} \frac{n_i(r)}{n_0 \, V_i^{\mathrm{shell}}(r)} ,
\qquad
V_i^{\mathrm{shell}}(r) = \bigl|\;\{\,\mathbf{x}\in\Omega \;:\;
r \le |\mathbf{x}-\mathbf{x}_i| < r+\Delta r \,\}\;\bigr| ,
\label{eq:shellvol}
\end{equation}
where $\Omega$ is the field of view.  The intersection volume was computed analytically by
Gauss--Legendre quadrature over $x$, combined with closed-form circle--rectangle intersection
areas in the $yz$-plane, so that no periodic or spherical approximation to the imaging volume is
used.  The code is available together with the rest of the analysis.

\paragraph*{Gradient former.}
The two solutions were loaded into syringes (\qty{5}{\milli\liter} Injekt Luer Solo or
\qty{10}{\milli\liter} Omnifix Luer Solo, B.~Braun, Melsungen, Germany), which were driven by
speed-controlled motorized linear stages under MATLAB control; 3D-printed holders carried four
syringes per stage, so that four gradients were formed at once.  The low-density syringe starts
at its maximum volumetric flow rate and decreases linearly, while the high-density syringe
starts at its minimum and increases linearly; the streams merge in the centrifugation tube and
lay down a linear gradient without centrifugation.  Each solution was mixed from three stocks,
i.e., IPS ($\rho\simeq\qty{1.1}{\gram\per\centi\meter\cubed}$), $1\times$ PBS
($\rho=\qty{1.0048}{\gram\per\centi\meter\cubed}$) and Optiprep
($\rho\simeq\qty{1.2}{\gram\per\centi\meter\cubed}$, prepared as 60\% Iodixanol, 4.4\%
$10\times$ PBS and 33.6\% distilled water, with pH and osmolarity adjusted).  For a target
density $\rho_t$ at Percoll volume fraction $\varphi_P$, the Optiprep fraction follows from
$\varphi_O=[\rho_t-\varphi_P\rho_\mathrm{IPS}-(1-\varphi_P)\rho_\mathrm{PBS}]/(\rho_O-\rho_\mathrm{PBS})$
together with $\varphi_P+\varphi_O+\varphi_\mathrm{PBS}=1$.

\paragraph*{Band-spacing analysis.}
Each tube is located, is rotated to vertical and is calibrated on its own
\qty{16}{\milli\meter} diameter, which spans $795$ to $822$ pixels; tube location, rotation and
diameter are obtained with \textsc{OpenCV}~\cite{bradski2000opencv} and
\textsc{NumPy}~\cite{harris2020array}.  The profile is analyzed over the interior of the tube,
i.e., excluding \qty{4}{\milli\meter} at the bottom and \qty{5}{\milli\meter} at the top, and
the result is unchanged for any trim between \qty{3}{} and \qty{8}{\milli\meter}.  Sensor grain
is removed with a Gaussian of \qty{0.10}{\milli\meter}, which is a twentieth of the spacing, and
the envelope of the profile is removed with a Gaussian baseline of \qty{8}{\milli\meter}.  The baseline
is chosen to be Gaussian because its transfer function is monotone, whereas a boxcar has side
lobes at multiples of its own width that redistribute the envelope across the band window; the
consequences are shown in Section~S7, which also gives the estimator, the window function
and the resolution rule.

\paragraph*{Solver.}
The transport equations were integrated with the conservative finite-volume scheme of
Ref.~\cite{maurer2025band} on a grid of $256$ points, in steps of \qty{5}{\milli\second} up to a
total time of \qty{5400}{\second}, at a bulk volume fraction $\varphi_\mathrm{bulk}=0.03$ and at
the centrifugal acceleration of the band-pattern experiments.  The conditions differ only in the
pair of moments $(\nu,\mu)$ that is carried over from the measurements.  The three-point filter
applied to the end state before scoring is the normalized stencil $(1,2,1)/4$ applied three
times; the odd central stencils of the conservative scheme have a null at the shortest mode the
grid can carry, i.e., one wavelength per two cells, so that this mode receives no $\mu k^{4}$
damping and has to be removed before the profile can be read as a physical band pattern.  The drive and stiffness of every run are listed in Table~\ref{tab:numu}.

\begin{table}[htb]
\caption{\label{tab:numu}
Drive $\nu$ and stiffness $\mu$ of the simulations behind the results of the main text, as
they enter the solver.  The drive is $\nu=-VE_\mathrm{int}/(2\pi\varphi_\mathrm{gel}\psi_\mathrm{div})$
with $V=\qty{90}{\micro\meter\cubed}$ and $\varphi_\mathrm{gel}=0.30$, and the stiffness is
$\mu=\ell^{2}\nu$.  Hct and IPS are the conditions of the confocal measurement of
$g(r)$, which gives $n_c$, and, through IPS, of the tweezer bond depth $W_\mathrm{tw}$; together they
give $E_\mathrm{int}$ (Table~\ref{tab:coord}).  For the five samples, IPS is that of the band experiment
and $E_\mathrm{int}$ is derived as in section S13.  All other columns are simulation parameters;
$\langle\psi\rangle$ is the mean volume fraction loaded into the simulated tube, which for the
five samples equals the hematocrit of the band experiment.  The fifteen conditions (onset map and band times) use
$\psi_\mathrm{div}=\psi_0=0.03$ and $\ell=\qty{270.6}{\micro\meter}$ (quoted as
\qty{270}{\micro\meter}); the five samples of the spectra (section S13) use
$\psi_\mathrm{div}=\psi_b=0.624\langle\psi\rangle$ and $\ell=\qty{270}{\micro\meter}$ (section S1).
}
\begin{ruledtabular}
\begin{tabular}{cccccc}
Hct (\%) & IPS (\%) & $\langle\psi\rangle$ & $E_{\mathrm{int}}$ (aJ) & $\nu$ ($10^{4}$\,aJ\,\unit{\micro\meter\cubed}) & $\mu$ ($10^{9}$\,aJ\,\unit{\micro\meter}$^{5}$) \\
\hline
\multicolumn{6}{l}{Fifteen conditions, $\psi_\mathrm{div}=0.03$, $\ell=\qty{270.6}{\micro\meter}$}\\
20 & 25 & 0.03 & 5.06 & $-0.81$ & $-0.59$ \\
25 & 25 & 0.03 & 4.49 & $-0.71$ & $-0.52$ \\
20 & 35 & 0.03 & 11.87 & $-1.89$ & $-1.38$ \\
25 & 35 & 0.03 & 11.88 & $-1.89$ & $-1.38$ \\
20 & 40 & 0.03 & 13.97 & $-2.22$ & $-1.63$ \\
25 & 40 & 0.03 & 11.04 & $-1.76$ & $-1.29$ \\
20 & 50 & 0.03 & 15.41 & $-2.45$ & $-1.80$ \\
25 & 50 & 0.03 & 16.15 & $-2.57$ & $-1.88$ \\
15 & 60 & 0.03 & 39.30 & $-6.25$ & $-4.58$ \\
18 & 60 & 0.03 & 29.04 & $-4.62$ & $-3.38$ \\
20 & 60 & 0.03 & 35.57 & $-5.66$ & $-4.14$ \\
25 & 60 & 0.03 & 28.16 & $-4.48$ & $-3.28$ \\
15 & 80 & 0.03 & 60.67 & $-9.66$ & $-7.07$ \\
20 & 80 & 0.03 & 38.31 & $-6.10$ & $-4.46$ \\
18 & 87 & 0.03 & 58.23 & $-9.27$ & $-6.79$ \\
\hline
\multicolumn{6}{l}{Five samples, $\psi_\mathrm{div}=0.624\langle\psi\rangle$, $\ell=\qty{270}{\micro\meter}$}\\
--- & 63 & 0.03 & 36.58 & $-9.33$ & $-6.80$ \\
--- & 90 & 0.03 & 58.20 & $-14.84$ & $-10.82$ \\
--- & 76 & 0.02 & 46.50 & $-17.79$ & $-12.97$ \\
--- & 76 & 0.03 & 46.50 & $-11.86$ & $-8.65$ \\
--- & 76 & 0.04 & 46.50 & $-8.89$ & $-6.48$ \\
\end{tabular}
\end{ruledtabular}
\end{table}

\subsection*{S12. Pair structure at the volume fraction of the band experiments}
\label{app:3pct}

The confocal pair distributions of the main text were measured on dense suspensions,
hematocrit 15 to 25\%, whereas the band experiments start from a bulk volume fraction of 3\%.
In order to test how the first shell depends on the cell concentration, additional stacks were
recorded at a volume fraction of 3\% for IPS 0, 20 and 80\% (two to four stacks per
condition) with the confocal protocol of the dense set (Section~S11).  The
pair distributions are normalized by the density of each stack, so that the first-shell
integral $I=\int_{\mathrm{shell}}g(r)\,r^{2}\,\mathrm dr$ carries no volume fraction and can be
compared directly between the two sets.  Because the dilute stacks contain few cells, the first
shell is taken as the fixed window $1.3$ to \qty{3.3}{\micro\meter}, i.e., the envelope of the
fifteen first-shell windows of the dense set.  The integrals of panel \panlab{d} are those of
Fig.~\ref{fig:Tweezers}\panlab{i} of the main text.

\begin{figure}[htb]
\includegraphics[width=\textwidth]{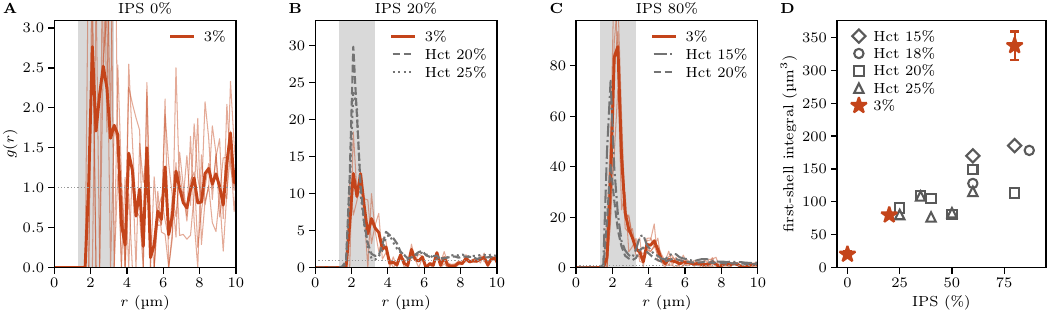}
\caption{\label{fig:si-3pct}
Pair structure at a volume fraction of 3\%.
(\panlab{a}--\panlab{c})~Pair distribution $g(r)$ at 3\% for IPS 0, 20 and 80\% (thin lines:
individual stacks; thick line: mean), compared with the dense curves at the nearest IPS (gray;
IPS 25\% in \panlab{b}, IPS 80\% in \panlab{c}; line style encodes the hematocrit as in
main text, Fig.~\ref{fig:Tweezers}).  The shaded interval is the first-shell window, and the dotted line marks $g=1$.
(\panlab{d})~First-shell integral $I=\int_{\mathrm{shell}}g\,r^{2}\,\mathrm dr$ over that window
for the fifteen dense conditions (open markers, shape: hematocrit) and the three dilute ones
(stars; error bars: standard error over the stacks).  The coordination number of the main text
is $n_c=4\pi(\varphi_s/V)\,I$, with $\varphi_s$ the volume fraction of the sample.}
\end{figure}

Three observations follow [Fig.~\ref{fig:si-3pct}].  First, without Percoll (IPS\,0\%) there is
no contact peak: $g(r)$ fluctuates between about $0.5$ and $3$ at all separations, i.e., the
cells do not aggregate, and the small first-shell integral reflects the noise of a few cells
per stack.  Second, at IPS\,20\%, near the lowest concentration of the dense set, the contact
peak is lower and broader than in the dense samples, but its integral, $I=\qty{80(1)}{\micro\meter\cubed}$,
is within about $10\%$ of the dense value at IPS\,25\% ($81$ and \qty{91}{\micro\meter\cubed}
at hematocrit 25 and 20\%).  Third, at IPS\,80\% the first shell of the dilute suspension is
stronger than that of the dense one, $I=\qty{337(22)}{\micro\meter\cubed}$ against $113$ and
\qty{186}{\micro\meter\cubed}, i.e., a factor of two to three, and a second shell appears near
\qty{4}{\micro\meter}, which is the face-to-face distance of a second neighbor in a rouleau.
The contact peak of the dilute samples lies at $2.1$ to \qty{2.3}{\micro\meter}, slightly
beyond the $1.9$ to \qty{2.1}{\micro\meter} of the dense samples.

The larger integral at IPS\,80\% follows from the normalization of $g(r)$ by the mean number
density of its own sample.  At 3\%, the cells are already aggregated, so that a cell finds its
neighbors at a local density far above the mean of the dilute sample.  The number of neighbors
per cell, $4\pi(\langle\psi\rangle/V)\,I$, is $1.4$ at 3\% and IPS\,80\%, below the $3.2$ to
$3.9$ of the dense samples in the same window.

These measurements carry two caveats.  The dilute stacks were acquired at a lateral sampling
of $256$ instead of $512$ pixels and show motion blur along $z$, which broadens the contact
peak and shifts it outward, and each stack contains few cells, so that the
statistical uncertainty is considerably larger than in the dense set.  Within these limits,
the dilute data show that the first shell does not weaken at the volume fraction of the band
experiments.  At low Percoll concentration it is comparable to the dense value that enters the
cohesive binding energy, and at high Percoll concentration it is larger.  The dense values used
in the main text are therefore, if anything, a conservative estimate of the cohesion at the
highest IPS, and they leave the classification of the conditions unchanged.

\subsection*{S13. Band spectra of the present model}
\label{app:spectra}

The five banded samples of Ref.~\cite{maurer2025band} are IPS 63 and 90\% at
$\langle\psi\rangle=3\%$, and $\langle\psi\rangle=2$, $3$ and $4\%$ at an IPS of about 76\%.

\paragraph*{Simulations.}
The solver is that of Section~S11, on $1024$ grid points (spacing \qty{66}{\micro\meter}) with time
step \qty{5}{\milli\second} and $\ell=\qty{270}{\micro\meter}$ for all samples.  The binding energy
is $E_\mathrm{int}=\qty{58.2}{\atto\joule}$ at IPS 90\% (the measured value of hematocrit 18\%, IPS
87\%), \qty{46.5}{\atto\joule} at IPS 76\% (the mean of the two conditions at IPS 80\%, scaled by
$W_\mathrm{tw}(76)/W_\mathrm{tw}(80)$) and \qty{36.6}{\atto\joule} at IPS 63\% (the same $n_c$ with
$W_\mathrm{tw}(63)$).  The drive is divided by the bulk volume fraction of the column after
sorting, $\nu=-VE_\mathrm{int}/(2\pi\varphi_\mathrm{gel}\psi_b)$, with $\psi_b=0.624\langle\psi\rangle$
the mean of $\psi$ between $12$ and \qty{57}{\milli\meter} at \qty{40}{\minute} ($0.623$ to
$0.625\,\langle\psi\rangle$ in every run at this drive), so that $\psi$ cancels in the bulk as in
section S1(v).  Divided by $\langle\psi\rangle$ instead, i.e., at $0.62$ times this drive, the
pattern grows slowly: at \qty{75}{\minute} the band score of Eq.~\eqr{eq:relmod} is $12\%$ at IPS
90\%, $4\%$ at IPS 76\% and $2\%$ at IPS 63\%.  At twice that drive, all five samples cross the
$15\%$ threshold by \qty{65}{\minute}.  The centroid at \qty{75}{\minute} lies between $2.45$ and
\qty{2.55}{\milli\meter} for all samples at all three drives, including the runs that stay below the
threshold.  With the grid
of $256$ points of the main text, a ripple near \qty{3}{\milli\meter} left by the sorting stage sets
the maxima of the spectrum.  The density classes collapse onto single grid points during
sorting, and the response to a perturbation saturates.  A class width $w=\qty{100}{\micro\meter}$,
imposed by a diffusion $D_s=\sigma_\mathrm{buoy}w^{2}$ of each class, removes this saturation.  It
is a numerical regularization without a measured counterpart, and it moves the centroid at IPS 90\%
from $2.41$ to \qty{2.53}{\milli\meter} at twice the drive divided by $\langle\psi\rangle$, within the
range of the perturbations.  At
\qty{40}{\minute}, after sorting, $\varphi$ is multiplied by $1+f(z)$, with $f$ a sum of $67$ cosine
modes of wavelength at least \qty{1}{\milli\meter}, random phases and rms amplitude $1\%$.  Each
sample is run with the same three sets of phases.

\paragraph*{Spectra and distance.}
The profile $\psi(z)$ at \qty{75}{\minute} passes the three-point filter of the main text, is
restricted to the column between $12$ and \qty{57}{\milli\meter} and is high-pass filtered with a
Gaussian of width \qty{8}{\milli\meter}, the baseline of the measured profiles.  Its Hann-windowed power spectrum
is normalized to unit area over the band window, $1.2$ to \qty{5}{\milli\meter}.  The centroid is
the one of the main text.  The distance of two unit-area spectra $p$ and $q$ is the earth mover's
distance in $x=\ln\Lambda$,
\begin{equation}
W_1(p,q)=\int\bigl|P(x)-Q(x)\bigr|\,\mathrm{d}x ,
\label{eq:w1}
\end{equation}
with $P$ and $Q$ the cumulative distributions of $p$ and $q$.  A shift by a factor $s$ gives
$W_1=|\ln s|$, so that $W_1=0.10$ reads as a shift of about $10\%$ in wavelength.  The reported
value is the mean over the three perturbations.  Two perturbations of one sample differ by
$W_1=0.05$ to $0.09$.

\begin{table}[htb]
\centering
\caption{\label{tab:si-spectra}
Spectral centroid and distance to the measured spectrum of the five banded samples.  Centroids in
mm; model: mean (range) of three perturbations at $\ell=\qty{270}{\micro\meter}$, for which
$\Lambda^{*}=\qty{2.40}{\milli\meter}$; Ref.~\cite{maurer2025band}: simulation published there.}
\begin{tabular}{lccccc}
\hline
IPS, $\langle\psi\rangle$ (\%) & measured & model & Ref.~\cite{maurer2025band} & $W_1$ model & $W_1$ Ref.~\cite{maurer2025band} \\
\hline
63, 3 & 2.49 & 2.50 (2.39 to 2.58) & & 0.23 & \\
90, 3 & 2.24 & 2.45 (2.40 to 2.50) & & 0.15 & \\
76, 2 & 2.35 & 2.45 (2.33 to 2.52) & 3.54 & 0.16 & 0.39 \\
76, 3 & 2.26 & 2.45 (2.33 to 2.52) & 3.32 & 0.18 & 0.36 \\
76, 4 & 2.73 & 2.45 (2.33 to 2.52) & 3.51 & 0.20 & 0.26 \\
\hline
\end{tabular}
\end{table}

\begin{figure}[htb]
\includegraphics[width=\textwidth]{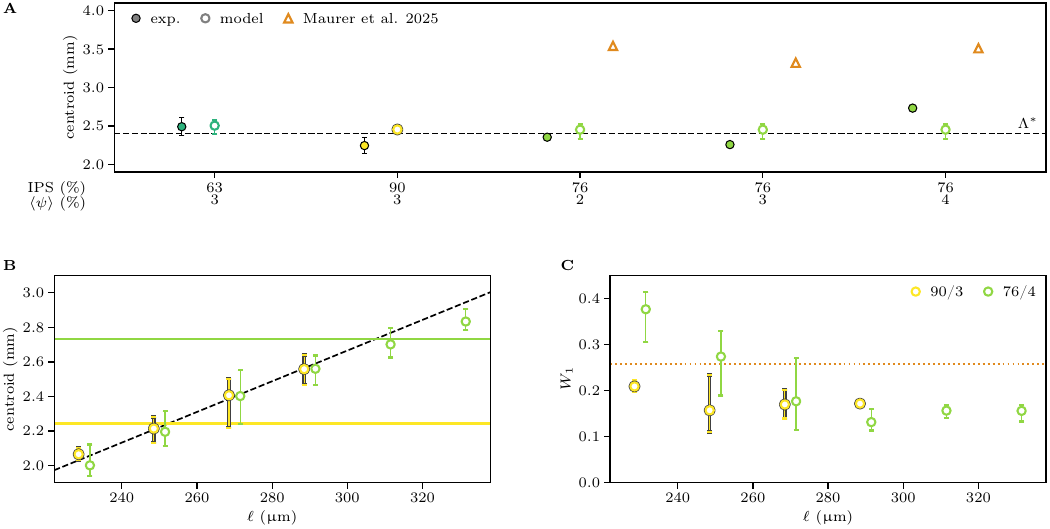}
\caption{\label{fig:si-spectra}
Spectral centroids of the banded samples and their dependence on the stiffness length.  The
spectra themselves are shown in Fig.~\ref{fig:bands}\panlab{f}.
(\panlab{a})~Centroid of the five banded samples, with IPS and $\langle\psi\rangle$ given below the
axis.  Filled: measurement (error bars: standard deviation over 50 frames, where available); open
circles: present model at $\ell=\qty{270}{\micro\meter}$ (mean and range of three perturbations);
triangles: simulation of Ref.~\cite{maurer2025band}, hematocrit series only; dashed line:
$\Lambda^{*}=2\pi\sqrt2\,\ell$.
(\panlab{b})~Centroid against $\ell$ for two samples (open symbols: mean and range of the three
perturbations of the scan described in the text), with the measured centroids (solid lines) and
$\Lambda^{*}=2\pi\sqrt2\,\ell$ (dashed).
(\panlab{c})~Distance $W_1$ [Eq.~\eqr{eq:w1}] to the measured spectrum for the same runs; dotted line:
the simulation of Ref.~\cite{maurer2025band} at $\langle\psi\rangle=4\%$.}
\end{figure}

\paragraph*{Results.}
All five runs form bands by \qty{90}{\minute} (Table~\ref{tab:si-spectra},
Fig.~\ref{fig:bands}\panlab{f}).  The band score of Eq.~\eqr{eq:relmod} has a median
over the perturbations of $102$, $61$ and $12\%$ at IPS 90, 76 and 63\% at \qty{75}{\minute}, and it
crosses the $15\%$ threshold at $55$ to $56$, $63$ to $64$ and $76$ to \qty{78}{\minute},
respectively.  These times follow from the amplitude of the perturbation and the time at which it
is added.  At \qty{75}{\minute} the band score has saturated at IPS 90\%, and it still grows at IPS
76 and 63\% ($95$ and $39\%$ at \qty{90}{\minute}).  At IPS 63\%, the centroid at \qty{90}{\minute},
\qty{2.47}{\milli\meter}, differs little from the value at \qty{75}{\minute}.  At the
\qty{60}{\minute} of the centrifugation, only the sample at IPS 90\% has crossed the threshold.  The centroid of the mean spectrum of the fifty
frames at IPS 90\%, \qty{2.24}{\milli\meter}, lies within $\Lambda_\mathrm{exp}=\qty{2.3(2)}{\milli\meter}$.

The three samples of the hematocrit series share one simulated profile up to its amplitude: at equal
$E_\mathrm{int}$, the drive scales as $1/\langle\psi\rangle$ and the volume fraction as
$\langle\psi\rangle$, and the two factors cancel in the transport equation.  A column at 1\% with
these settings is the same simulation, whereas the sample at 1\% forms no bands (main text,
Discussion).  The distances in Table~\ref{tab:si-spectra} differ because the measured spectra differ.

The dependence on $\ell$ comes from a scan on the same grid at twice the binding energy, with the
drive divided by $0.03$ instead of $\psi_b$, three perturbations and no class width, for IPS 90\%
($\ell=230$ to \qty{290}{\micro\meter}) and $\langle\psi\rangle=4\%$ ($\ell=230$ to
\qty{330}{\micro\meter}).  The centroid follows $\Lambda^{*}$
[Fig.~\ref{fig:si-spectra}\panlab{b}].  The measured centroids correspond to
$\ell=\qty{253}{\micro\meter}$ and \qty{307}{\micro\meter} through $\Lambda^{*}$.  The mean distance
$W_1$ decreases with $\ell$ up to $250$ and \qty{290}{\micro\meter}, respectively, and is flat within
the range of the perturbations above these values [Fig.~\ref{fig:si-spectra}\panlab{c}].

The distance of the simulation of Ref.~\cite{maurer2025band} is dominated by its position.  Stretched
in wavelength until its centroid meets the measured one, it gives $W_1=0.12$, $0.24$ and $0.14$ at
$\langle\psi\rangle=2$, $3$ and $4\%$.  The stretch factors, $0.65$, $0.63$ and $0.71$, correspond to
$\ell=256$, $249$ and \qty{281}{\micro\meter}, instead of $\ell_K=\qty{397}{\micro\meter}$ of its
kernel (section S1).

\begin{figure}[htb]
\includegraphics[width=\textwidth]{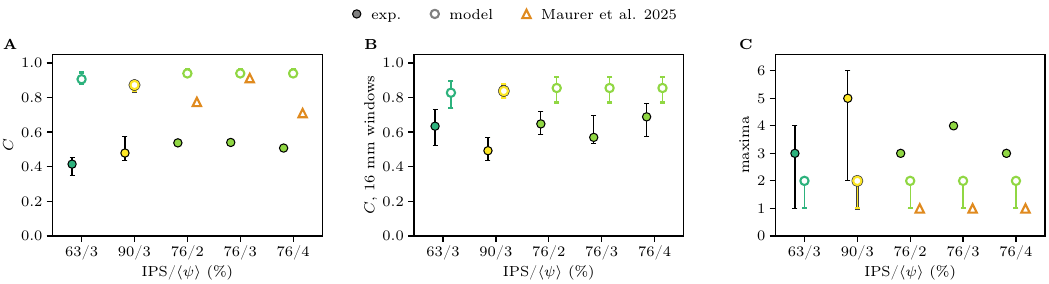}
\caption{\label{fig:si-width}
Width of the band spectra.  (\panlab{a})~Concentration $C$ of the whole column, the largest fraction
of the band-window power inside a factor $1.5$ in $\Lambda$.  (\panlab{b})~$C$ of windows of
\qty{16}{\milli\meter} along the column, step \qty{2}{\milli\meter} (median and quartiles over the
windows).  (\panlab{c})~Number of interior maxima with a prominence above $25\%$ of the tallest.
Filled: measured (bars in \panlab{a} and \panlab{c}: range over the 50 frames at IPS 63 and 90\%);
open: present model at $\ell=\qty{270}{\micro\meter}$ and \qty{75}{\minute} (bars in \panlab{a} and
\panlab{c}: range over the three perturbations);
triangles: simulation of Ref.~\cite{maurer2025band}.  Labels: IPS and $\langle\psi\rangle$ in
percent.}
\end{figure}

\paragraph*{Width of the spectra.}
The concentration $C$ of a spectrum is the largest fraction of its band-window power inside an
interval $\Lambda_0\le\Lambda\le1.5\,\Lambda_0$.  A single line gives $C=1$.  The measured spectra
have $C=0.42$ and $0.48$ at IPS 63 and 90\% (medians over the frames; single frames $0.35$ to
$0.58$) and $0.51$ to $0.54$ in the hematocrit series; the model has $0.87$ to $0.94$, the
simulation of Ref.~\cite{maurer2025band} $0.71$ to $0.91$ [Fig.~\ref{fig:si-width}\panlab{a}].  The
measured spectra have $3$ to $5$ interior maxima with a prominence above a quarter of the tallest
(single frames $1$ to $6$), the simulated ones $1$ or $2$ [Fig.~\ref{fig:si-width}\panlab{c}].  Of
the $268$ secondary maxima in the single measured spectra, $31$ lie within $10\%$ of $1/3$, $1/2$,
$2$ or $3$ times the wavelength of the tallest; most of them lie away from the harmonics of one
band spacing.  With
intervals of a factor $1.35$ or $1.65$, $C$ is $0.33$ to $0.48$ and $0.52$ to $0.65$ for the
measurement, and $0.74$ to $0.82$ and $0.89$ to $0.97$ for the model.  At $\langle\psi\rangle=4\%$,
the tallest measured peak lies at \qty{4.0}{\milli\meter} and the largest maximum of the mean
simulated spectrum at \qty{2.3}{\milli\meter}.

The spectral spread comes from the band pattern.  The unbanded tubes in the same pictures (IPS 0
and 27\% in the IPS series, $\langle\psi\rangle=1\%$ in the hematocrit series) hold $0.2$ to $8\%$
of the band-window power of the banded ones (averaged over the frames), and subtracting their
spectrum changes $C$ by at most $0.02$.  The spread is also present locally: in windows of
\qty{16}{\milli\meter} along the column, the median $C$ is $0.49$ to $0.69$ for the measurement and
$0.83$ to $0.86$ for the model [Fig.~\ref{fig:si-width}\panlab{b}], against $0.98$ for a single line
in such a window.

\FloatBarrier

\bibliography{references}